\RequirePackage[2024-06-01]{latexrelease}
\documentclass[twocolumn,twocolappendix]{aastex701}
\usepackage{amsmath}
\usepackage{makecell}
\usepackage{array}

\shorttitle{Stellar populations of early galaxies with JWST/MIRI}
\shortauthors{Sharma et al.}

\begin{document}

\title{Stellar mass assembly in the first $700$~Myr: rest-frame optical constraints at $z_\mathrm{spec} \sim 7.5$--$14.5$ from full-depth JWST/MIRI imaging}

\author[orcid=0000-0003-1078-9706]{M. Sharma}
\affiliation{Departament d'Astronomia i Astrof\'isica, Universitat de Val\`encia, Av. Vicent Andr\'es Estell\'es, 19, E-46100 Burjassot, Val\`encia, Spain}
\email[show]{mnushv@gmail.com}

\author[orcid=0000-0001-7768-5309]{M. Stefanon}
\affiliation{Departament d'Astronomia i Astrof\'isica, Universitat de Val\`encia, Av. Vicent Andr\'es Estell\'es, 19, E-46100 Burjassot, Val\`encia, Spain}
\affiliation{Unidad Asociada CSIC ``Grupo de Astrof\'isica Extragal\'actica y Cosmolog\'ia'' (Instituto de F\'isica de Cantabria - Universitat de Val\`encia), Spain}
\email{mauro.stefanon@uv.es}

\author[orcid=0000-0002-2057-5376]{I. Labb\'e}
\affiliation{Centre for Astrophysics and Supercomputing, Swinburne University of Technology, Melbourne, VIC 3122, Australia}
\email{ilabbe@swin.edu.au}

\author[orcid=0000-0003-3243-9969]{N. S. Martis}
\affiliation{University of Ljubljana, Faculty of Mathematics and Physics, Jadranska ulica 19, SI-1000 Ljubljana, Slovenia}
\email{nicholas.martis@fmf.uni-lj.si}

\author[orcid=0000-0002-4989-2471]{R. J. Bouwens}
\affiliation{Leiden Observatory, Leiden University, Einsteinweg 55, 2333 CC Leiden, The Netherlands}
\email{bouwens@strw.leidenuniv.nl}

\author[orcid=0000-0001-9002-3502]{D. Marchesini}
\affiliation{Department of Physics and Astronomy, Tufts University, 574 Boston Avenue, Suite 304, Medford, MA 02155, USA}
\email{danilo.marchesini@tufts.edu}

\author[orcid=0000-0002-9330-9108]{A. Muzzin}
\affiliation{Department of Physics and Astronomy, York University, 4700 Keele St., Toronto, Ontario, M3J 1P3, Canada}
\email{muzzin@yorku.ca}

\author[orcid=0000-0001-5851-6649]{P. A. Oesch}
\affiliation{Department of Astronomy, University of Geneva, Chemin Pegasi 51, 1290 Versoix, Switzerland}
\affiliation{Cosmic Dawn Center (DAWN), Niels Bohr Institute, University of Copenhagen, Jagtvej 128, DK-2200 K{\o}benhavn N, Denmark}
\email{pascal.oesch@unige.ch}

\author[orcid=0000-0002-1714-1905]{K. A. Suess}
\affiliation{Department for Astrophysical \& Planetary Science, University of Colorado, Boulder, CO 80309, USA}
\email{suess@colorado.edu}

\begin{abstract}

We characterise the stellar mass assembly of galaxies during the first $\sim 700$~Myr
using full-depth JWST/MIRI imaging at 5.6--10\,$\mu$m, combining all publicly
available observations and 1.1--4.4\,$\mu$m NIRCam imaging across six legacy
fields. Our sample includes $185$ spectroscopically confirmed galaxies at
$z \sim 7.5$--$14.5$. At these redshifts MIRI probes the rest-frame optical,
which constrains the stellar mass. We median stack the sample in bins of redshift and absolute UV magnitude ($M_\mathrm{UV}$).
The spectroscopic redshifts prevent a single photometric band from mixing line dominated and continuum only measurements,
ensuring the correct interpretation of the observed colours. We find that the normalisation of the $M_*$--$M_\mathrm{UV}$ relation shows no significant evolution across $z \sim 7.5$--$14.5$ and lies up to $\sim1.0$~dex below the published JWST relations that reach $M_\mathrm{UV} = -20$. Adding archival NIRSpec
H$\beta$ and [\ion{O}{3}]$\lambda\lambda$4959,5007 fluxes to our stacked spectral energy distribution fits at $z \lesssim 9$ reduces the spread in stellar mass at $M_\mathrm{UV} = -20$ across star-formation histories (SFHs) by $\sim 25$--$45$\%. At these redshifts, the $M_*$--$L_\mathrm{UV}$ slopes of the stacks remain within $1\sigma$ of unity under four SFHs, with or without line constraints.
The dust-corrected UV-based specific star-formation rate shows no significant evolution with cosmic time at $\sim 33\,\mathrm{Gyr}^{-1}$ and is higher than the specific halo mass accretion rate at $z \lesssim 10$. These results suggest that the stellar mass per unit UV luminosity of early galaxies is established by $z \sim 14$ within the uncertainties, and more securely by $z \sim 10$, with young, bursty star formation dominating
the observed light, although outshining allows an older underlying component.

\end{abstract}


\section{Introduction}
\label{sec:intro}

The James Webb Space Telescope (JWST) has revealed an early emergence
and rapid mass assembly of galaxies. JWST NIRSpec spectroscopy has confirmed that
luminous galaxies were already in place at $z \sim 14$, less than $300$~Myr after
the Big Bang \citep{Carniani2024,Naidu2025}, with photometric candidates reported
at $z \sim 15$--$25$ \citep{Castellano2025,PerezGonzalez2025}. Other galaxies had assembled stellar masses of $\sim 10^{10}$--$10^{11}\,M_\odot$ and quenched
by $z \sim 5$--$7$ (within the first $\sim 1$~Gyr), having formed the bulk of
their stars at earlier epochs \citep{Carnall2023,deGraaff2025,2025ApJ...983...11W}.
Understanding early galaxy growth therefore requires constraining both how quickly
galaxies assembled their stellar mass and what mass was already in place at a
given redshift \citep{Bromm2011,Weibel2024,2025arXiv251209139S,2025ApJ...985...80R}.
Both questions depend on how reliably stellar masses can be inferred
from the observed light, i.e. on the mass to light ratio. That conversion is
particularly uncertain at high redshift, where bursty star formation
\citep{2018MNRAS.473.3717F,Dressler2024,Looser2025,2023MNRAS.521..497M,2023ApJ...955L..35S,2025ApJ...979..193C,2023MNRAS.525.3254S,2024A&A...686A.128C,2023A&A...677L...4P,2024MNRAS.533.1111E,2025ApJ...988L..10K,2025MNRAS.544.4551S,2025A&A...704A.290C}
enables young stars to outshine older populations, and where dust and nebular emission further complicate the mass determination.

Measuring the stellar mass requires moving beyond the rest-UV. In principle,
the rest-optical H$\alpha\,\lambda6563$, H$\beta\,\lambda4861$, and
[\ion{O}{3}]$\lambda\lambda$4959,5007 emission lines jointly constrain the recent
star-formation rate (SFR) and the ionising photon output, and allow the nebular excess in broadband filters to be separated from the underlying stellar continuum. The stellar
continuum redward of the Balmer break, emitted by the A-type and later stars
that dominate the mass budget, constrains the assembled stellar mass. Measured as
a function of rest-UV luminosity, this mass defines the stellar mass--UV luminosity
($M_*$--$L_\mathrm{UV}$ or $M_*$--$M_\mathrm{UV}$) relation, an empirical proxy
for the inverse of the star-forming main sequence (modulo dust attenuation and the UV
SFR timescale) that quantifies the stellar mass to UV light ratio of the population
\citep{2025ApJ...985...80R}. Its normalisation measures the stellar mass already
assembled per unit of ongoing star formation, and hence how early that mass was built
\citep{2025arXiv251209139S}. Its slope tests whether that ratio is constant across
luminosity, and hence whether the efficiency of the physical processes governing mass
assembly varies with mass.

To date, stellar mass measurements at $z \gtrsim 10$ have been
drawn almost entirely from NIRCam photometry or prism spectroscopy
\citep{2024A&A...686A.128C,2025ApJ...978...89H,2025ApJ...979..193C,2025arXiv251209139S,2026ApJ..1001...38T},
which at these redshifts cover mainly the rest-frame UV. In the rest-UV the
youngest stars outshine any older population, so broadband stellar masses,
and the inferred mass to light ratios, depend on the assumed star-formation
history (SFH) \citep{2022ApJ...927..170T,2024ApJ...961...73N,2025ApJ...978...89H}
and can be substantially underestimated
\citep{2023MNRAS.519.5859W,GimenezArteaga2024}. Extending the spectral energy
distribution (SED) redward of the Balmer break with rest-optical photometry
should reduce this degeneracy. The rest-frame $4000$~\AA\ continuum exits the
F444W bandpass at $z \sim 11$ and the coverage of the prism at $z \sim 12$,
and beyond those redshifts only MIRI reaches it. Where available, MIRI photometry shifts the inferred stellar masses (e.g. downward by $0.25$--$0.37$~dex at $4 < z < 9$, \citealt{2023ApJ...949L..18P}) and narrows the range allowed (for CEERS2-588, from $\log M_* = 8.1$--$9.5$ to $9.1 \pm 0.1$, \citealt{Harikane2026}), although in JADES, with its dense NIRCam medium-band coverage, the median shift at $z \lesssim 9$ is about $0.01$~dex \citep{2026arXiv260521599D,2026arXiv261240508J} and larger shifts are found only for the most massive galaxies \citep{2026arXiv261240508J}. At $z \gtrsim 10$, however, MIRI has so far constrained individual objects only
\citep[e.g.][]{AlvarezMarquez2026,Harikane2026,Witstok2025,Helton2025}.\footnote{The
literature masses quoted here and in Appendix~\ref{app:z10seds} are in the native
IMF of each study.}

Spatial resolution does not substitute for wavelength coverage. Integrated masses at $1 < z_\mathrm{phot} < 9$ are biased low by a median of $\sim 0.4$~dex
relative to spatially resolved estimates at specific star-formation rates above $\sim 10\,\mathrm{Gyr}^{-1}$ \citep{2026arXiv260935996J}, and pixel by pixel fitting mitigates outshining at low stellar masses ($\log M_* < 8$; \citealt{2026arXiv260115963H}). At $z > 7$, however, resolved and integrated masses differ by $\lesssim 0.1$~dex, likely because NIRCam no longer samples the rest-frame near-infrared \citep{2026arXiv260115963H}.

The rest-optical properties of galaxies at $z \sim 7.5$--$14.5$ have not yet been measured with MIRI at the population level. Sufficiently deep, wide-area MIRI coverage has only recently been assembled across multiple legacy fields
\citep[e.g.][]{2024ApJ...976..224A,2025A&A...696A..57O,2025AJ....170..300B}.
In parallel, large spectroscopic campaigns, among them JADES
\citep{2026ApJS..283....6E,2026MNRAS.tmp..935C,2026MNRAS.tmp..886S},
CEERS \citep{2025ApJ...983L...4F}, GLASS \citep{2022ApJ...935..110T}, UNCOVER
\citep{2024ApJ...974...92B}, RUBIES \citep{2025A&A...697A.189D}, CAPERS
\citep{2024jwst.prop.6368D,2026arXiv261012322D}, MoM \citep{2024jwst.prop.5224O},
and SAPPHIRES \citep{2024jwst.prop.6434E}, have delivered spectroscopic redshifts for many galaxies in these legacy fields \citep[e.g.][]{2026ApJ..1001...38T}. Those spectroscopic redshifts allow broadband MIRI fluxes to be interpreted as specific rest-frame optical features.

In this paper we measure the rest-optical properties of the spectroscopically
confirmed population at $z \sim 7.5$--$14.5$ with full-depth MIRI mosaics that
we construct in six of these JWST legacy fields (Abell\,2744, CEERS, COSMOS,
GOODS-N, GOODS-S, and UDS), combined with deep NIRCam imaging. Spectroscopic
redshifts place known rest-frame features in each MIRI band and remove photometric
interlopers. Spectroscopic confirmation preferentially targets UV-bright systems, yet the selection probes the population of interest (Section~\ref{sec:young})
because the excess of UV-bright galaxies proposed at $z > 10$ \citep[e.g.][]{2022ApJ...940L..14N,Castellano2023,2023ApJ...946L..13F,2024ApJ...969L...2F,2023ApJS..265....5H,Harikane2024,2024ApJ...965...98C,2024MNRAS.527.5004M,2025ApJ...992...63W}
lies precisely in this regime. Drawing the sample from six independent sightlines
reduces the cosmic variance to which such rare, luminous galaxies are most
susceptible \citep{Trenti2008,Moster2011,Jespersen2025}.

We extract neighbour deblended photometry and median stack the sources in four
redshift bins, three chosen so that one strong line falls in F560W and a fourth in which the MIRI bands measure mainly the rest-optical continuum. Across these bins we measure the $M_*$--$M_\mathrm{UV}$ relation and the specific star-formation rate (sSFR),
modelling the stacks under four SFHs and incorporating archival
NIRSpec H$\beta$ and [\ion{O}{3}] fluxes where measured. Combined, these measurements
constrain both the timing and the mode of stellar mass assembly in the typical galaxy
within the first $\sim 700$~Myr of cosmic history.

This paper is organised as follows: Section~\ref{sec:data} describes the
NIRCam and MIRI imaging, the spectroscopic sample, and the archival NIRSpec
emission-line measurements. Section~\ref{sec:methods} details the image reduction,
the neighbour deblended photometry, the median stacking, and the SED fitting
of the stacks and of the individual sources. Section~\ref{sec:results} presents
the $M_*$--$M_\mathrm{UV}$ relation and the sSFR. Section~\ref{sec:discussion}
discusses the implications, including model comparisons and MIRI depth
requirements. Section~\ref{sec:conclusions} concludes. Throughout we adopt a
\citet{2020A&A...641A...6P} cosmology, AB magnitudes \citep{1983ApJ...266..713O}, and
a \citet{2001MNRAS.322..231K} initial mass function (IMF).

\section{Data}
\label{sec:data}

\begin{figure*}
  \centering
  \includegraphics[width=0.9\textwidth]{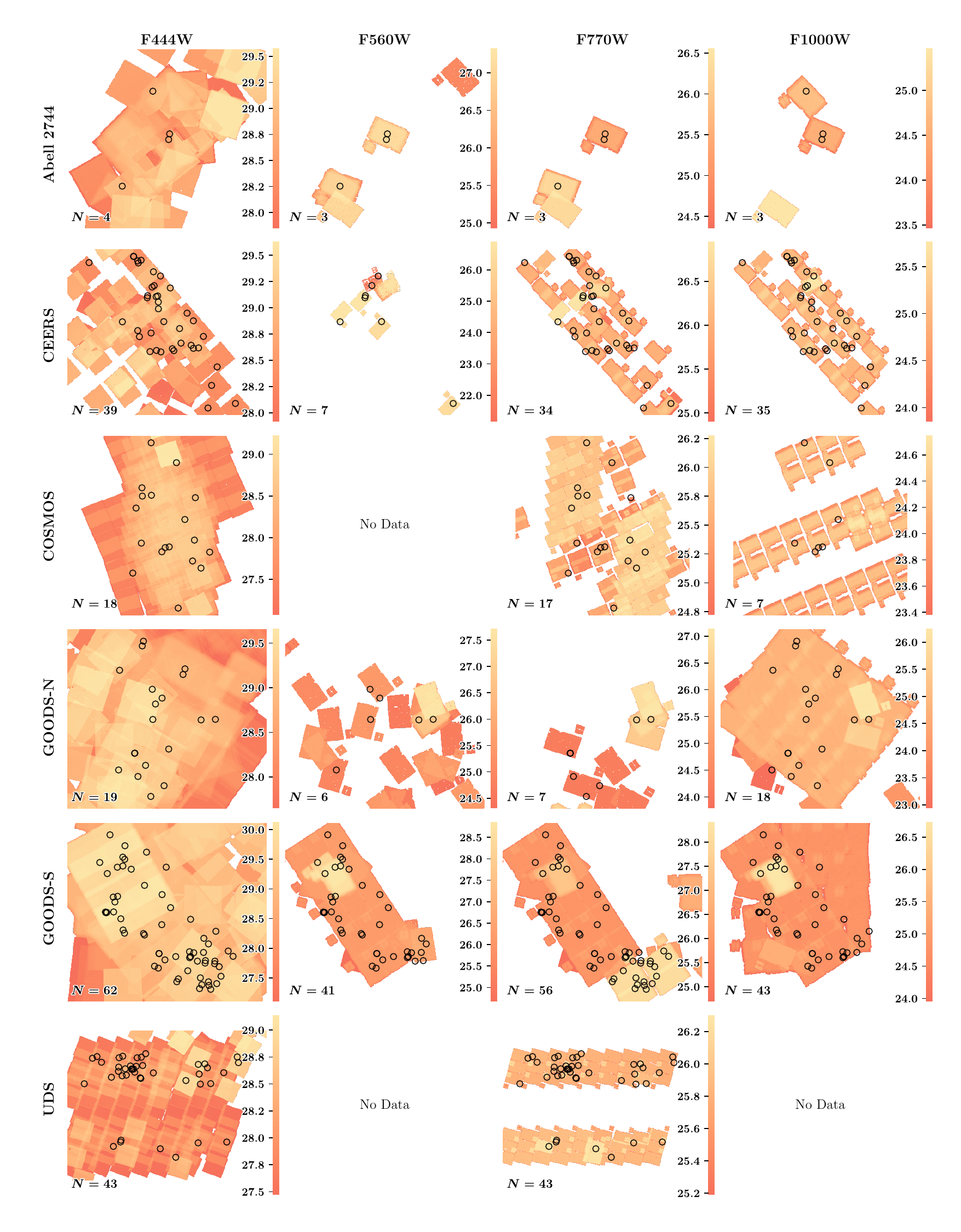}
  \caption{Total point source $5\sigma$ depth maps (AB mag; Section~\ref{sec:images})
  for each field and band. Circles mark the sample sources, and $N$ is their number
  within each footprint.}
  \label{fig:depth5sig_mag_grid_n4}
\end{figure*}

This study uses deep MIRI imaging at 5.6, 7.7, and 10\,$\mu$m, which reaches
the rest-frame optical at $z \gtrsim 7.5$, where the strong nebular emission
lines and the stellar continuum fall. We pair it with NIRCam imaging from $1.1$
to $4.4\,\mu$m, which samples the blue rest-frame optical at $z \lesssim 10$ and the rest-frame UV at $z \sim 7.5$--$14.5$, the latter tracing recent, largely unobscured star formation. We assemble these data across six wide-area extragalactic legacy fields
(Abell\,2744, CEERS, COSMOS, GOODS-N, GOODS-S, and UDS). For F444W and the three
MIRI bands each mosaic reaches the full depth of the programmes that contributed to it, and those $5\sigma$ depths vary substantially across fields and bands (Figure~\ref{fig:depth5sig_mag_grid_n4}). Alongside the imaging we use NIRSpec emission-line measurements (Section~\ref{sec:lines}).

\subsection{Imaging}
\label{sec:images}

The NIRCam filter set contains F115W, F150W, F200W, F277W, F356W, and F444W, and the MIRI set F560W, F770W, and F1000W. F770W covers all six fields, F1000W is absent in UDS, and F560W is absent in COSMOS and UDS (Figure~\ref{fig:depth5sig_mag_grid_n4}). For the
five bluer NIRCam bands (F115W--F356W) we use images from the DAWN JWST Archive (DJA; \citealt{2023ApJ...947...20V})\footnote{\label{fn:dja}\url{https://dawn-cph.github.io/dja/index.html}},
which provides uniformly reduced mosaics across all fields. However, the DJA mosaics do not yet include all public observations, and for F444W (the band to which all other bands are tied, Section~\ref{sec:indphot}) and the three MIRI bands we reprocess every publicly available observation
covering the source positions ourselves, using data available through February
2026. The imaging draws on a large number of JWST programmes across these fields, including PEARLS \citep[GTO\,1176;][]{2023AJ....165...13W},
GLASS \citep[ERS\,1324;][]{2022ApJ...935..110T},
CEERS \citep[ERS\,1345;][]{2025ApJ...983L...4F}, JADES
\citep[GTO\,1180/1181;][]{2026ApJS..283....6E,2026arXiv260115954J},
NGDEEP \citep[GO\,2079;][]{2024ApJ...965L...6B}, UNCOVER
\citep[GO\,2561;][]{2024ApJ...974...92B}, PANORAMIC
\citep[GO\,2514;][]{2025ApJ...979..140W}, MEGA \citep[GO\,3794;][]{2025AJ....170..300B}, PRIMER \citep[GO\,1837;][]{2021jwst.prop.1837D},
COSMOS-Web \citep[GO\,1727;][]{Casey2023}, and SAPPHIRES
\citep[GO\,6434;][]{2024jwst.prop.6434E}. The complete list of programmes contributing to the F444W and MIRI mosaics, with their principal investigators, is given in the Acknowledgements.

In F560W, F770W and F1000W the mosaics cover $132$, $502$ and $374$~arcmin$^2$,
with median total point source $5\sigma$ limits of $26.1$, $25.9$ and $24.7$~mag,
respectively (Figure~\ref{fig:depth5sig_mag_grid_n4}), including point source aperture corrections for a $0.145\arcsec$ radius (Section~\ref{sec:indphot}) of $0.83$, $1.09$ and $1.36$~mag ($0.49$~mag for the F444W map). Of that area, $70$, $158$ and $5.3$~arcmin$^2$ reach fainter than $26$~mag in total point source depth.
\subsection{Sample selection}
\label{sec:sources}

Every source has a spectroscopic redshift, which fixes the rest-frame wavelengths sampled by each band. The source list is drawn from the DJA\footref{fn:dja} \textsc{msaexp} emission-line catalogue (v4.4; \citealt{msaexp,2024Sci...384..890H,2025A&A...697A.189D}), which compiles publicly available JWST/NIRSpec spectroscopy across these programmes. We select the 378 unique
sources with $z_\mathrm{best} \geq 7.5$, of which 288 fall within the NIRCam imaging
footprints of the six fields. To these we add seven $z = 9.4$--$14.2$ sources from
a published compilation \citep{2026ApJ..1001...38T}, forming a parent catalogue of
295 sources. Of the 288 drawn from the archive, 287 carry its highest quality grade.
The single exception is MoM-z14 \citep{Naidu2025}, the highest redshift object in the
sample, whose catalogued redshift is based on the continuum break alone.

Redshifts measured from the Lyman break alone are the least secure, since
unmodelled damping wing absorption smooths the break and biases such fits high
at $z > 10$, by $\langle\Delta z\rangle = 0.14$ \citep{Heintz2026}. We audited the redshifts before applying the cuts below, adopting line based measurements where they exist, and updated 19 of those in the final sample (Appendix~\ref{app:zaudit}).
Among these updates, GS-z11-0 is measured at $z = 11.1221$ from its ALMA [\ion{O}{3}]\,$88\,\mu$m detection \citep{Witstok2025}, $0.27$ below the break based value, and MoM-z14 at $z = 14.44$ from five rest-UV emission lines (among them \ion{N}{4}], \ion{C}{4}, and \ion{C}{3}], each at
$\sim 3\sigma$; \citealt{Naidu2025}).

Of the 295 sources, 214 have MIRI imaging in at least one of F560W, F770W, or
F1000W, and we apply four further cuts to these 214 to define the analysis sample.
The first, on the quality of the MIRI and NIRCam photometry, removes thirteen sources, nine with no finite calibrated flux in any MIRI band or with missing or contaminated NIRCam photometry, and four by visual inspection of the MIRI stamps for residual background on mosaic edges or contamination from bright neighbours. To ensure a reliable $M_\mathrm{UV}$, the second cut requires a combined signal to noise ($\mathrm{S/N}$) $\geq 3$ across three bands, i.e. the band nearest rest-frame $1500$~\AA\ clear of the Lyman break and the next two redder bands, and removes four sources. The third keeps only members of the four stacking redshift bins (Section~\ref{sec:zbins}) and removes nine sources that fall in the gaps between them. The fourth removes
three spectroscopically confirmed little red dots, two showing a broad H$\beta$
component \citep{2026Natur.656..329N,2025ApJ...989L...7T} and the third identified
by its V-shaped continuum from the rest-frame ultraviolet to the optical and
compact F444W morphology \citep{2026MNRAS.551g1567D}. Unconfirmed active galactic nucleus (AGN) and photometric little red dot candidates are retained and tested in Appendix~\ref{app:agn}.
These cuts leave a final sample of $185$ sources spanning $z \sim 7.5$--$14.5$, with
4 in Abell\,2744, 39 in CEERS, 18 in COSMOS, 19 in GOODS-N, 62 in GOODS-S, and 43
in UDS. No single field dominates the sample, which mitigates cosmic variance in the
population level averages.

\subsection{Emission lines}
\label{sec:lines}

Alongside the photometry, the SED modelling uses the NIRSpec line
measurements of the archive, taken from the same compilation as the redshifts
(Section~\ref{sec:sources}), and they enter only below $z = 9.03$ (i.e. in the two redshift bins where H$\beta$ and [\ion{O}{3}] fall in F444W, Section~\ref{sec:zbins}). A spectrum
is used only if it carries the highest quality grade, overlaps F444W by more
than $95$\% and reaches $\mathrm{S/N} > 5$ in that band. These measurements are used in terms of the fraction of the F444W band flux from H$\beta$ and [\ion{O}{3}]$\lambda\lambda$4959,5007 (hereafter the line fraction), and lines too faint to detect contribute at their measured values with their
own uncertainties. The line contribution and the total flux are measured from the
same spectrum after passing it through the F444W response, so that the absolute flux
calibration and slit losses cancel. This fraction of the F444W band flux is then carried onto the photometry, where the measured F444W flux density fixes the scale (Section~\ref{sec:twostates}). The cancellation requires the line and the continuum emission to be distributed alike within the slit, and applying the fraction to the total F444W photometry further assumes no large radial equivalent width gradient outside the slit.

Where a galaxy has more than one spectrum we average the fractions with
inverse-variance weights, preferring the prism and using the G395M and G395H gratings where the prism is unavailable. Of the $144$ galaxies below $z = 9.03$, $117$ retain a usable line fraction,
$109$ of them from prism spectra and $8$ from gratings. Of the remaining $27$, $25$
lack a spectrum meeting the quality, coverage, and $\mathrm{S/N}$ requirements, and two are noisy spectra with measured fractions above $100$\%, which we discard as unphysical. For $30$ of the $117$, all at $z > 7.95$ in the $z = 7.50$--$8.40$ bin, the integrated F410M$-$F444W colour of the DJA catalogue photometry provides an independent photometric estimate of the line fraction, which differs from the spectral estimate by a median of $0.4$\% of F444W with a scatter of $12$\%, confirming no systematic bias when transferring the slit fraction to total photometry.

\section{Methods}
\label{sec:methods}

The measurements proceed in four steps, starting with the reduction of the F444W and MIRI mosaics (Section~\ref{sec:imred}). The NIRCam imaging is then homogenised, and every source is measured individually in all available bands, on neighbour subtracted images, in a common aperture, and with empirically calibrated uncertainties (Section~\ref{sec:indphot}). Next, the sample is median stacked in bins of redshift and UV luminosity (Section~\ref{stacking}). Finally, we fit the stacked and individual photometry with stellar population models under four SFHs (Section~\ref{sec:sed}).

\subsection{Imaging reduction}
\label{sec:imred}

The mosaics we reduce ourselves (F444W, F560W, F770W, and F1000W;
Section~\ref{sec:images}) were constructed with \textsc{grizli} \citep{Grizli}, supplemented by a post processing chain tailored to the MIRI imaging. We build a hot pixel mask from the images of all contributing programmes and apply it to the rate level products. We then subtract the background and apply a custom cosmic ray rejection step with a weight-adaptive significance threshold, which is raised both in shallow regions of the mosaic, where the blotted reference is noisier, and in deep regions, where genuine faint sources grow in significance.
The hot pixel and cosmic ray correction parameters are tuned per band to follow
the increasing thermal background toward longer wavelengths. The final MIRI mosaics
are drizzled to the same $40$~mas pixel scale as the NIRCam mosaics and registered to
the F444W astrometric grid.

\subsection{Individual photometry}
\label{sec:indphot}

\begin{figure}
  \centering
  \includegraphics[width=0.95\columnwidth]{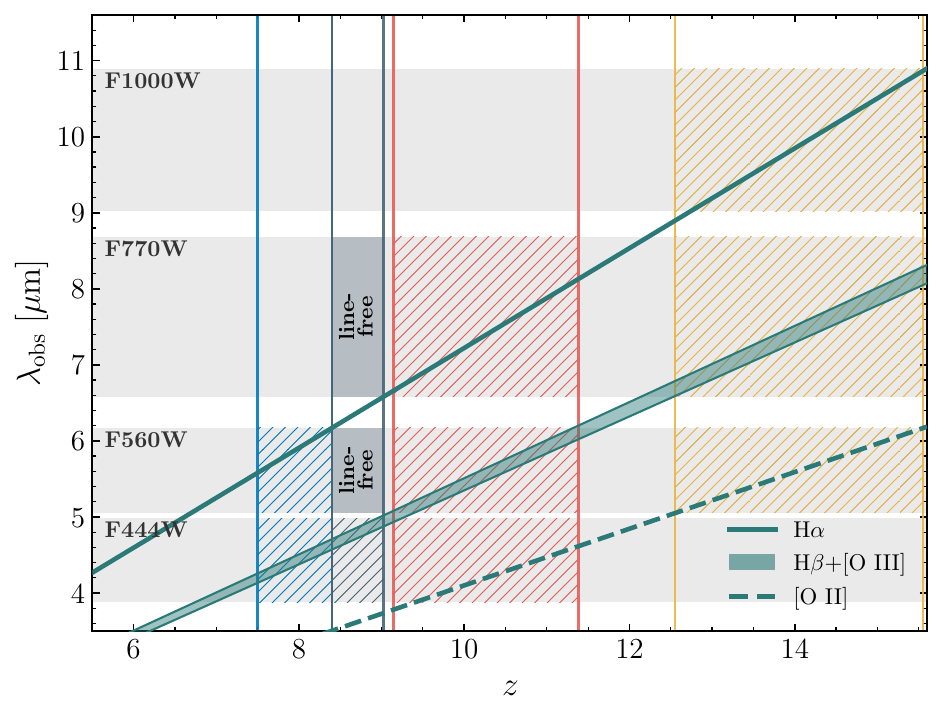}
  \caption{Observed wavelength of the rest-frame optical emission
  features as a function of redshift. Grey
  horizontal bands mark the F444W, F560W, F770W, and F1000W bandpasses, with
  edges at $50$\% of peak transmission. Solid vertical line pairs mark the edges
  of the four redshift bins, colour coded blue ($z = 7.50$--$8.40$), dark grey
  ($z = 8.40$--$9.03$ continuum bin), red ($z = 9.14$--$11.38$), and yellow
  ($z = 12.55$--$15.55$). Hatching marks the filter cells where a feature lies within
  the band for at least $20$\% of the bin's redshift extent.}
  \label{fig:jwst_emission_lines_obswave_vs_z}
\end{figure}

\paragraph{NIRCam} The mosaics are first resampled to a common $40$~mas pixel scale and background subtracted.
To ensure consistent aperture corrections and colour measurements across the
full NIRCam wavelength range, the five bluer bands (F115W--F356W) are then
convolved to the F444W point spread function (PSF). The matching kernels are
constructed from the corresponding \textsc{webbpsf} models \citep{2014SPIE.9143E..3XP} with \textsc{pypher} \citep{2016A&A...596A..63B}.

Every source is then cleaned of neighbouring
sources, band by band, with \textsc{mophongo}
\citep{2006ApJ...649L..67L,2010ApJ...708L..26L,2010ApJ...716L.103L,2013ApJ...777L..19L,2015ApJS..221...23L}.
It builds a template for each source from the surface brightness profile measured on a high-resolution prior image (the DJA F200W mosaic at its native resolution, and on the same $40$~mas pixel grid). The templates are matched to the resolution of the image being measured, using the PSF reconstructed at
the position of that source, and fitted simultaneously to the observed pixels.
The best-fit models of the neighbouring sources are then subtracted, leaving the
target in place for photometry. The prior source catalogue is constructed by running
\textsc{sextractor} \citep{1996A&AS..117..393B} on the F200W image. We deblend
every band, including those where the NIRCam PSF is sharp enough that most sources
are isolated, making sure that all nine bands pass through the same chain and the colours do not depend on which bands were cleaned. The effect in NIRCam is usually small but non-zero, as Figure~\ref{fig:deblend_gds8} shows band by band for GDS8, a GOODS-S source at $z = 9.70$ (Appendix~\ref{app:deblend}). Among the NIRCam bands the subtraction is most critical in F444W, where the aperture to total correction is measured, because unsubtracted neighbour flux in that band would shift all bands uniformly and change the stellar masses.

Each source is covered by a different set of exposures at different roll angles, and the effective PSF varies across the mosaics. \textsc{mophongo} reconstructs the PSF at each source position by rotating the PSF model of the band to the position angle of each exposure and coadding the rotated models, weighted by the local coverage. The PSF models are taken from \textsc{webbpsf} in the NIRCam bands, matched to F444W for the five bluer bands, and constructed from stars in the MIRI bands (see below). The reconstructed PSFs are used for the template fits and, in MIRI, for the aperture corrections.

\begin{figure}
  \centering
  \includegraphics[width=\columnwidth]{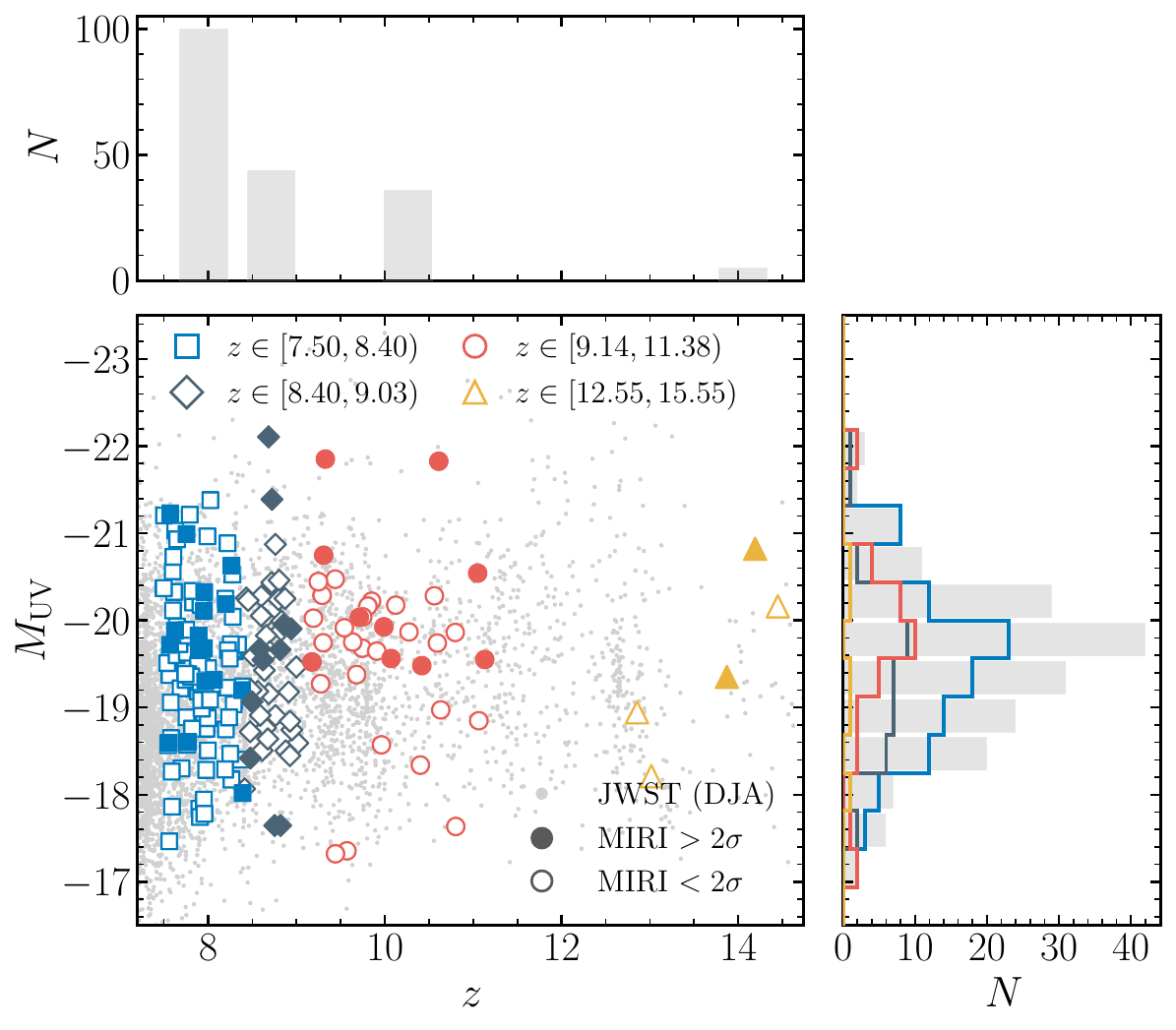}
  \caption{$M_\mathrm{UV}$--redshift distribution of the full spectroscopic
  sample. Coloured symbols show our sources, filled where detected at $>2\sigma$ in
  at least one MIRI band (F560W, F770W or F1000W) and open otherwise. For comparison,
  light grey points show JWST sources from the DAWN JWST Archive\footref{fn:dja}
  with NIRSpec redshifts of the highest quality grade or, in our six fields,
  photometric redshifts uncertain by less than $\sim 0.5$. Their $M_\mathrm{UV}$ is
  taken from the band nearest rest-frame $1500$~\AA, and lensed sources are corrected
  for magnification as in Section~\ref{sec:indphot}. The top panel shows the number
  of our sources in each redshift bin, and the \mbox{right-hand} panel the $M_\mathrm{UV}$
  distribution of the full sample (grey) and of each redshift bin (coloured).}
  \label{fig:muv_z_joint}
\end{figure}

\begin{figure}
  \centering
  \includegraphics[width=\columnwidth]{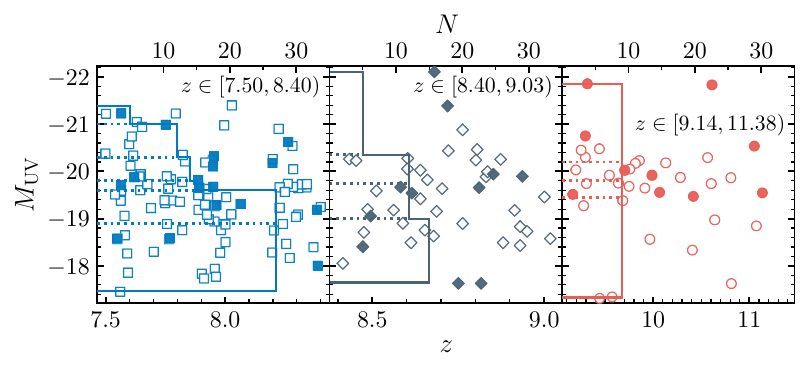}
  \caption{$M_\mathrm{UV}$--redshift distribution of the members of the three
  redshift bins stacked in $M_\mathrm{UV}$ sub-bins, $z = 7.50$--$8.40$, the
  $z = 8.40$--$9.03$ continuum bin and $z = 9.14$--$11.38$ from left to right,
  with symbols as in Figure~\ref{fig:muv_z_joint}. The step outline, in the colour of
  each bin, spans the luminosity range of each sub-bin, and its length, read on the
  shared top axis, gives the number of members. Dotted lines mark the sub-bin edges
  (Appendix~\ref{app:stamp_subbins} and Table~\ref{tab:phot_muv}).}
  \label{fig:muv_z_subbins}
\end{figure}

We then measure the aperture flux of each target on the neighbour subtracted stamp of that band, in a circular aperture of radius $0.145\arcsec$ (equal to the F444W FWHM\footnote{\url{https://jwst-docs.stsci.edu/jwst-near-infrared-camera/nircam-performance/nircam-point-spread-functions}}). The source positions are the light centroids measured in each band, verified by visual inspection against the positions fitted by \textsc{mophongo}. Where the inspection does not support the centroid, we keep the fitted position. The aperture flux is converted to a total flux in two steps, from aperture
to Kron to total \citep[following][]{2003AJ....125.1107L}, using the Kron radius measured on the cleaned F444W stamp of that source together with the encircled energy profile of the PSF. The correction is measured on the same pixels as the F444W aperture flux, which keeps the two consistent. This single correction derived from F444W is applied in all six bands, because it is a property of the source light profile, not of the band. It determines the total flux normalisation without affecting the measured colours.
For $17$ sources with a Kron measurement compromised by a bright neighbour or by a failed template fit, the correction is measured on a neighbour masked cleaned stamp with a finer background mesh.

\paragraph{MIRI} The source list from the neighbour subtracted F444W images is used as a prior
to clean the three MIRI mosaics (F560W, F770W, F1000W), where source blending is more
severe because of the larger PSF. We construct empirical MIRI PSFs from isolated stars in our mosaics, because purely synthetic \textsc{webbpsf} models underestimate the aperture corrections. For each band we stack the profiles of the stars and fit the stack with a drizzle matched synthetic core, convolved with a Gaussian except in
F560W, plus a broad Gaussian halo.

The source positions are those fitted by \textsc{mophongo} (median shifts of $1.2$--$1.7$ pixels of $40$~mas), verified by visual inspection against independent \textsc{sep} \citep{2016JOSS....1...58B} centroids. We then measure the fluxes on the neighbour subtracted stamps, in the same aperture as in the NIRCam bands. The total MIRI flux of each source is the sum of two parts, the flux of the fitted \textsc{mophongo} model within the aperture, scaled to total, and the residual (the cleaned stamp minus that model). The scaling to total uses the F444W Kron radius, because a Kron radius measured in MIRI is less robust when the rest-frame optical morphology differs from the F444W continuum. We scale the model flux with a Kron aware correction, $C_\mathrm{tot} = a_\mathrm{PSF}\,t_\mathrm{F444W}$, in which the \textsc{mophongo} PSF aperture correction $a_\mathrm{PSF}$, built from those empirical PSFs, first converts it to the flux within the same aperture at F444W resolution, and the Kron correction $t_\mathrm{F444W}$ of the NIRCam bands, measured on the cleaned F444W stamps, then scales it to total. We sum the residual over the union of the F444W segmentation footprint of the source and the aperture, and this sum requires no scaling to total since it already covers the footprint of the source.

The steps above tie all nine bands to the F444W resolution and to one Kron correction, measured in F444W, with only the aperture correction to that resolution differing from band to band. The rest-frame optical colours that determine our stellar population measurements are therefore measured consistently across the NIRCam$+$MIRI wavelength coverage.

\paragraph{Foreground extinction and lensing} We then correct every band for Milky Way foreground extinction \citep{2007ApJ...663..320F},
with the reddening $E(B-V)$ taken from the \citet{1998ApJ...500..525S} dust
maps with the \citet{2011ApJ...737..103S} recalibration. The correction is small, with a median of $0.6$\% at F115W and less than $0.1$\% in the MIRI bands. The sources in the Abell\,2744 field lie behind the foreground galaxy cluster, and we correct them for lensing magnification using the per source magnification $\mu$ from version $1.1$ of the UNCOVER strong lensing model \citep{2023MNRAS.523.4568F,2024ApJS..270....7W}, as listed in the DR3 UNCOVER and MegaScience catalogue release \citep{2024ApJ...976..101S}. The magnifications are
$\mu = 1.5$--$3.9$ for the Abell\,2744 sources that enter the final sample.

\paragraph{Error budget}
Pipeline variance maps do not include the correlated noise introduced by drizzling and
detector level effects such as scattering and charge migration, and for faint MIRI sources they
underestimate the noise by a factor of $\sim 3$ \citep{2026arXiv260217329J}. We estimate the flux uncertainties empirically in every band, with NIRCam and MIRI following a common method. We place empty apertures of the photometry radius, $0.145\arcsec$, on a fixed non-overlapping grid across the source masked, noise normalised maps, and measure the $3\sigma$ clipped standard deviation of all the apertures in the exposure zone\footnote{An exposure zone is the part of the mosaic observed by one combination of programmes and exposure times.} of the source. The $1\sigma$ depth at the source is this deviation divided by the square root of the local weight (the median over $9 \times 9$ pixels at the source). In zones in which the noise varies with the weight, we take the deviation as a function of the weight.

In every band the flux error is the depth scaled by the corrections applied to the flux (aperture to total, Milky Way extinction, and, for Abell\,2744, lensing). In MIRI we add in quadrature a second term for the noise of the residual summed over the footprint of the source. This term is the depth scaled from the aperture area to the footprint area, by the square root of the ratio of the two areas and by an empirical factor that accounts for correlated noise growing faster with area than that square root. Like the residual flux, the term is corrected for Milky Way extinction and lensing but not scaled to total. We include no source Poisson\footnote{For the brightest members of each MIRI band, including it would widen the error by up to about $1.0$\%.} term in the uncertainties, because the $5$\% fractional error floor, added in quadrature to all the catalogue errors, covers that term.

\paragraph{UV absolute magnitudes}
We measure the rest-frame UV absolute magnitude $M_\mathrm{UV}$ of each source at $1500$~\AA\ from the NIRCam band with the closest pivot wavelength, and move to the next redder band when the Lyman break falls inside that band or the source has no usable detection in it. At the redshifts probed the adopted band is typically F150W or F200W. At a UV
slope of $-2.3$ and with no colour term applied, the band choice contributes a median
of $0.035$~mag and at most $0.18$~mag to any $M_\mathrm{UV}$ we quote.

\subsection{Stacked SEDs and photometry}
\label{stacking}

\subsubsection{The redshift bins}
\label{sec:zbins}

Following neighbour subtraction, we construct median stacks of the sources in
four redshift bins, from the individual photometry in the NIRCam bands and from the
cleaned stamps in MIRI. Three are chosen so that one of [\ion{O}{2}]$\lambda$3727,
[\ion{O}{3}]$\lambda\lambda$4959,5007$+$H$\beta$, or H$\alpha$ falls within F560W, the narrowest of our three MIRI passbands, capturing that line in
emission. The fourth is a continuum bin, chosen at a redshift where H$\alpha$ falls
outside the high-transmission cores of the MIRI passbands, so that all three MIRI
bands sample mainly the continuum. Figure~\ref{fig:jwst_emission_lines_obswave_vs_z}
shows the observed wavelengths of
the strong rest-optical features as they shift across the F444W and MIRI bandpasses
with redshift.

The four bins, labelled by their median redshift $\langle z \rangle$, are:
\begin{itemize}
  \item $z = 7.50$--$8.40$ ($\langle z \rangle = 7.9$): [\ion{O}{2}] in F356W,
        [\ion{O}{3}]$+$H$\beta$ in F444W,
        H$\alpha$ in F560W.
  \item $z = 9.14$--$11.38$ ($\langle z \rangle = 9.8$): [\ion{O}{2}] near the F356W--F444W boundary,
        [\ion{O}{3}]$+$H$\beta$ in F560W,
        H$\alpha$ in F770W.
  \item $z = 12.55$--$15.55$ ($\langle z \rangle = 13.9$): [\ion{O}{2}] in F560W,
        [\ion{O}{3}]$+$H$\beta$ in F770W,
        H$\alpha$ in F1000W.
  \item $z = 8.40$--$9.03$ ($\langle z \rangle = 8.7$, the continuum bin): [\ion{O}{3}]$+$H$\beta$ in F444W. H$\alpha$ falls between F560W and F770W, where both bands transmit less than half of their peak, and we therefore treat all three MIRI bands as free of strong lines. This bin is our most direct probe of the stellar mass and our primary reference bin.
\end{itemize}

Hereafter, $z \lesssim 9$ refers to the two lowest redshift bins and $z \lesssim 10$ to the three lower redshift bins. The bins leave two gaps, at $z = 9.03$--$9.14$ and $z = 11.38$--$12.55$, in which sources do not satisfy the selection criterion (see below) for either a line or the continuum bin. Five of the nine sources excluded by the binning fall in the first gap and four in the second. The $M_\mathrm{UV}$--redshift distribution of the full sample is shown in Figure~\ref{fig:muv_z_joint}.

\begin{figure}
  \centering
  \includegraphics[width=0.9\columnwidth]{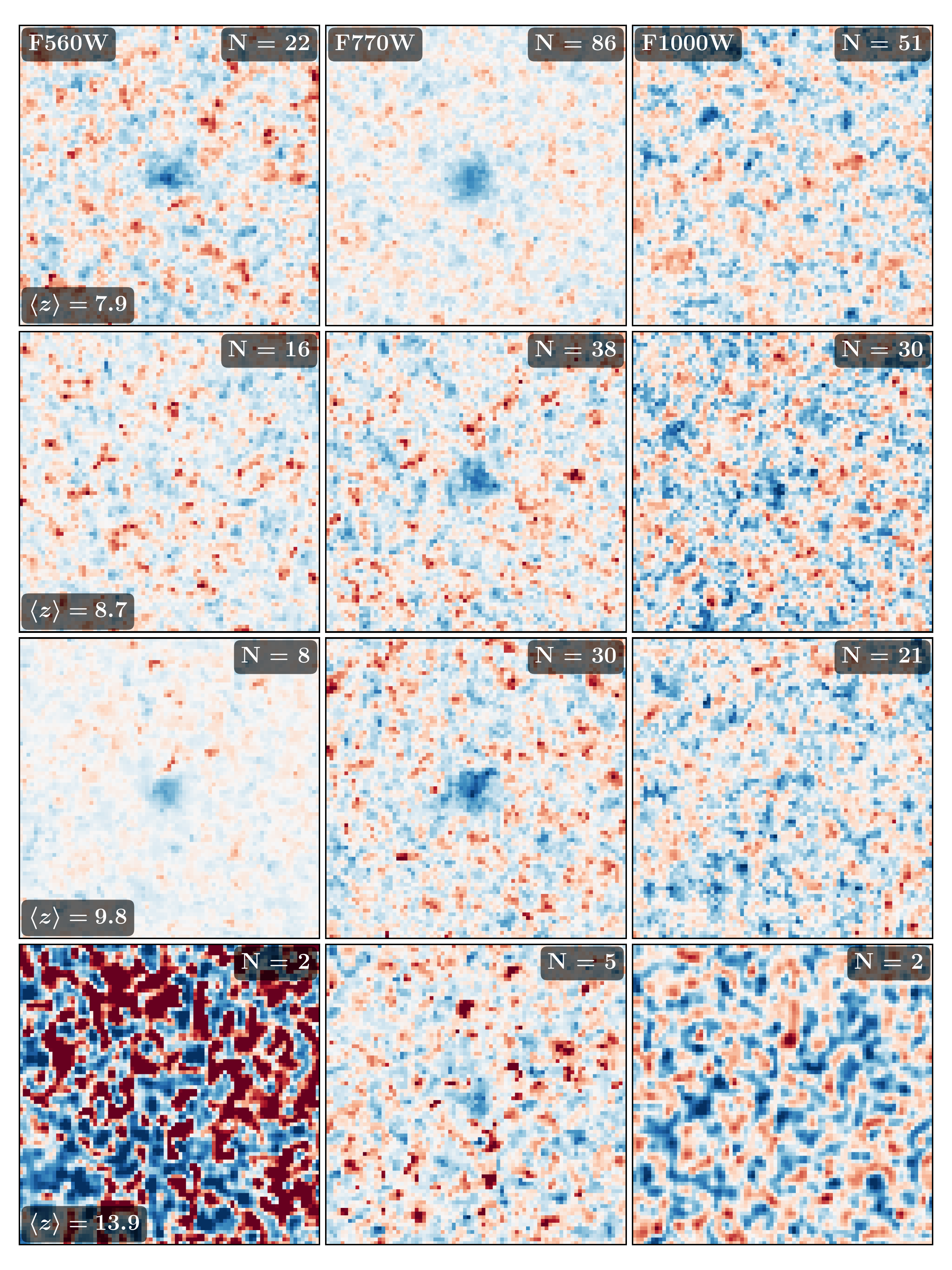}
  \caption{Median stacked MIRI images for the four redshift bins. Rows correspond
  to the redshift bins $z = 7.50$--$8.40$, $z = 8.40$--$9.03$, $z = 9.14$--$11.38$
  and $z = 12.55$--$15.55$ from top to bottom. Columns show the three MIRI bands
  F560W, F770W and F1000W from left to right. The number of sources contributing
  to each stack is indicated in the upper right of each panel ($N$). Each row
  is annotated at the lower left with its bin median redshift. Each panel is
  $3.24\arcsec \times 3.24\arcsec$, with north up and east left.}
  \label{fig:stacks_zbins}
\end{figure}

\begin{figure}
  \centering
  \includegraphics[width=0.9\columnwidth]{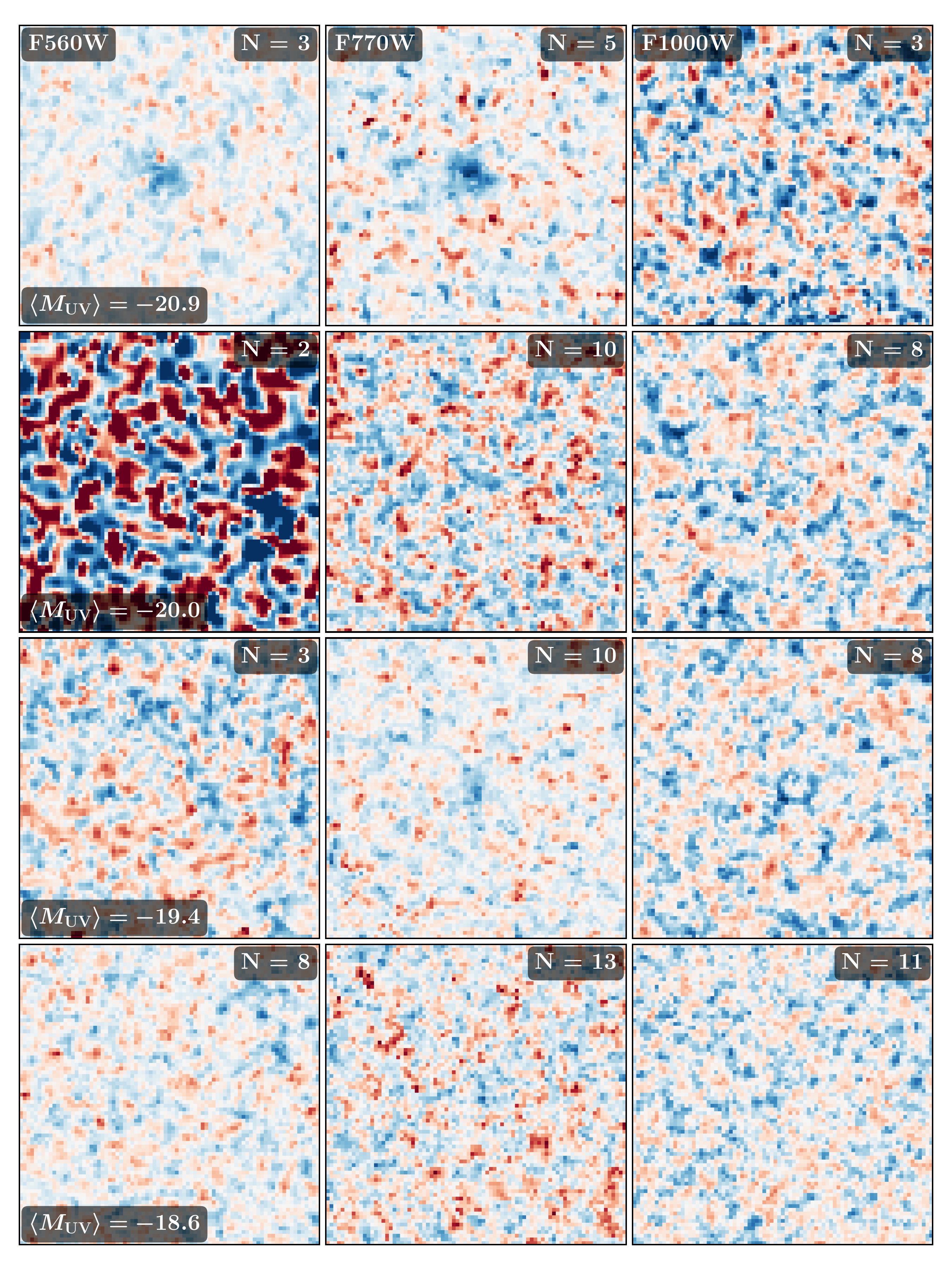}
  \caption{As Figure~\ref{fig:stacks_zbins}, for the $z = 8.40$--$9.03$ continuum bin
  subdivided by $M_\mathrm{UV}$, rows from brightest (top) to faintest (bottom), each
  annotated with its median $M_\mathrm{UV}$ value.}
  \label{fig:stacks_muv_fiducial}
\end{figure}

To study the dependence of the stellar mass on
$M_\mathrm{UV}$ we subdivide three of the bins in UV luminosity, the continuum
bin into four $M_\mathrm{UV}$ sub-bins (containing $5$, $12$, $12$, and $15$ galaxies from brightest to faintest), the $z = 7.50$--$8.40$ bin into six and
the $z = 9.14$--$11.38$ bin into four (Figure~\ref{fig:muv_z_subbins} and Appendix~\ref{app:stamp_subbins}).

Stack membership follows the F560W core, defined where transmission is more than $50$\% of peak. Under this criterion, each emission-line bin requires its targeted
line inside the F560W core (with flux-weighted transmission at least $0.5$ for
[\ion{O}{3}]$+$H$\beta$), whereas the continuum bin requires no strong line
in the cores of F560W and F770W. The gaps between our four redshift bins and their irregular edges are the result of this selection criterion. In the $\langle z \rangle = 9.8$ bin, the F560W stamp of a member is stacked only if H$\beta$ and both [\ion{O}{3}] lines lie inside that core at the redshift of that member, which removes one stamp. The selection criterion is critical for the MIRI bands, where a red F444W$-$F560W colour is degenerate between a strong Balmer break redshifted
into F560W at $z \sim 13$--$16$ and H$\beta$+[\ion{O}{3}] entering the band
at $z \sim 9.6$--$11$ \citep{2026arXiv260217329J}. Only the spectroscopic redshift,
applied source by source, identifies which feature each stack contains. Even at
the correct redshift, underestimated emission-line strengths, mistaken for an older
continuum, can inflate individual stellar masses by $\sim 0.7$~dex with wide bands
alone, and the inferred $z > 5$ stellar mass density by up to a factor of $2$--$3$
\citep{2024ApJ...967L..17S}.

\subsubsection{Stacking}
\label{sec:stackproc}

Within each bin (and each $M_\mathrm{UV}$ sub-bin), we combine the NIRCam and MIRI data differently, according to whether the individual sources are detected in each instrument.
We combine by median, which keeps the stacks robust to rare interlopers. Before
median combining, we place the NIRCam flux densities and the MIRI stamps on
a common scale so that bright sources do not dominate the stacks. For each source,
we divide the individual NIRCam flux densities and the cleaned MIRI stamps by its flux in a reference band. The reference band is a high $\mathrm{S/N}$ continuum band,
free of the strongest emission lines ([\ion{O}{3}]$+$H$\beta$ and H$\alpha$) at the bin's redshifts.
We use F277W for the two lowest redshift bins ($z = 7.50$--$9.03$),
F356W for the $z = 9.14$--$11.38$ line bin (where [\ion{O}{2}] lies near the red edge
of F356W and blue edge of F444W at the median redshift), and F444W for the highest
redshift bin ($z = 12.55$--$15.55$).

\begin{table*}
\centering
\caption{Stacked photometry in the four redshift bins ($[7.50, 8.40)$,
$[8.40, 9.03)$, $[9.14, 11.38)$, and $[12.55, 15.55)$). Each stack spans two
rows. The upper row lists all bands, with the empty-sky noise as the MIRI errors and the bootstrap stacking uncertainties as the NIRCam errors. The lower row, labelled fits, repeats the MIRI bands with the stacking uncertainties that enter the fits (Section~\ref{sec:stackproc}). The $5$\% error floor of the fits is not included (Section~\ref{sec:photonly}). Bands with
$\mathrm{S/N} < 1.5$ (rounded to one decimal) are shown as $2\sigma$ upper limits.}
\label{tab:phot_z}
\begin{tabular*}{\textwidth}{@{\extracolsep{\fill}}l c c c c c c c c c@{}}
\hline\hline
$\langle z \rangle$ & $\mathrm{F115W}$ & $\mathrm{F150W}$ & $\mathrm{F200W}$ & $\mathrm{F277W}$ & $\mathrm{F356W}$ & $\mathrm{F444W}$ & $\mathrm{F560W}$ & $\mathrm{F770W}$ & $\mathrm{F1000W}$ \\
 & (nJy) & (nJy) & (nJy) & (nJy) & (nJy) & (nJy) & (nJy) & (nJy) & (nJy) \\
\hline
$7.9$ & $20.2 \pm 1.1$ & $32.1 \pm 1.9$ & $28.9 \pm 0.9$ & $27.3 \pm 2.4$ & $33.0 \pm 0.9$ & $55.0 \pm 2.0$ & $30.6 \pm 4.0$ & $20.1 \pm 1.4$ & $<14.2$ \\
fits &  &  &  &  &  &  & $30.6 \pm 8.5$ & $20.1 \pm 3.6$ & $<22.1$ \\
$8.7$ & $8.8 \pm 1.0$ & $29.5 \pm 1.6$ & $26.9 \pm 0.8$ & $21.8 \pm 3.0$ & $24.4 \pm 0.4$ & $39.5 \pm 3.4$ & $6.0 \pm 3.1$ & $22.9 \pm 2.8$ & $33.2 \pm 13.5$ \\
fits &  &  &  &  &  &  & $<13.8$ & $22.9 \pm 6.2$ & $33.2 \pm 18.8$ \\
$9.8$ & $<1.2$ & $24.4 \pm 1.0$ & $24.2 \pm 1.6$ & $20.7 \pm 0.3$ & $19.7 \pm 4.9$ & $21.6 \pm 0.7$ & $24.7 \pm 1.4$ & $28.0 \pm 2.8$ & $<22.7$ \\
fits &  &  &  &  &  &  & $24.7 \pm 11.2$ & $28.0 \pm 5.9$ & $<27.8$ \\
$13.9$ & $<1.5$ & $<1.1$ & $12.1 \pm 1.9$ & $14.0 \pm 0.9$ & $12.5 \pm 2.0$ & $12.2 \pm 5.0$ & $<89.0$ & $16.0 \pm 4.1$ & $<81.1$ \\
fits &  &  &  &  &  &  & $<130$ & $16.0 \pm 7.1$ & $<95.4$ \\
\hline
\end{tabular*}
\vspace{0.5ex}
\begin{minipage}{\textwidth}
\footnotesize
\textbf{Notes.} The uncertainty on the reference band of each bin (F277W
at $\langle z \rangle = 7.9$ and $8.7$, F356W at $9.8$, and F444W at $13.9$) is due to the spread of the member fluxes and not photometric noise. The reference band is always given as a measurement. Bands stacked from one or two stamps take their error from the member catalogue (Section~\ref{sec:stackproc}).
\end{minipage}
\end{table*}

\begin{table*}
\centering
\caption{Stacked photometry in $M_{\mathrm{UV}}$ sub-bins for the $z = 8.40$--$9.03$
continuum bin. The four $M_{\mathrm{UV}}$ bins are $[-22.1, -20.35)$,
$[-20.35, -19.75)$, $[-19.75, -19.00)$, and $[-19.00, -17.6]$ mag. Non-detections
are shown as $2\sigma$ upper limits. The threshold is that of Table~\ref{tab:phot_z}.
Rows are paired as in Table~\ref{tab:phot_z}.}
\label{tab:phot_muv}
\begin{tabular*}{\textwidth}{@{\extracolsep{\fill}}l c c c c c c c c c@{}}
\hline\hline
$\langle M_{\mathrm{UV}} \rangle$ & $\mathrm{F115W}$ & $\mathrm{F150W}$ & $\mathrm{F200W}$ & $\mathrm{F277W}$ & $\mathrm{F356W}$ & $\mathrm{F444W}$ & $\mathrm{F560W}$ & $\mathrm{F770W}$ & $\mathrm{F1000W}$ \\
(mag) & (nJy) & (nJy) & (nJy) & (nJy) & (nJy) & (nJy) & (nJy) & (nJy) & (nJy) \\
\hline
$-20.9$ & $31.0 \pm 4.2$ & $95.3 \pm 13.9$ & $90.5 \pm 14.4$ & $77.6 \pm 24.0$ & $86.2 \pm 1.3$ & $128 \pm 11$ & $72.5 \pm 11.8$ & $82.4 \pm 8.4$ & $<131$ \\
fits &  &  &  &  &  &  & $<351$ & $82.4 \pm 41.0$ & $<131$ \\
$-20.0$ & $14.3 \pm 2.8$ & $44.7 \pm 1.4$ & $40.0 \pm 1.1$ & $31.5 \pm 1.5$ & $35.2 \pm 1.2$ & $45.3 \pm 3.7$ & $<69.2$ & $36.1 \pm 11.3$ & $<66.7$ \\
fits &  &  &  &  &  &  & $<136$ & $36.1 \pm 23.0$ & $<97.2$ \\
$-19.4$ & $7.9 \pm 1.4$ & $24.7 \pm 3.3$ & $21.6 \pm 1.7$ & $20.9 \pm 1.3$ & $24.2 \pm 0.6$ & $42.8 \pm 3.9$ & $<20.8$ & $29.0 \pm 5.9$ & $74.4 \pm 35.3$ \\
fits &  &  &  &  &  &  & $<45.2$ & $29.0 \pm 11.4$ & $74.4 \pm 50.8$ \\
$-18.6$ & $3.0 \pm 1.7$ & $10.7 \pm 1.7$ & $12.0 \pm 1.1$ & $9.2 \pm 1.6$ & $9.5 \pm 0.9$ & $19.4 \pm 2.1$ & $<15.4$ & $15.2 \pm 5.7$ & $<45.4$ \\
fits &  &  &  &  &  &  & $<27.5$ & $15.2 \pm 9.0$ & $<52.6$ \\
\hline
\end{tabular*}
\vspace{0.5ex}
\begin{minipage}{\textwidth}
\footnotesize
\textbf{Notes.} The uncertainty on F277W, to which the stacks are normalised, is due to the spread of the member fluxes and not photometric noise. The reference band is always given as a measurement. Bands stacked from one or two stamps take their error from the member catalogue (Section~\ref{sec:stackproc}).
\end{minipage}
\end{table*}

In the NIRCam bands, where most sources are detected individually, the stacked
flux is the median of the individual normalised fluxes, restored to absolute scale with the bin median reference band flux. The stacked flux needs no further total, extinction, or magnification correction, because the individual fluxes already include them.

In the MIRI bands, where most sources are individually undetected, we median combine the cleaned stamps and measure the photometry on the stacked
image. For each stamp, we first measure the local sky in an annulus between $0.5$ and $2.0\arcsec$, with the galaxy model removed and all catalogue sources masked, and subtract it from the stamp. The stamp is then divided by the lensing magnification and the reference band flux, and multiplied by the
per source MIRI PSF aperture correction $a_\mathrm{PSF}$ (Section~\ref{sec:indphot}).
The reference normalised stamps, each centred on its \textsc{mophongo} position, are combined with a per pixel median. We measure the stacked flux in a $0.145\arcsec$ radius aperture, i.e. the radius for which $a_\mathrm{PSF}$ is defined, to ensure that the aperture correction applied to the stamps is valid for the stack. It is then scaled to total by the bin median Kron correction
and corrected for Milky Way extinction by the bin median attenuation factor, to keep the stacks comparable with the individual sources (Section~\ref{sec:indphot}).
In the stacks the residual within the aperture is scaled to total together with the model, unlike for the individual sources, since the stacked stamps contain both. Each MIRI band is restored to absolute scale with the median reference
band flux of the stamps stacked in that band. Figures~\ref{fig:stacks_zbins}
and~\ref{fig:stacks_muv_fiducial} show the stacked images for the four redshift bins
and for the $M_\mathrm{UV}$ sub-bins of the continuum bin. A source enters a MIRI
stack only where it has coverage in that band. The number of sources entering each
stack, quoted per panel in those figures, can differ from one MIRI band to another,
and we assume that the subset with MIRI coverage shares the median
rest-optical to UV properties of the bin.

The uncertainties of the NIRCam and MIRI stacks are based on bootstrap resampling of the contributing sources ($N = 1000$), in which the median reference band flux of each MIRI band
is recomputed for each draw. For stacks with few members the uncertainty follows the scatter among the members, because the $1000$ draws exhaust the possible member combinations. Where a band is stacked from only one or two stamps a bootstrap cannot estimate its uncertainty, and we adopt the error from the member catalogue. For two stamps, we combine this catalogue error with a term for the difference between the reference band fluxes of the two stamps. In MIRI we also measure the empty-sky noise as the normalised median absolute deviation of $200$ re-stacks of the members of each stack on empty sky, and we adopt it for the three of the fifty-four stacked MIRI fluxes (none in the whole bin stacks) for which the bootstrap uncertainty is smaller.
In tests with injected sources of known flux, the stacked photometry recovers the input to within about $5$\% in the three lower redshift bins (Appendix~\ref{app:tests_injection}). The stacked photometry is listed in Tables~\ref{tab:phot_z} and~\ref{tab:phot_muv}, with two rows for the MIRI bands of each stack, the upper with the empty-sky noise and the lower with the uncertainty that enters the fits, which also includes the differences among the member galaxies. Bands with $\mathrm{S/N} < 1.5$ are counted as non-detections and shown as $2\sigma$ upper limits in the tables, although the fits use the measured fluxes and errors in every band.

For the line constrained fits (Section~\ref{sec:twostates}) we derive the line fluxes of each stack from its line fraction (Section~\ref{sec:lines}), defined for the band that contains H$\beta$ and [\ion{O}{3}] (F444W at $z \lesssim 9$ and F560W at $\langle z \rangle = 9.8$). For a stack this fraction is the median of the fractions of its members, with an uncertainty from a bootstrap of that median over $20\,000$ resamples, and the median line ratios of the members divide it among the three lines. The whole redshift bin fractions are $50.9 \pm 2.8$\% at $\langle z \rangle = 7.9$ and
$36.7 \pm 2.2$\% at $\langle z \rangle = 8.7$, and the four sub-bins of the continuum
bin give $36 \pm 7$\%, $35 \pm 4$\%, $39 \pm 7$\% and $39 \pm 5$\% from bright to faint.

Since only these two lower redshift bins have measured lines, we predict the fraction of the $\langle z \rangle = 9.8$ stack and its four $M_\mathrm{UV}$ sub-bins from a relation for the combined rest-frame equivalent width of H$\beta$ and [\ion{O}{3}], $\mathrm{EW}_0 = A\,(1+z)^{\gamma}$. We fit this relation to data in a stellar mass range matched to the 5th to 95th percentiles of our individual masses, $\log M_*/M_\odot = 7.5$--$9.1$, from a literature compilation of nine studies at $z = 0.84$--$8.0$
\citep{2014MNRAS.445.3200S,2016MNRAS.463.2363K,2017ApJ...850....5M,2019MNRAS.489.2355D,2022ApJ...927...48S,2023ApJ...950...67M,2024MNRAS.533.1111E,2025MNRAS.537.3245B,2025A&A...693A..60H}. For the \citet{2025A&A...693A..60H} galaxies we take the stellar masses from the DJA.
The fit gives $A = 133$~\AA\ and $\gamma = 0.91$, yielding a predicted F560W
fraction of $51 \pm 8$\% for the whole bin and close to $50$\% in each of its sub-bins. We estimate the error on this fraction from the $117$ galaxies with measured lines, each of which gives its own value of $A$. The error combines the scatter of these values around their median with the difference between the median $A$ of the two redshift bins, while the amplitude of the relation remains the $133$~\AA\ of the literature fit.

\subsection{SED fitting}
\label{sec:sed}

We fit both the stacks and the individual sources using the photometry alone (Section~\ref{sec:photonly}) and, where a line constraint is available, a second time with the H$\beta$ and [\ion{O}{3}] fluxes added (Section~\ref{sec:twostates}), whether measured or predicted. We adopt as fiducial the Continuity-bursty SFH, and the
line constrained fit wherever a line constraint exists.

\subsubsection{Fits to the photometry alone}
\label{sec:photonly}

We fit the stacked broadband photometry (NIRCam F115W--F444W and the three MIRI bands F560W, F770W, and F1000W; Tables~\ref{tab:phot_z} and~\ref{tab:phot_muv}) with the SED fitting code \textsc{bagpipes} \citep{2018MNRAS.480.4379C} to infer the stellar mass, SFR, stellar metallicity, and dust attenuation, with all priors and ranges listed in Table~\ref{tab:sedconfig}. The fits use the 2016 update of the
\citet{2003MNRAS.344.1000B} stellar population models with the MILES stellar
library \citep{2011A&A...532A..95F} and a \citet{2001MNRAS.322..231K} initial mass
function, nebular emission computed from \textsc{cloudy} v25.00 photoionisation grids
without dust grains \citep{2017RMxAA..53..385F,Gunasekera2025}, and intergalactic
medium absorption following \citet{2014MNRAS.442.1805I}. The redshift of each fit
is fixed to the median spectroscopic redshift of the stack members, for the whole bin
or the sub-bin. The stacked photometric uncertainties (Section~\ref{sec:stackproc})
enter the fits with a $5$\% fractional error floor added in quadrature, which
accounts for residual calibration differences between bands and dominates the
error budget only at the highest $\mathrm{S/N}$.

We adopt a \citet{2000ApJ...533..682C} dust attenuation law and a stellar metallicity
free under a logarithmic prior. The nebular ionisation parameter is held fixed
at $\log U = -1.5$. The posteriors are sampled with the nested sampling algorithm
\textsc{multinest} \citep{2009MNRAS.398.1601F}, via the \textsc{pymultinest}
interface \citep{2014A&A...564A.125B}, using $5000$ live points.

\begin{table*}
\centering
\caption{SED fitting parameters and priors. The common block applies to every
fit, except that the ionisation parameter and the line fluxes depend on whether the line fluxes are included. The model blocks list the parameters of each star-formation
history. $t_{\rm Uni}(z)$ is the age of the Universe at the relevant redshift.}
\label{tab:sedconfig}
\begin{tabular*}{\textwidth}{@{\extracolsep{\fill}}>{\raggedright\arraybackslash}p{0.22\textwidth}>{\raggedright\arraybackslash}p{0.42\textwidth}>{\raggedright\arraybackslash}p{0.28\textwidth}@{}}
\hline\hline
Parameter & Parameter Space (Prior/Value) & Notes \\
\hline
\multicolumn{3}{@{}l}{\underline{\textbf{Common to all fits}}} \\[2pt]
$A_V$ & uniform, $[0.01, 1.0]$~mag, \citet{2000ApJ...533..682C} law & Extinction (in mag) of the stellar and nebular light in the V band. \\
Birth clouds & $t_\mathrm{BC} = 10$~Myr, $\eta = 1$ & $t_\mathrm{BC}$: age below which stars power the nebular emission \citep{2000ApJ...539..718C}; $\eta$: birth-cloud attenuation relative to the diffuse interstellar medium. \\
$Z$ & logarithmic, $[0.01, 1.0]\,Z_\odot$ & Stellar (and nebular) metallicity, in solar units. \\
$\log U$ & fixed, $-1.5$ (photometry only) / uniform, $[-3.5, -1]$ (line constrained) & Ionisation parameter of the \textsc{cloudy} nebular grid. \\
Line fluxes & H$\beta$, [\ion{O}{3}]$\lambda\lambda4959,5007$ (line constrained only) & H$\beta$ and [\ion{O}{3}] fluxes constraining the fit; from NIRSpec at $\langle z \rangle = 7.9$, $8.7$, and the equivalent width relation at $9.8$. \\
$z$ & fixed, member median (stack) / per source spec-$z$ & Redshift, fixed to the median of the stack members (stacks) or the source spec-$z$. \\
Error floor & 5\% fractional & Fractional floor added in quadrature to the error of every band. \\
\hline\noalign{\vskip 4pt}
\multicolumn{3}{@{}l}{\underline{\textbf{Continuity-bursty (fiducial) and Continuity-smooth}}} \\[2pt]
SFH form & piecewise constant SFR, bin edges $\{0, 10, 30, 100, 200, 300, 450\}$~Myr, truncated at $t_{\rm Uni}(z)$,
without the $450$~Myr edge at $z \geq 9.3$ and the $300$~Myr edge at $z \geq 12.45$ & Star-formation history: piecewise constant SFR in lookback time bins. \\
$\log_{10}(M_\mathrm{formed}/M_\odot)$ & uniform, $[0, 13]$ & Total stellar mass ever formed (exceeds the surviving mass in Tables~\ref{tab:params_z}, \ref{tab:params_muv}, \ref{tab:z10params}, \ref{tab:masses_sfh}, and~\ref{tab:params_muv_z2z3}). \\
$\Delta\log\mathrm{SFR}_i$ & Student's-$t$, $\nu = 2$, $[-10, 10]$, $\sigma = 1$ (bursty) or $0.3$ (smooth) & Step in $\log$ SFR between neighbouring bins; the prior width determines the burstiness. \\
\hline\noalign{\vskip 4pt}
\multicolumn{3}{@{}l}{\underline{\textbf{Gaussian Process (\textsc{dense\_basis})}}} \\[2pt]
SFH form & Gaussian process, $N = 4$ mass percentiles (25\%, 50\%, 75\%, 100\%) & Star-formation history reconstructed by a Gaussian process between mass percentiles. \\
Percentile gaps & Dirichlet, $\alpha = 5$ & Dirichlet concentration on the gaps between the mass percentiles. \\
$\log_{10}[\mathrm{SFR}/(M_\odot\,\mathrm{yr}^{-1})]$ & uniform, $[-3, 4]$ & Present day star-formation rate. \\
$\log_{10}(M_\mathrm{formed}/M_\odot)$ & uniform, $[6, 13]$ & Total stellar mass ever formed. \\
\hline\noalign{\vskip 4pt}
\multicolumn{3}{@{}l}{\underline{\textbf{Constant$+$Burst}}} \\[2pt]
SFH form & const.\ SFR in $[0, t_{\rm max}]$ $+$ a $\delta$-function burst at $t = 0$ & Constant SFR over a window plus a $\delta$-function burst at $t=0$. \\
$\log_{10}(M_{\rm const}/M_\odot)$, $\log_{10}(M_{\rm burst}/M_\odot)$ & uniform, $[0, 10]$ & Masses of the constant and burst components. \\
$t_{\rm max}$ & uniform, $[0.01, t_{\rm Uni}]$~Gyr & Lookback window of the constant component. \\
\hline
\end{tabular*}
\end{table*}

We fit each stack under four SFHs: two are continuity variants
\citep{2019ApJ...876....3L} that differ only in how much the SFR may change between adjacent time bins (hereafter Continuity-bursty and Continuity-smooth).
The other two are structurally different, a Gaussian process Dirichlet model
\citep{2019ApJ...879..116I} and a parametric constant$+$burst history. In both
continuity variants the SFR is piecewise constant over a set of lookback time
bins. We adopt Continuity-bursty as the fiducial SFH because
simulations and recent JWST observations alike indicate that star formation
in early galaxies is bursty, with large fluctuations on timescales of tens of Myr
\citep{2018MNRAS.473.3717F,2023ApJ...955L..35S,2024Natur.629...53L,2024MNRAS.533.1111E,2025ApJ...979..193C}.
In fits to galaxies at $6 < z < 12$ the $\chi^2$ improves as more stochasticity is allowed \citep{2025A&A...704A.290C}. At these redshifts, where assembly
timescales are compressed and histories are generically rising, priors that
enforce constant or declining star formation are expected to result in biased parameters \citep{2026arXiv260702650Y}. The smoothness of the recovered history
follows the width of the Student's-$t$ prior on the bin to bin SFR ratios
\citep{2022ApJ...927..170T}. Continuity-bursty permits changes of approximately
an order of magnitude in SFR between consecutive bins, and Continuity-smooth uses a
three times narrower prior as a sensitivity check (Table~\ref{tab:sedconfig}).

The two continuity variants share the same lookback time bins, with edges at $\{0, 10, 30, 100, 200, 300, 450\}$~Myr
(Table~\ref{tab:sedconfig}), truncated at the age of the Universe at the
relevant redshift, $t_{\rm Uni}(z)$. We drop the $450$~Myr edge at $z \geq 9.3$ and the $300$~Myr edge at $z \geq 12.45$, to keep every edge below $t_{\rm Uni}(z)$ and every final bin at least $\sim 50$~Myr wide. The young
end ($0$--$200$~Myr), where the rest-frame UV and optical photometry carries
information, is identical at every redshift, and only the bin count decreases
toward higher redshift. This gives 7 bins for the $\langle z \rangle = 7.9$
and $8.7$ stacks, 6 for the $\langle z \rangle = 9.8$ stack, and 5 for
the $\langle z \rangle = 13.9$ stack. Refitting each of the four stacks after removing the oldest bin edge (the edge below the age of the Universe) leaves every recovered parameter consistent with the fiducial values, changing the stellar mass and sSFR by at most $0.05$~dex.

The third SFH is the Gaussian process Dirichlet model of
\citet{2019ApJ...879..116I}, implemented via the \textsc{dense\_basis} library,
which samples the lookback times at which fixed fractions of the stellar mass
formed, and reconstructs the star-formation history between these percentile times
with a Gaussian process. It replaces fixed time bins with mass percentiles. Its prior
moderately favours evenly spaced mass percentiles while still permitting rising,
declining, or bursty histories (Table~\ref{tab:sedconfig}). With the percentile times
normalised to the age of the Universe at each redshift, the scheme adapts to every
stack without a per redshift bin definition.

\begin{figure*}[t]
  \centering
  \includegraphics[width=0.9\textwidth]{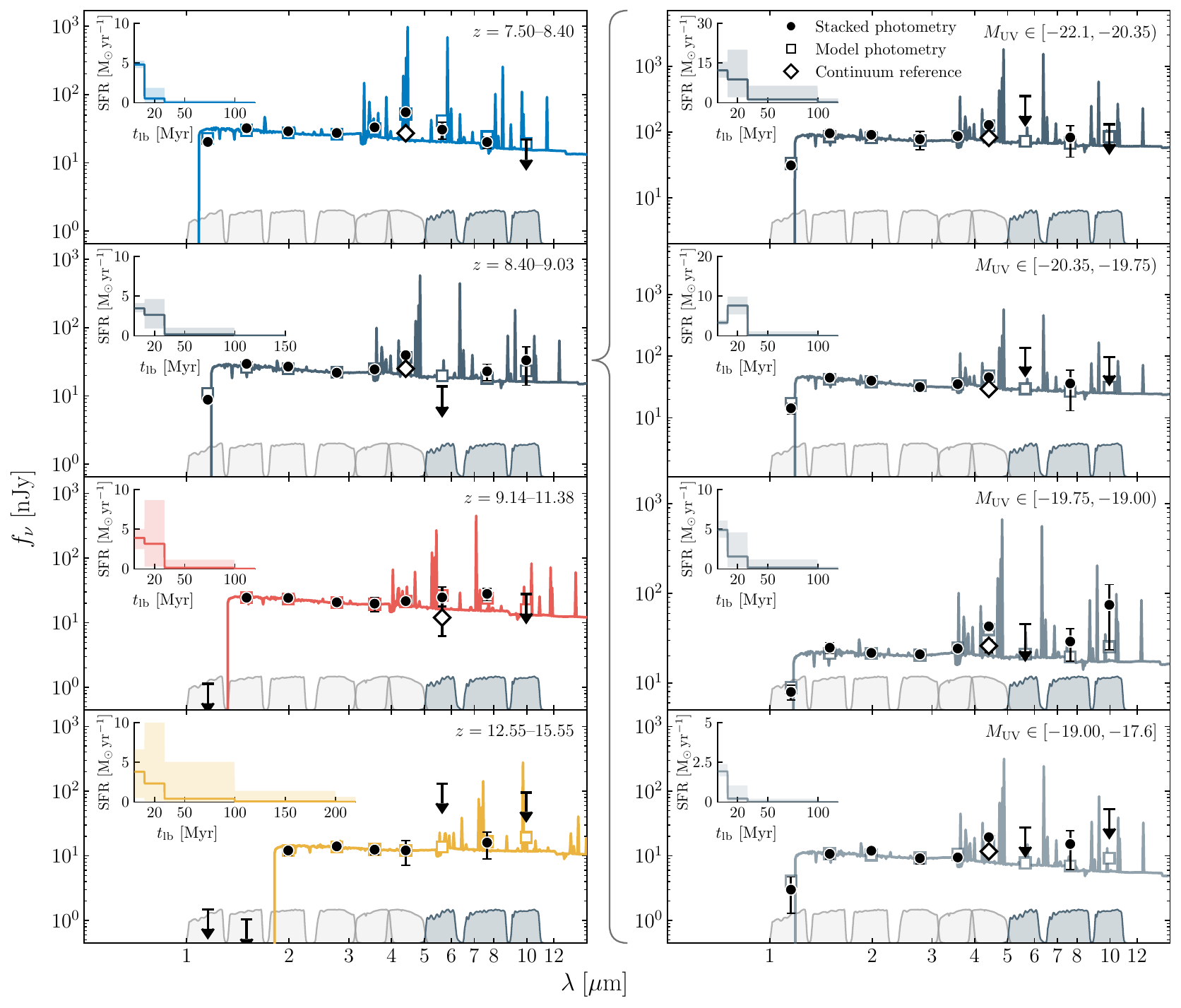}
  \caption{Median stacked spectral energy distributions with the Continuity-bursty
  \textsc{bagpipes} fits for the four redshift bins (left, Table~\ref{tab:phot_z})
  and the four $M_\mathrm{UV}$ sub-bins of the $z = 8.40$--$9.03$ continuum
  bin (right, edges as in Table~\ref{tab:phot_muv}). Filled black circles show
  the stacked NIRCam and MIRI photometry (downward arrows mark $2\sigma$ upper limits), solid curves show the posterior median
  spectra, and shaded curves show the filter transmissions (grey for NIRCam and dark
  grey for MIRI). Insets show the star-formation histories against lookback time $t_\mathrm{lb}$. Fits use measured H$\beta$ and [\ion{O}{3}] fluxes at $z < 9.03$,
  predicted fluxes at $z = 9.14$--$11.38$ (Section~\ref{sec:stackproc}), and
  photometry alone at $z = 12.55$--$15.55$. In each line constrained panel, the open
  diamond shows the line band (F444W at $z < 9.03$ and F560W at $z = 9.14$--$11.38$)
  with the H$\beta$ and [\ion{O}{3}] contribution removed, as a continuum reference
  that is not fitted.}
  \label{fig:sed_combined_fiducial}
\end{figure*}

The fourth SFH is parametric, the simplest history that can produce
outshining, a constant component over a lookback window plus a simultaneous
delta function burst at $t = 0$. The component masses and the window length
take uniform priors (Table~\ref{tab:sedconfig}). The two components have independent metallicities, and their metallicity prior and all other choices are identical to those of the continuity fits.
The spread across these four models estimates how sensitive the inferred masses are to the SFH (Section~\ref{sec:sfhdep}).
The posterior median SEDs for the fiducial Continuity-bursty model are shown in
Figure~\ref{fig:sed_combined_fiducial}, for the redshift bins (left column) and the
$M_\mathrm{UV}$ sub-bins of the continuum bin (right column).

We apply the same configuration to the individual sources, each fitted at its own spectroscopic redshift, which determines its continuity bin edges. These fits provide the individual source comparisons in Section~\ref{sec:results} and Appendix~\ref{app:z10seds}. Most individual sources, however, are too faint for rest-frame optical detections. Only $26$\% of sources with a usable
line fraction in the continuum bin, and $19$\% at $z = 7.50$--$8.40$, reach
$2\sigma$ in any MIRI band. The stacks, by contrast, reach the rest-frame optical redward of the Balmer break in every $M_\mathrm{UV}$ sub-bin of the continuum bin and of $\langle z \rangle = 7.9$, each with at least one MIRI band at $\geq 1.5\sigma$ relative to the uncertainty adopted in the SED fitting (Tables~\ref{tab:phot_muv} and~\ref{tab:phot_muv_z2z3}).

\subsubsection{Emission-line assisted SED fits}
\label{sec:twostates}

We repeat the fitting process for every stack with an average
line constraint and every galaxy with a measured line flux. The measured constraint
uses $79$ of the $100$ members at $\langle z \rangle = 7.9$ and $38$ of the
$44$ at $\langle z \rangle = 8.7$. At $\langle z \rangle = 13.9$ the stack is fitted to the photometry alone. Among the individual galaxies, we fit the $117$ with a usable line fraction with and without the line fluxes, and fit the remaining $27$ and every galaxy above $z = 9.03$ to the photometry alone. The line constrained fits take the same photometry unchanged
and add the H$\beta$, [\ion{O}{3}]$\lambda4959$ and [\ion{O}{3}]$\lambda5007$
fluxes through the native line flux likelihood of \textsc{bagpipes}. In these fits $\log U$ is free between $-3.5$ and $-1$.

Each fit receives a line flux derived from the fraction of the band flux contributed by H$\beta$ and [\ion{O}{3}].
Multiplying the fraction by the measured flux of that same band gives the contribution of the three lines to the band flux density.
The band response at their wavelengths converts that contribution into a total line flux, and the line ratios then divide the total among H$\beta$, [\ion{O}{3}]$\lambda4959$ and [\ion{O}{3}]$\lambda5007$.
The individual fits use the fraction measured for each galaxy (Section~\ref{sec:lines}), whereas the stacks use the median fraction of their members with its bootstrap error and the band response at their median redshift.
At $\langle z \rangle = 9.8$ the fraction of the stack and its error are predicted and not measured (Section~\ref{sec:stackproc}), and the split among the lines is taken from the $117$ galaxies with measured lines.

The errors on the fraction and on the band flux are common to the three line fluxes, but \textsc{bagpipes} fits these fluxes as independent measurements and would treat the fraction and the band flux as if each had been measured three times, overstating their precision.
We enter each common error in every line with three times its variance, which restores the precision of a single measurement, whereas the independent error on the share of each line in the total enters once.
For the stacks the band flux error includes the same $5$\% floor as the photometry, while for the individual galaxies this floor is already part of their catalogue errors.

Across the $12$ stacks with measured lines (two whole bins and their ten sub-bins), the fiducial Continuity-bursty models reproduce the input H$\beta$ and [\ion{O}{3}] fluxes within $1\sigma$, with posterior medians $\log U \in [-1.88, -1.34]$, away from the edges of the prior. In $10$ of the $12$ stacks they also have lower $0$--$10$~Myr mass fractions than the photometry only fits, rather than collapsing into the youngest time bin as occurs when models cannot match extreme equivalent widths \citep{2026arXiv261015901G}. Among the individual galaxies, however, $14$ of the $117$ form more than $95$\% of their mass in the last $10$~Myr with the line constraints, compared with $6$ without them.

\subsection{Star-formation rates from the UV luminosity}
\label{sec:sfruv}

From the dust-corrected rest-frame UV luminosity we derive an SFR
for each stack (and $M_\mathrm{UV}$ sub-bin), using the \citet{2012ARA&A..50..531K}
calibration for our adopted \citet{2001MNRAS.322..231K} initial mass function,
$\mathrm{SFR(UV)} = 10^{-43.35}\,\nu L_\nu(\mathrm{UV})$ with the luminosity in $\mathrm{erg\,s^{-1}}$. We evaluate this luminosity at rest-frame $1528$~\AA\ from the median $M_\mathrm{UV}$ of the members, each shifted to that wavelength with the UV slope of the whole bin stack. The rates are corrected for attenuation with a \citet{2000ApJ...533..682C} law and the $A_V$ of each stack, taken from its line constrained fit in the three lower redshift bins and from its photometry only fit at $\langle z \rangle = 13.9$ (Section~\ref{sec:twostates}). Through this $A_V$ correction, $\mathrm{SFR(UV)}$ inherits a mild
dependence on the adopted attenuation law and SFH prior. For comparisons with the
literature and analytic models we compute $10$ and $100$~Myr averaged SFRs from each fit, averaging the rate over each window for every posterior draw (Section~\ref{sec:ssfr}). The UV calibration assumes an SFR that has been constant for long enough for the UV luminosity to become stable, whereas younger populations have a lower UV luminosity at the same SFR \citep{2014ARA&A..52..415M}. The effect on our stacks is small, since the $M_\mathrm{UV}$-based specific rates are within $0.13$~dex of the $10$~Myr averages of the fiducial history in all four bins (Appendix~\ref{app:ssfr_sfh}).

\section{Results}
\label{sec:results}

We examine the physical properties derived from the stacked photometry, the
stellar mass--UV luminosity relation (Section~\ref{sec:mass_luv}) and the sSFR
(Section~\ref{sec:ssfr}), both of which depend on the assumed star-formation
history. Appendix~\ref{app:z10seds} complements these population level results
with the individual SEDs of the seven MIRI detected $z \geq 10$ sources.
The stellar masses, metallicities, and dust attenuations inferred from the
fiducial Continuity-bursty SFH fits, and the SFRs from the UV luminosity (Section~\ref{sec:sfruv}), are summarised in Table~\ref{tab:params_z} for
the four redshift bins. Table~\ref{tab:params_muv} lists the same quantities for the
$M_\mathrm{UV}$ sub-bins of the continuum bin, and Table~\ref{tab:params_muv_z2z3}
those of the $\langle z \rangle = 7.9$ and $\langle z \rangle = 9.8$ bins.

\begin{table}
\centering
\caption{Inferred parameters for each redshift bin (Continuity-bursty SFH).}
\label{tab:params_z}
\begin{tabular*}{\columnwidth}{@{\extracolsep{\fill}}l c c c c@{}}
\hline\hline
$\langle z \rangle$ & $\log M_*$ & $Z$ & $A_V$ & $\mathrm{SFR_{UV}}^{\ddagger}$ \\
 & ($\mathrm{M_\odot}$) & ($Z_\odot$) & (mag) & ($\mathrm{M_\odot\,yr^{-1}}$) \\
\hline
$7.9$ & $7.82^{+0.16}_{-0.13}$ & $0.24^{+0.09}_{-0.05}$ & $0.17^{+0.05}_{-0.05}$ & $3.65^{+0.67}_{-0.53}$ \\
$8.7$ & $8.05^{+0.15}_{-0.18}$ & $0.37^{+0.24}_{-0.19}$ & $0.13^{+0.07}_{-0.06}$ & $3.28^{+0.77}_{-0.90}$ \\
$9.8$ & $8.12^{+0.29}_{-0.35}$ & $0.09^{+0.56}_{-0.06}$ & $0.16^{+0.13}_{-0.10}$ & $4.84^{+1.91}_{-1.03}$ \\
$13.9$ & $8.34^{+0.50}_{-0.52}$ & $0.06^{+0.28}_{-0.04}$ & $0.26^{+0.22}_{-0.16}$ & $4.20^{+6.26}_{-1.70}$ \\
\hline
\end{tabular*}
\vspace{0.5ex}
\begin{minipage}{\columnwidth}
\footnotesize
\textbf{Notes.} The fits use the measured line fluxes at $\langle z \rangle = 7.9$
and $8.7$, predicted fluxes at $9.8$, and the photometry alone at $13.9$. The masses, metallicities and attenuations are posterior medians with their $16$--$84$ percentile ranges.\\
$^{\ddagger}$ The dust-corrected, $M_\mathrm{UV}$-based rate
(\citealt{2012ARA&A..50..531K}; Section~\ref{sec:sfruv}), not the instantaneous SED
fit SFR, and the rate used for the sSFR in Section~\ref{sec:ssfr}.
\end{minipage}
\end{table}
\begin{table}
\centering
\caption{Inferred parameters for the four $M_{\mathrm{UV}}$ sub-bins of
Table~\ref{tab:phot_muv} in the $z = 8.40$--$9.03$ continuum bin (Continuity-bursty
SFH, with measured line fluxes).}
\label{tab:params_muv}
\begin{tabular*}{\columnwidth}{@{\extracolsep{\fill}}l c c c c@{}}
\hline\hline
$\langle M_{\mathrm{UV}} \rangle$ & $\log M_*$ & $Z$ & $A_V$ & $\mathrm{SFR_{UV}}^{\ddagger}$ \\
(mag) & ($\mathrm{M_\odot}$) & ($Z_\odot$) & (mag) & ($\mathrm{M_\odot\,yr^{-1}}$) \\
\hline
$-20.9$ & $8.70^{+0.23}_{-0.30}$ & $0.29^{+0.28}_{-0.15}$ & $0.18^{+0.10}_{-0.09}$ & $13.05^{+9.07}_{-4.60}$ \\
$-20.0$ & $8.28^{+0.12}_{-0.10}$ & $0.26^{+0.29}_{-0.12}$ & $0.05^{+0.06}_{-0.03}$ & $4.53^{+1.11}_{-0.38}$ \\
$-19.4$ & $8.08^{+0.27}_{-0.27}$ & $0.26^{+0.25}_{-0.12}$ & $0.33^{+0.11}_{-0.10}$ & $4.96^{+1.50}_{-1.39}$ \\
$-18.6$ & $7.47^{+0.30}_{-0.17}$ & $0.24^{+0.22}_{-0.11}$ & $0.17^{+0.13}_{-0.09}$ & $1.54^{+0.59}_{-0.32}$ \\
\hline
\end{tabular*}
\vspace{0.5ex}
\begin{minipage}{\columnwidth}
\footnotesize
\textbf{Notes.} $^{\ddagger}$ As in Table~\ref{tab:params_z}.
\end{minipage}
\end{table}

\begin{figure*}
  \centering
  \includegraphics[width=0.72\textwidth]{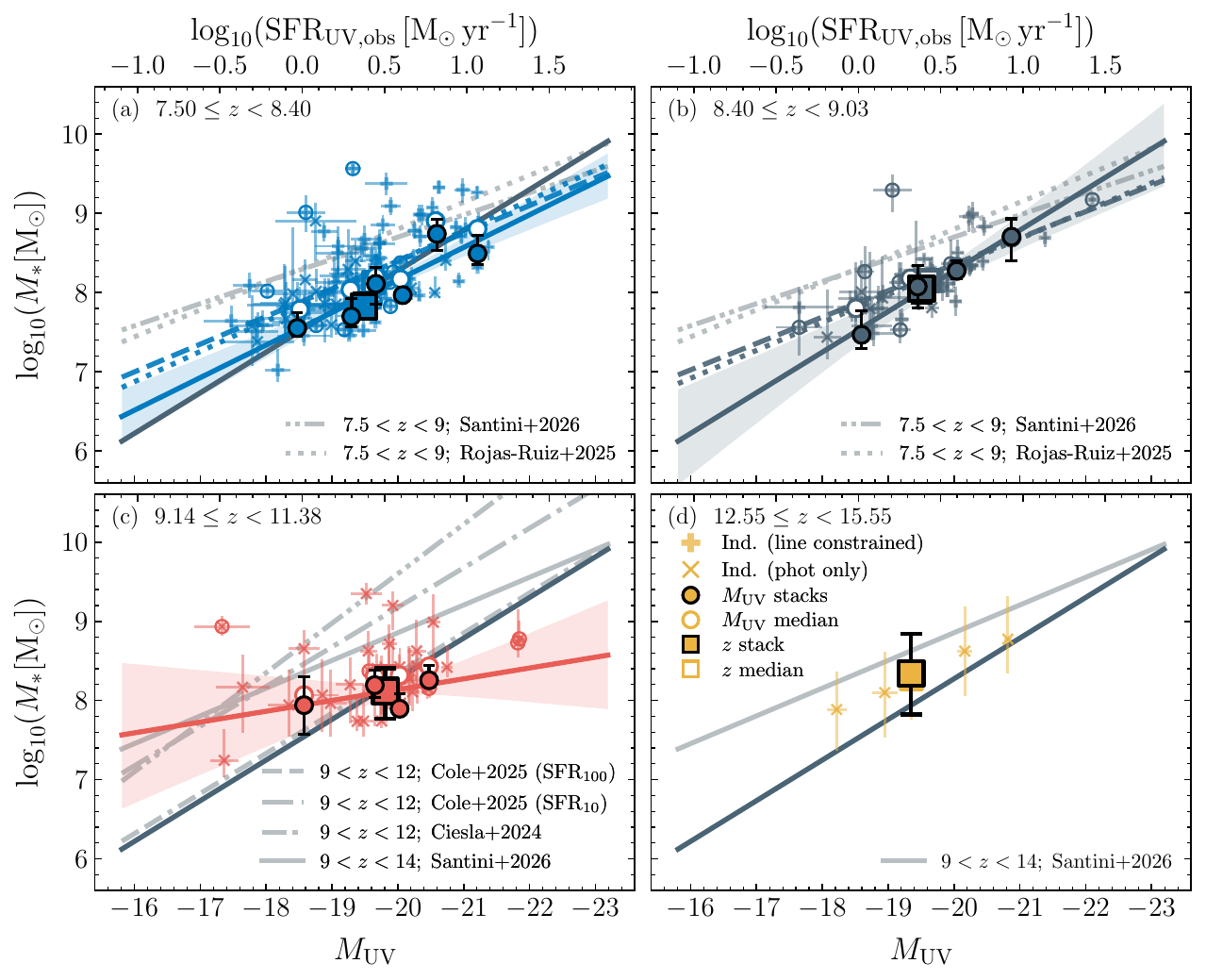}
  \caption{Stellar mass against $M_\mathrm{UV}$ in the four redshift bins, from
  the fiducial Continuity-bursty fits, with symbols as in the legend of (d).
  Plus signs mark the line constrained sources in (a) and (b), and crosses those
  fitted to the photometry alone. The medians use the line constrained sources
  in (a) and (b) and the photometry only fits in (c) and (d). The solid line
  in (a)--(c) marks the Monte Carlo fit through the $M_\mathrm{UV}$ sub-bin
  stacks, with its $16$--$84$ percentile band. The dashed line in (a) and (b) marks
  the fit through the line constrained sources (Section~\ref{sec:mass_luv}), and
  the dotted line repeats it without the AGN candidates of Appendix~\ref{app:agn},
  circled in the colour of each panel. Panel (c) has no dashed line, its sources being photometry
  only and its stacks using predicted line fluxes, and (d) has no sub-bins and
  no fit of its own. A dark grey line repeats the continuum bin relation in (a),
  (c) and (d). The top axes convert $M_\mathrm{UV}$ to an observed UV star-formation
  rate (\citealt{2012ARA&A..50..531K}, Kroupa IMF, no dust correction). Grey lines
  show the relations of \citet{2025arXiv251209139S} and \citet{2025ApJ...985...80R}
  and, converted from main sequences (Section~\ref{sec:litcomp}),
  \citet{2025ApJ...979..193C} ($\mathrm{SFR_{100}}$ and $\mathrm{SFR_{10}}$) and
  \citet{2024A&A...686A.128C}.}
  \label{fig:ml_continuum_fiducial}
\end{figure*}

\begin{figure}
  \centering
  \includegraphics[width=0.9\columnwidth]{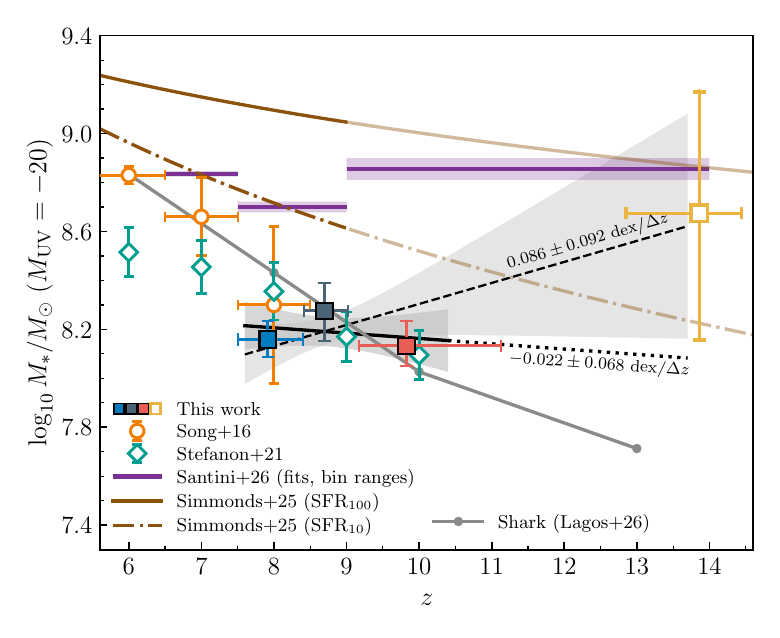}
  \caption{Normalisation of the $M_*$--$M_\mathrm{UV}$ relation
  at $M_\mathrm{UV} = -20$ with redshift, with colours as in
  Figure~\ref{fig:jwst_emission_lines_obswave_vs_z}. Filled squares show the
  three bins with sub-bin fits ($16$--$84$ percentile bars) and the open square
  shows the $\langle z \rangle = 13.9$ bin shifted to the pivot along the continuum
  bin slope. Its inner bar marks the mass error and the thin outer bar adds
  the slope error. Horizontal bars span the member redshifts. The solid line
  and grey $1\sigma$ band show the fit through the three sub-bin points (dotted
  where continued to higher redshift), and the dashed line and light grey band
  show the fit through all four (Section~\ref{sec:norm_evol}). Published relations \citep[][converted to the Kroupa IMF, the first with
  redshift bin bars]{2016ApJ...825....5S,2021ApJ...922...29S} and the median
  of the fiducial Shark semi-analytic model \citep{2026arXiv260903537L} are shown
  as labelled. Purple lines mark published fits with their error bands \citep{2025arXiv251209139S}. Brown curves show the $100$~Myr (solid)
  and $10$~Myr (dash-dotted) main sequence of \citet{2025MNRAS.544.4551S} (Section~\ref{sec:litcomp}), faded beyond $z = 9$.
  Uncertainties are statistical, for the Continuity-bursty SFH.}
  \label{fig:ml_norm_evolution_fiducial}
\end{figure}

\subsection{Stellar mass--UV luminosity relation}
\label{sec:mass_luv}

The stellar mass at fixed UV luminosity gives the mass to light ratio of the
population, the quantity constrained by our rest-optical photometry. We measure it from
the stacks in four redshift bins, three of which are also split by UV luminosity,
and compare it with the published relations over the same redshift range. We fit the relation through those stacks and through the individual line constrained sources. We estimate the uncertainty of the stack fit with a Monte Carlo over the mass posteriors and that of the individual fit by resampling the galaxies.

\subsubsection{The relation in the four redshift bins}
\label{sec:stackvsmed}

Figure~\ref{fig:ml_continuum_fiducial} shows the $M_*$--$M_\mathrm{UV}$ relation
in the four redshift bins under the fiducial Continuity-bursty SFH, comparing the
stacked fits with the individual galaxies and their medians.

The $z = 8.40$--$9.03$ continuum bin is our most direct probe of stellar mass,
for the median stack as well as the $M_\mathrm{UV}$-resolved relation, all three
of its MIRI bands measuring continuum (Section~\ref{sec:zbins}). Panel (b) shows
the $M_*$--$M_\mathrm{UV}$ relation this bin defines. The fit through the four
$M_\mathrm{UV}$ sub-bin stacks (solid line) passes through the individual continuum
bin sources (plus signs and crosses) and the whole bin stack (filled square).
The corresponding fit through the line constrained sources is nominally shallower,
by $1.2\sigma$ (dashed line; Section~\ref{sec:slope}). The individual sources in this bin are mostly undetected in MIRI, and their masses lack the rest-optical constraint provided by the stacks
(Section~\ref{sec:photonly}). At $\langle z \rangle = 8.7$ the median of the individual fits is
consistent with the stack within $1\sigma$.

The other three panels show the same relation for the emission-line bins.
The stacked measurements (filled symbols) are compared with the medians
of the individual spectroscopic sources (open symbols of the same colour). At $\langle z \rangle = 9.8$ and $13.9$ the stacks are consistent within $1\sigma$ with the medians of the individual fits. At $\langle z \rangle = 7.9$ the stack lies $1.6\sigma$ below the median of its $79$ line constrained members.

\subsubsection{Slope}
\label{sec:slope}

Table~\ref{tab:slopes} lists the slope of the relation in each of the three redshift bins with sub-bins, from the $M_\mathrm{UV}$ sub-bin stacks and from the line constrained individual
sources. We derive each stack slope and its uncertainty from a Monte Carlo over the mass posteriors, in which each of $5000$ realisations draws one mass sample per sub-bin and refits $\log M_*$ on $\log L_\mathrm{UV}$. We adopt the median slope with half the $16$--$84$ percentile width as its uncertainty, which is due almost entirely to the errors on the masses.
Moving one galaxy across each sub-bin edge of the three sub-binned bins and re-stacking leaves the slope for every SFH within $1\sigma$.

\begin{table}
\centering
\caption{Fitted slopes of the $M_*$--$L_\mathrm{UV}$ relation for the fiducial
Continuity-bursty SFH. Columns list the number of $M_\mathrm{UV}$ sub-bins,
the slope fitted to the sub-bin stacks (Section~\ref{sec:slope}), and the slope
fitted to the line constrained individual sources (Section~\ref{sec:mass_luv}).
The $z = 9.14$--$11.38$ stack slope uses predicted line fluxes and has no individual
line constrained fit.}
\label{tab:slopes}
\begin{tabular*}{\columnwidth}{@{\extracolsep{\fill}}l c c c@{}}
\hline\hline
Redshift bin & Sub-bins & Stacks & Individuals \\
\hline
$z = 7.50$--$8.40$ & $6$ & $1.03 \pm 0.20$ & $0.88 \pm 0.13$ \\
$z = 8.40$--$9.03$ & $4$ & $1.28 \pm 0.37$ & $0.83 \pm 0.10$ \\
$z = 9.14$--$11.38$ & $4$ & $0.34 \pm 0.54$ & \ldots \\
\hline
\end{tabular*}
\end{table}

The slopes at $\langle z \rangle = 7.9$ and $8.7$ are consistent with each other and with unity within $1\sigma$, whereas the slope at $\langle z \rangle = 9.8$ is $1.2\sigma$ below unity. In the two bins at $z \lesssim 9$ the other three histories also give slopes consistent with unity within $1\sigma$, with and without the line fluxes (Table~\ref{tab:masses_sfh}). Removing the AGN and little red dot candidates, in groups or all together, leaves every slope within $1.4\sigma$ of its adopted value (Appendix~\ref{app:agn}). A MIRI band that carries a line traces the instantaneous SFR, which scales with $L_\mathrm{UV}$, and a unit slope in such a bin could result from the line, not from the stellar mass. This effect is limited at $\langle z \rangle = 7.9$, because the stacks also measure the continuum in F770W, at rest-frame $\sim 0.86\,\mu$m, although the [\ion{S}{3}] doublet lies in the red part of the band. The continuum bin is the only bin whose three MIRI
bands are free of strong lines, and there the slope is consistent with one, although
without sufficient precision to establish that slope.

In the two bins at $z \lesssim 9$, the fits through the line constrained sources are shallower than the stacks (Table~\ref{tab:slopes}), by $0.6\sigma$ and $1.2\sigma$. Since individual faint sources are mostly undetected in MIRI, their masses depend more on the SED prior and the F444W line constraint than on the rest-optical continuum, a dependence that can flatten the inferred relation relative to the stacks.

\subsubsection{Normalisation}
\label{sec:norm_evol}

Each whole bin stack gives the stellar mass (Table~\ref{tab:params_z}), and so the mass to light ratio, at its own median $M_\mathrm{UV}$, which spans $-19.4$ to $-19.8$ across the four bins. Since the medians differ, we compare the bins at a common luminosity, evaluating each relation at the $M_\mathrm{UV} = -20$ pivot.

Over the three bins with sub-bin fits the normalisation at $M_\mathrm{UV} = -20$
is $8.16 \pm 0.07$, $8.28 \pm 0.12$ and $8.13 \pm 0.09$ at $\langle z \rangle = 7.9$,
$8.7$ and $9.8$, respectively. The two bins with measured line fluxes are
consistent within $1\sigma$ there. Fitting those three against redshift gives
$\mathrm{d}\log_{10} M_*/\mathrm{d}z = -0.022 \pm 0.068$~dex per unit redshift,
consistent with no evolution.

The $\langle z \rangle = 13.9$ bin has no sub-bins. Its normalisation is taken from
the whole bin stack shifted from $M_\mathrm{UV} = -19.4$ to $-20$ along the continuum
bin slope, $8.67 \pm 0.51$ on the mass error alone, with a further $0.10$~dex
from the slope error. That is $0.95\sigma$ above the mean of the other three bins. Including it, the four points give $0.086 \pm 0.092$~dex per unit redshift, $0.9\sigma$ from no evolution (Figure~\ref{fig:ml_norm_evolution_fiducial}). Our fits propagate the point errors with a fitted intrinsic scatter.

Across the four SFHs the change with redshift is consistent with zero within $1.8\sigma$ in every case, indicating that the normalisation of the stellar mass--UV luminosity
relation is already established over $z \sim 7.5$--$11.4$ and remains consistent with
little evolution out to $z \sim 14.5$ within the broader uncertainties of the shifted
$\langle z \rangle = 13.9$ stack.

\subsubsection{Dependence on the star-formation history}
\label{sec:sfhdep}

The choice of star-formation history changes the stellar mass inferred from the
same photometry. We estimate how sensitive our $M_*$--$M_\mathrm{UV}$ relations are
to the SFH by fitting the same stacks under four SFHs and taking the spread
across them. The continuum bin gives that spread with the smallest contribution from emission lines (Section~\ref{sec:zbins}). All three of its MIRI bands measure continuum, and the mass follows the shape of the rest-frame optical continuum, not the strength of a single line. The four fits include the measured
line fluxes, and the photometry only fits of the same stacks give the comparison
without them (Section~\ref{sec:twostates}).

\begin{figure}
  \centering
  \includegraphics[width=\columnwidth]{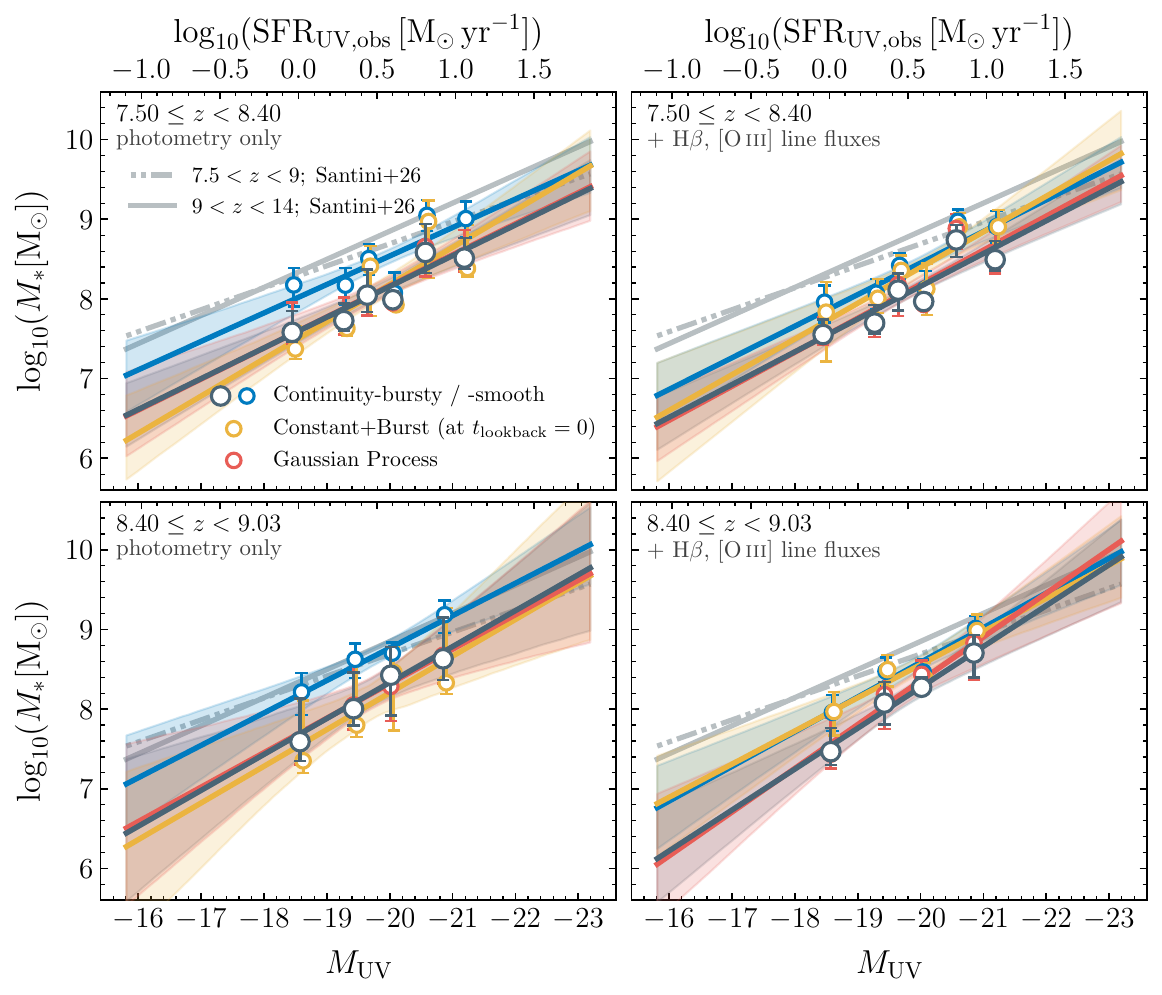}
  \caption{Stellar mass versus UV absolute magnitude for the four SFH models,
  Continuity-bursty (dark grey) and Continuity-smooth (blue), with Constant$+$Burst
  (yellow) and Gaussian Process (red). The upper row is the $\langle z \rangle = 7.9$
  bin and the lower the $\langle z \rangle = 8.7$ continuum bin. The left column
  shows the fits to the photometry alone and the right column the fits with
  the measured H$\beta$ and [\ion{O}{3}] line fluxes included. Open circles
  with error bars are the $M_\mathrm{UV}$ sub-bin stacks fitted under each model,
  the Continuity-bursty points drawn larger and in front. Lines are the Monte
  Carlo relations and the shaded regions their $16$--$84$ percentile ranges. Top axis
  of the upper row as in Figure~\ref{fig:ml_continuum_fiducial}. Grey lines in every
  panel show the $M_*$--$L_\mathrm{UV}$ relations from \citet{2025arXiv251209139S}.}
  \label{fig:ml_fiducial_before_after}
\end{figure}

Refitting the four $M_\mathrm{UV}$ sub-bins of this continuum bin under the
other three SFH priors results in slopes that are consistent with one another within $1\sigma$, with and without the line fluxes (Section~\ref{sec:slope}; Table~\ref{tab:masses_sfh}), and the prior therefore shifts the slope by an amount similar to the individual fit uncertainties. The line fluxes mainly lower the normalisation of Continuity-smooth and raise that of Constant$+$Burst, while every slope changes by less than its uncertainty. Figure~\ref{fig:ml_fiducial_before_after} compares
the $M_*$--$M_\mathrm{UV}$ relation derived from all four SFH models in the two bins
where the lines are measured. The four models all recover a monotonic fitted relation between stellar mass and UV luminosity across the range probed
($-22 \lesssim M_\mathrm{UV} \lesssim -17$).

In the continuum bin, with the measured line fluxes included, the four models separate in normalisation by $0.31$~dex between the extreme relations at $M_\mathrm{UV} = -20$, and fitted to the photometry alone the separation widens to $0.55$~dex. The separation is widest at the faint end, where the photometry constrains the fit least and the prior dominates, and the four converge toward the bright end (Figure~\ref{fig:ml_fiducial_before_after}). Continuity-smooth results in the highest mass almost everywhere, whereas the lowest is mostly Continuity-bursty with the lines and
Constant$+$Burst on the photometry alone.

On the photometry alone this pattern reflects how much each prior permits a
recent burst to dominate the rest-frame UV light. The Constant$+$Burst model,
in which a young burst can supply the observed luminosity, assigns the least
total stellar mass, since that luminosity can originate in a small mass of
very young stars. The Continuity-smooth prior requires that luminosity to be
sustained for longer and infers the largest mass, while the other two models lie between them. Once the measured line fluxes are included, the Constant$+$Burst masses become similar to those of Continuity-smooth (Figure~\ref{fig:ml_fiducial_before_after}; Table~\ref{tab:masses_sfh}), and this order is thus due more to the SFH priors than to the actual stellar masses.

\begin{figure*}
  \centering
  \includegraphics[width=0.54\textwidth]{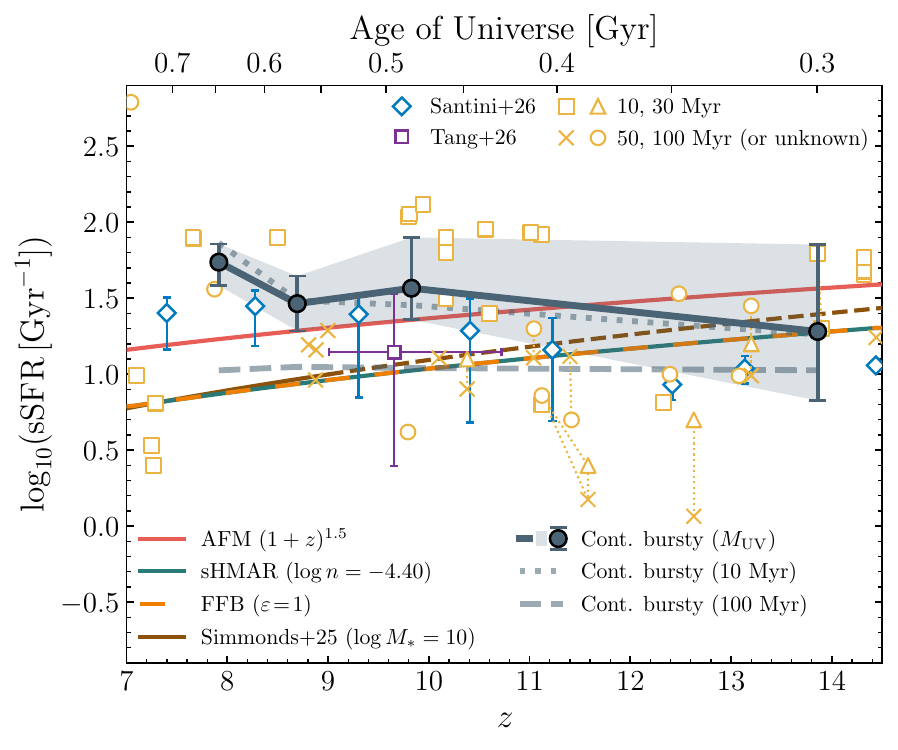}
  \caption{Specific star-formation rate with redshift for the Continuity-bursty
  SFH. Filled dark grey circles with $1\sigma$ bars, joined by a solid line
  with a $1\sigma$ grey band, mark the four binned $M_\mathrm{UV}$-based
  values, and grey dotted and dashed lines show the $10$ and $100$~Myr
  averages of the same history. The red line shows the attenuation-free model (AFM), $\mathrm{sSFR} \propto (1+z)^{1.5}$. The green line shows the accretion limit, i.e. the specific halo mass accretion rate (sHMAR) at the number density of our $\langle z \rangle = 9.8$ galaxies, on surviving mass, which coincides
  with the ideal feedback-free starburst (FFB) rate ($\varepsilon = 1$,
  orange dashed; Section~\ref{sec:ssfr_models}). Yellow symbols
  show literature measurements keyed by averaging window, with dotted lines
  joining measurements of the same object. The brown line shows the $10$~Myr
  main sequence of \citet{2025MNRAS.544.4551S} at $\log(M_*/M_\odot) = 10$ (solid
  at $3 < z < 9$, dashed beyond), blue open diamonds mark published medians
  for $\log M_*/M_\odot = 8$--$9$ (Section~\ref{sec:ssfr}), and the open purple
  square marks the $10$~Myr median of \citet{2026ApJ..1001...38T} with $16$th--$84$th percentile and redshift bars.}
  \label{fig:ssfr_z_fiducial}
\end{figure*}

\subsubsection{Comparison with the literature}
\label{sec:litcomp}

The stacks are compared with published literature relations appropriate to each
bin: \citet{2025ApJ...985...80R} at $7.5 < z < 9$, \citet{2025ApJ...979..193C}
and \citet{2024A&A...686A.128C} at $9 < z < 12$, and \citet{2025arXiv251209139S},
which spans nearly the full range. We convert the published stellar masses from the \citet{2003PASP..115..763C} and \citet{1955ApJ...121..161S} IMFs to our \citet{2001MNRAS.322..231K} IMF with the factors of \citet{2019MNRAS.488.3143B}, and leave the cosmologies of these studies as published.
The \citet{2025ApJ...979..193C} and \citet{2024A&A...686A.128C} relations are
star-forming main sequences rather than $M_*$--$L_\mathrm{UV}$ relations, and we convert their SFRs to a Kroupa IMF \citep{2014ARA&A..52..415M} and place them on the
$M_\mathrm{UV}$ axis with the \citet{2012ARA&A..50..531K} calibration.
Figure~\ref{fig:ml_norm_evolution_fiducial} also shows the \citet{2025MNRAS.544.4551S} star-forming main sequence, inverted at the UV star-formation rate corresponding to $M_\mathrm{UV} = -20$ for $100$ and $10$~Myr averages. The main sequence fit spans only $z \leq 9$, and its $10$~Myr curve extends below the stellar mass range covered by the fit.

Our continuum bin slope is within $1.6\sigma$ of every published relation considered here \citep{2025ApJ...985...80R,2025arXiv251209139S,2024A&A...686A.128C,2025ApJ...979..193C,2026ApJ...998..217L}.
At fixed UV luminosity our fiducial Continuity-bursty masses are systematically lower than the published JWST relations of Figure~\ref{fig:ml_continuum_fiducial}. Evaluated at $M_\mathrm{UV} = -20$, the offset is $0.18$--$1.04$~dex across the bins for the relations fitted at that magnitude. It is smallest against the $9 < z < 14$ relation of \citet{2025arXiv251209139S} at
$\langle z \rangle = 13.9$ and largest against the $\mathrm{SFR_{10}}$-based relation of \citet{2025ApJ...979..193C} at $\langle z \rangle = 9.8$. The two relations that do not reach $M_\mathrm{UV} = -20$ (\citealt{2024A&A...686A.128C}; the $\mathrm{SFR_{100}}$-based relation of \citealt{2025ApJ...979..193C}) are also higher than ours within their fitted ranges. The pre-JWST relation of \citet{2021ApJ...922...29S}, in contrast, is consistent with our normalisations within $1\sigma$ at $z = 9$ and $10$ and within $2\sigma$ at $z = 8$ (Figure~\ref{fig:ml_norm_evolution_fiducial}). Our low mass to light ratios are those expected for young, bursty stellar populations.

With the line fluxes included, the adopted star-formation history prior explains part of the offset from the published JWST relations at $z \lesssim 10$ but not all of it, because all of those in Figure~\ref{fig:ml_continuum_fiducial} that reach $M_\mathrm{UV} = -20$ lie above the highest of the relations from our four SFHs (Section~\ref{sec:sfhdep}), by $0.11$ to $0.77$~dex. Of the relations compared here, only the two of \citet{2025arXiv251209139S}, at $7.5 < z < 9$ and $9 < z < 14$, cover the median redshifts of all our bins, and like ours they are consistent with no evolution.

Close to the redshift of the $\langle z \rangle = 9.8$ bin, the median stellar mass of $45$
spectroscopically confirmed galaxies at $9.0 < z < 10.8$ \citep{2026ApJ..1001...38T}, $\log M_*/M_\odot = 8.51$ on our IMF, lies $0.40$~dex above our fiducial relation at their median
$M_\mathrm{UV} = -19.83$. This offset is within the $1\sigma$ spread of that sample, but it is larger than can be explained by the choice among our four histories, because that median is above even the highest relation among them at the same luminosity (Sections~\ref{sec:sfhdep} and~\ref{sec:sfh_systematic}). The selection of our sample could contribute to the remaining offset, although the present data cannot quantify this contribution (Section~\ref{sec:young}).

\subsection{Specific star-formation rate}
\label{sec:ssfr}

The specific star-formation rate of a stack is its dust-corrected,
$M_\mathrm{UV}$-based SFR divided by the stellar mass, both tabulated in Table~\ref{tab:params_z}. The sSFR is high and approximately constant across the probed range, with a mean of $1.51$ in $\log_{10}(\mathrm{sSFR}/\mathrm{Gyr}^{-1})$, or $33\,\mathrm{Gyr}^{-1}$ (Figure~\ref{fig:ssfr_z_fiducial}). If the absolute star-formation rate remained at its present value, this specific rate would double the stellar mass in $\sim 31$~Myr. The $10$ and $100$~Myr averaged sSFRs are formed
sample by sample from the posterior, each draw giving the ratio of its star-formation rate averaged over the window to its stellar mass. Taking the ratio of the pointwise median $\mathrm{SFR}(t)$ curve to the median $M_*$ changes them by at most $0.12$~dex at $z \lesssim 10$ and by up to $0.32$~dex at $\langle z \rangle = 13.9$, since bursts at different ages in different posterior draws do not align in the median at each lookback time.

Figure~\ref{fig:ssfr_z_fiducial} shows the $M_\mathrm{UV}$-based rate as a function of redshift for our fiducial
Continuity-bursty model over $\langle z \rangle = 7.9$--$13.9$ (cosmic ages
$0.65$--$0.30$~Gyr), compared with a compilation of literature measurements
\citep{Robertson2023,ArrabalHaro2023,2023MNRAS.522.6236T,2023ApJ...957L..34W,2023Natur.618..480R,Carniani2024,Harikane2024,2024ApJ...976..160H,2024A&A...689A.152D,2024ApJ...973....8H,Helton2025,Wu2025,Witstok2025,Naidu2025,2025A&A...695A.250A,2025ApJ...988L..10K,2025ApJ...993..224D,2025NatAs...9..155Z,2025MNRAS.537.3662T,2025ApJ...980..225T}
and the medians of \citet{2025arXiv251209139S}. The figure also draws three model rates, introduced in Section~\ref{sec:ssfr_models}. Across the four bins the stellar
mass remains within $\log M_*/M_\odot = 7.82$ to $8.34$, at median $M_\mathrm{UV}$ between $-19.4$ and $-19.8$.

\subsubsection{Evolution with redshift and comparison with the literature}
\label{sec:ssfr_obs}

We fit the sSFR against redshift, weighting each bin by the inverse square of
its error and scaling the covariance by $\chi^2$ per degree of freedom where that ratio exceeds $1$, and with the line fluxes included we obtain a slope of $-0.082 \pm 0.081$~dex per unit redshift through all four bins. The slope through the three bins below $\langle z \rangle = 13.9$ and the slopes from the photometry alone are likewise consistent with zero, and the lower sSFR of the $\langle z \rangle = 13.9$ bin is consistent within $1\sigma$
with no change. The sSFR shows no significant evolution at $z > 7.5$ under any of the four histories (Appendix~\ref{app:ssfr_sfh}).

For comparison, the photometric main sequence of JADES galaxies at $3 < z < 9$
evolves as $\mathrm{sSFR}_{10} \propto (1+z)^{2.30}$, at stellar masses above those of our stacks \citep{2025MNRAS.544.4551S}, and extrapolated beyond their redshift range it would predict a continuing rise. The compilation of individual galaxy measurements (yellow symbols) spans $0.9$~dex at $7.5 \leq z < 9$ and $\lesssim 1$~dex at $z \gtrsim 13$, a range that can result from the diversity
of star-formation histories among early galaxies, the measurement uncertainties,
and the different selections behind the individual samples. We apply no IMF
or cosmology conversion to the compilation, since both cancel in the ratio.
Our stacked Continuity-bursty sSFR (filled dark grey circles) lies in the upper
part of this scatter from $\langle z \rangle = 7.9$ to $9.8$, and in the middle of
that scatter in the highest redshift bin. At $\langle z \rangle = 9.8$ the $10$~Myr
average of our stack lies $0.31$~dex above the median of $45$ spectroscopically
confirmed galaxies at $9.0 < z < 10.8$ ($14\,\mathrm{Gyr}^{-1}$ over the same window), an offset within the $1\sigma$ spread of that sample \citep{2026ApJ..1001...38T}. The two measurements are not independent, since $26$ of the $36$ galaxies of this bin are in the parent sample of that study.

Within the fitted histories, the $10$~Myr average exceeds the $100$~Myr average in fifteen of the sixteen model--bin combinations, the exception being the Gaussian Process at $\langle z \rangle = 13.9$
(Appendix~\ref{app:ssfr_sfh}). We test whether this contrast is a real rise or
an artefact of the fitted histories by comparing it with mocks of each bin that have a constant star-formation rate. At $\langle z \rangle = 7.9$ the contrast exceeds that of the flat mocks under every SFH, providing the clearest evidence in our data of a recent
rise in the star-formation rate, characteristic of the bursty star formation examined
in Section~\ref{sec:burstiness}. At $\langle z \rangle = 9.8$ it exceeds the flat mocks under two of the four SFHs, Continuity-smooth and Constant$+$Burst,
but not under the fiducial Continuity-bursty. At $\langle z \rangle = 8.7$ and $13.9$ it remains within the range of the flat mocks under all four (Appendix~\ref{app:tests_mocks}).

\subsubsection{Comparison with star-formation models}
\label{sec:ssfr_models}

The attenuation-free model \citep[AFM;][]{2023MNRAS.522.3986F,2024A&A...684A.207F} ties star formation to the gas free-fall time. Its specific rate, $\mathrm{sSFR} = 0.64\,(1+z)^{1.5}\,\mathrm{Gyr}^{-1}$, rises slowly across our probed redshift range and matches our stacks within $1\sigma$ in every bin except $\langle z \rangle = 7.9$, the stack of that bin exceeding it by $0.51$~dex ($3.7\sigma$). The $10$~Myr average of the fiducial history exceeds the AFM up to $\langle z \rangle = 9.8$, whereas the $100$~Myr average remains below it in every bin, and whether these galaxies lie above the model depends on the timescale compared.

In accretion-driven star formation, the star-formation rate traces halo growth
as $\mathrm{SFR} = \varepsilon f_b \dot{M}_h$, where $\varepsilon$ is the
star-formation efficiency, $f_b$ the cosmic baryon fraction, and $\dot{M}_h$
the halo mass growth rate. When $\varepsilon$ is constant in time, the assembled stellar mass is $M_* = \varepsilon f_b M_h$. These prefactors cancel in the specific rate, and the sSFR is given by the specific halo mass accretion rate (sHMAR), $\dot{M}_h/M_h$. We evaluate the sHMAR along a halo track, i.e. for haloes that keep the cumulative comoving number density of our $\langle z \rangle = 9.8$ galaxies as they grow, with the density and the halo mass function of Section~\ref{sec:ffb_eff}. On this halo track, for which we assume that haloes keep their rank in mass, that rate is $\sim 8\,\mathrm{Gyr}^{-1}$ at $\langle z \rangle = 9.8$. Our specific rates use the surviving stellar mass, at this redshift about $76$\% of the mass formed along the track for \textsc{bagpipes} stellar populations at $0.1\,Z_\odot$. The surviving fraction applies to the stellar mass only, since the star-formation rate counts all the stars formed. We divide the specific accretion rate at every redshift by the corresponding surviving fraction, which raises it to $10.6\,\mathrm{Gyr}^{-1}$ at $\langle z \rangle = 9.8$. The resulting rate depends only weakly on the adopted density, changing by at most $0.02$~dex at the number densities of the other bins. Models of this kind reach it when the efficiency is constant and remain below it when the efficiency declines with time, and we hereafter call it the accretion limit (green line in Figure~\ref{fig:ssfr_z_fiducial}). The ideal feedback-free starburst (FFB; \citealt{2023MNRAS.523.3201D}), the most efficient case, with all accreted gas converted into stars, coincides with this limit in the sSFR--$z$ plane, and distinguishing it from less efficient cases requires the star-formation rate at a known halo mass (Section~\ref{sec:ffb_eff}).

Our measurements are $0.87$, $0.53$ and $0.54$~dex higher than the accretion limit at $\langle z \rangle = 7.9$, $8.7$ and $9.8$, respectively, and are consistent with it only in the $\langle z \rangle = 13.9$ bin. The $100$~Myr average of the fiducial history is closer to this limit at $z \lesssim 10$. This average is, however, largely determined by the star-formation history prior, since the fits find a nearly uniform $100$~Myr rate for a wide range of input histories (Appendix~\ref{app:tests_mocks}).

\section{Discussion}
\label{sec:discussion}

Early galaxies may assemble their stellar mass in short bursts or smoothly, following the gas accretion onto their haloes. If star formation is bursty and a recent burst dominates the UV light and the measured stellar mass, neither the stellar mass per unit UV luminosity nor the specific star-formation rate evolves with cosmic time. We find no significant evolution in either quantity (Sections~\ref{sec:mass_luv} and~\ref{sec:ssfr}). We test the bursty hypothesis first with the star-formation properties of the stacks (Section~\ref{sec:burstiness}) and then against the smooth alternative (Section~\ref{sec:ffb}). The present data are consistent with the hypothesis, and the accretion-driven models considered here do not reach the observed specific rates at $z \lesssim 10$, whereas the AFM lies closest to the data. The data cannot, however, exclude an older population outshone by the young stars, which would raise the stellar masses and lower these rates. We examine how well the masses are constrained (Section~\ref{sec:mass_constraints}). Finally, we consider whether the sample selection could contribute to the high specific rates (Section~\ref{sec:young}).

\subsection{Bursty and young stellar populations}
\label{sec:burstiness}

The sSFR and the normalisation of the $M_*$--$M_\mathrm{UV}$ relation are equivalent apart from the dust attenuation $A_V$ (which we find to be small, Table~\ref{tab:params_z}), and the lack of evolution in both has a common origin. Burstiness is one route to the non-evolving normalisation, because if the current burst produces the rest-UV light
\citep[e.g.][]{2023MNRAS.521..497M,2023ApJ...955L..35S} and most of the measured stellar mass, the $M_*$--$L_\mathrm{UV}$ relation follows the burst and is independent of cosmic time. If the mass were instead accumulating steadily beneath a UV luminosity that tracks the
instantaneous SFR, the normalisation would rise with cosmic time as mass
builds at fixed luminosity, as seen in the pre-JWST relations at $z = 6$--$10$
(Figure~\ref{fig:ml_norm_evolution_fiducial}). Our bins, however, show no significant rise, suggesting that recent star formation dominates the measured mass as well as the UV luminosity.

\begin{figure}
  \centering
  \includegraphics[width=\columnwidth]{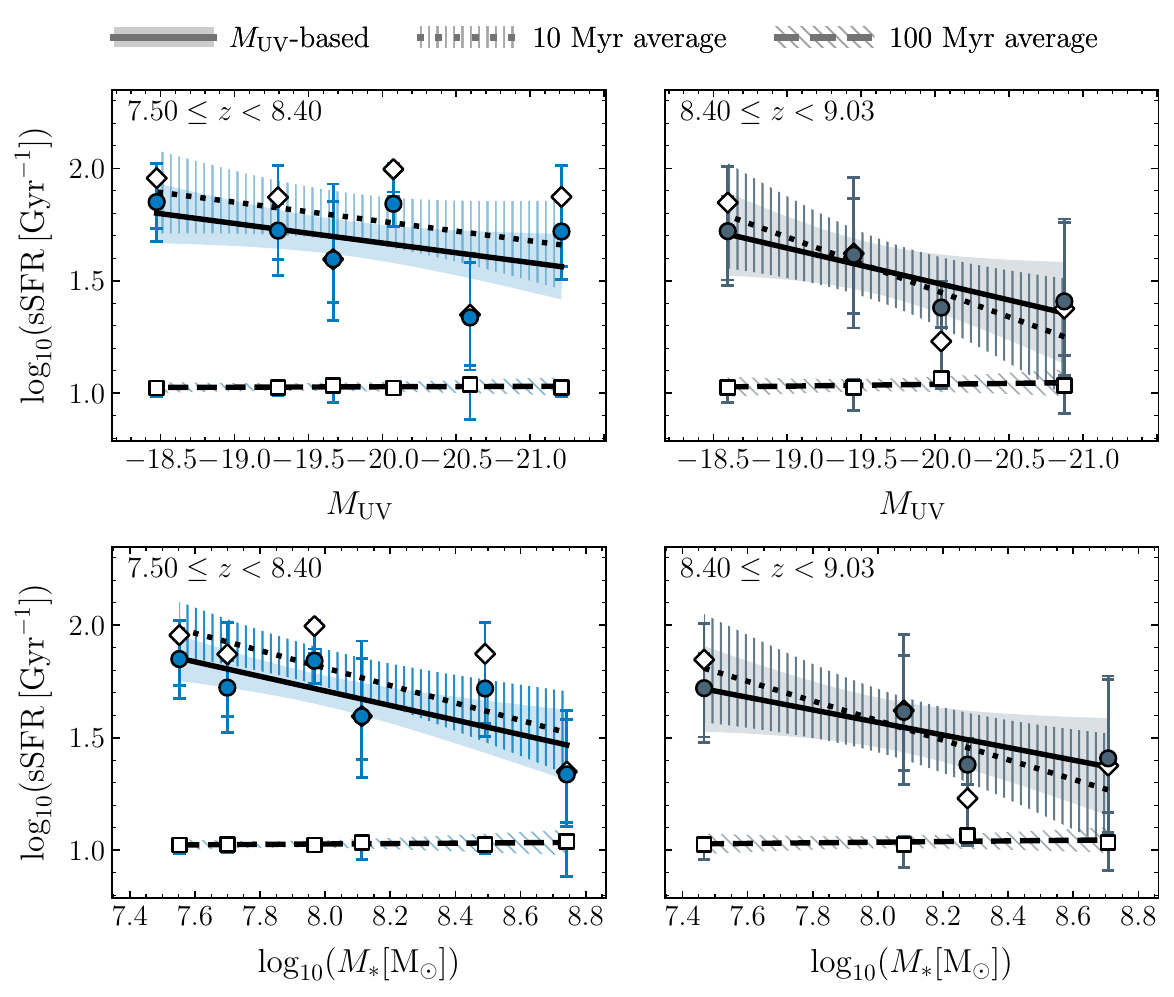}
  \caption{Specific star-formation rate of the $M_\mathrm{UV}$ sub-bin stacks under
  the fiducial Continuity-bursty model against $M_\mathrm{UV}$ (top) and stellar
  mass (bottom), at $z = 7.50$--$8.40$ (left, blue) and in the $z = 8.40$--$9.03$
  continuum bin (right, dark grey). Filled circles mark the $M_\mathrm{UV}$-based
  rate, open diamonds the $10$~Myr average and open squares the $100$~Myr average
  of each stack, with error bars spanning the $16$th to $84$th percentiles. Black
  solid, dotted and dashed lines show least squares fits across the stacks in that
  order, each with its $1\sigma$ band in the bin colour (shaded, vertically hatched
  and diagonally hatched).}
  \label{fig:ssfr_muv_mass_fiducial}
\end{figure}

The lack of evolution with redshift does not exclude a dependence of the sSFR on luminosity or stellar mass within a bin. Figure~\ref{fig:ssfr_muv_mass_fiducial} shows the sSFR against $M_\mathrm{UV}$
and against $\log M_*$ within the two bins where the lines are measured, for the $M_\mathrm{UV}$-based rate and for the $10$ and $100$~Myr averages of the fitted history. The errors of all three rates span the $16$th--$84$th percentiles, and those of the $M_\mathrm{UV}$-based rate include the uncertainties on $M_\mathrm{UV}$, $A_V$, and stellar mass. We fit each rate with half of this range as its error and an intrinsic scatter term, and detect no significant trend on either axis, in either bin. For the $M_\mathrm{UV}$-based rate against $M_\mathrm{UV}$, this null trend is expected from the definition $\log \mathrm{sSFR} = \log L_\mathrm{UV} - \log M_*$ (modulo a dust term).\footnote{A relation of slope $\alpha = \mathrm{d}\log M_*/\mathrm{d}\log L_\mathrm{UV}$ gives an sSFR slope of $0.4(\alpha - 1)$ against $M_\mathrm{UV}$, which vanishes for the $\alpha \sim 1$ we measure in Section~\ref{sec:slope}.} As a function of $\log M_*$ the same rate shows marginal trends of at most $1.8\sigma$ from zero, which can result from scatter alone, because scatter toward higher stellar mass at fixed luminosity lowers the sSFR by the same factor. The fits nevertheless admit changes of $0.7$ to $1.4$~dex across the range covered by the sub-bins at $2\sigma$ for the $M_\mathrm{UV}$-based and $10$~Myr rates, and the data allow a uniform sSFR but do not demonstrate it.

The stellar ages under the fiducial history are further evidence of recent star formation, with mass-weighted values of $18$--$36$~Myr and values of $6$--$10$~Myr weighted by the rest-frame $1500$~\AA\ luminosity at $z \lesssim 10$, pointing to stellar populations dominated by very young, massive stars. Even so, the
mass-weighted age posteriors are skewed toward older values, reaching $56$--$80$~Myr at the $84$th percentile, and consequently do not rule out an older population beneath the young component. The specific star-formation rate gives the same timescale, with a mass doubling time (Section~\ref{sec:ssfr}) inside the mass-weighted range above. This estimate is partly independent of the fitted histories, since the numerator of the specific rate is measured from the UV luminosity, whereas its denominator is the fitted mass. Semi-analytic galaxies at $z \gtrsim 12$ likewise
form the most recent half of their stellar mass within $t_{50} \lesssim 30$~Myr
\citep{2026arXiv260702650Y}.

The fitted star-formation histories also indicate the timescale on which star formation varies, although these inferences are more uncertain than those above, since the histories are the result of modelling. In the lowest redshift bin ($\langle z \rangle = 7.9$), the $10$~Myr average is higher than the $100$~Myr average by more than we find for mock galaxies with a constant star-formation rate (Section~\ref{sec:ssfr_obs}), indicating a recent increase in the SFR of this stack, on a timescale shorter than $100$~Myr. This recent rise, together with an sSFR that shows no significant trend with redshift or, within the two bins at $z \lesssim 9$, with UV luminosity and stellar mass (Figure~\ref{fig:ssfr_muv_mass_fiducial}), is consistent with the bursty scenario.

Several models predict a trend in the normalisation not seen in our bins, a mass at fixed $M_\mathrm{UV}$ that decreases toward higher redshift, whether through progressively younger
stellar populations \citep{2025MNRAS.539.2409D}, a main sequence that rises
in normalisation (\citealt{2026arXiv260903537L}; the Shark curve of
Figure~\ref{fig:ml_norm_evolution_fiducial}), or a baseline star-formation rate
that follows the halo accretion rate \citep{2026arXiv261103790G}. Bursty star formation does not necessarily remove this trend, since a regulator model with stochastic star formation gives the same decrease \citep{2024arXiv240504578K}, as does the FIREbox$^\mathrm{HR}$ simulation \citep{2025MNRAS.536..988F}. Burstiness thus leads to a constant normalisation when the current burst has formed most of the stellar mass, and not in general.

The constant normalisation suggests that the UV-bright galaxies found in excess at $z > 10$ (Section~\ref{sec:intro}) are not anomalously massive for their luminosity. Short timescale bursts can contribute to that excess by raising the bright end of the UV luminosity function \citep{2024ApJ...975..192G,2025ApJ...979..193C,2023ApJ...955L..35S,2023MNRAS.525.3254S}, but may not account for all of it, since mass dependent stochasticity underpredicts the counts at $z \sim 13.5$ \citep{2024ApJ...975..192G,2026arXiv260416666M}.

\subsection{Implications for star-formation models}
\label{sec:ffb}

\begin{figure}
  \centering
  \includegraphics[width=0.9\columnwidth]{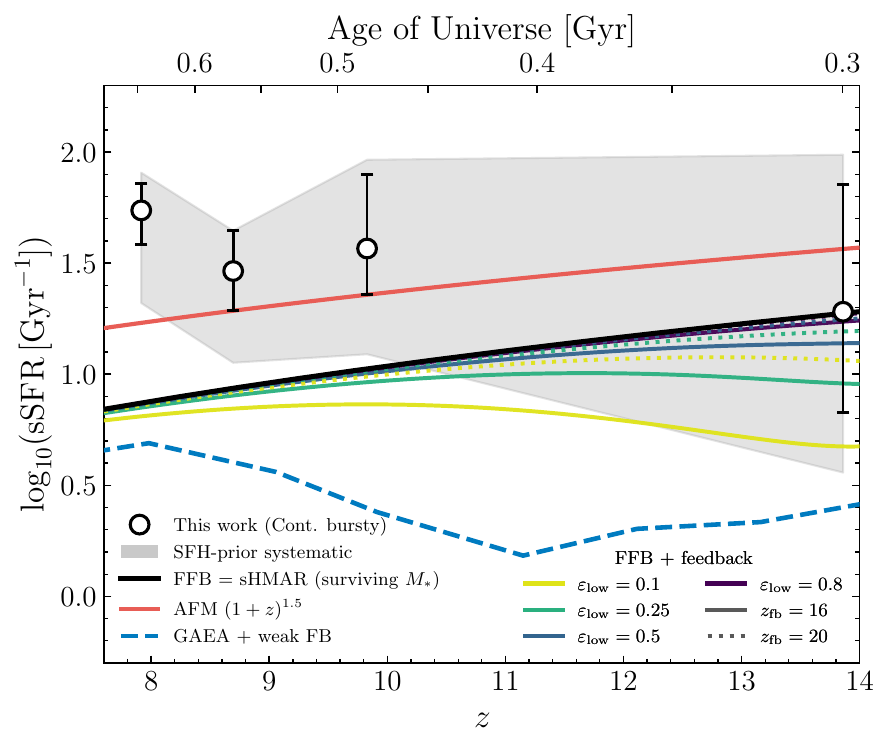}
  \caption{Specific star-formation rate versus redshift, confronting the
  star-formation models with our Continuity-bursty stacks (open circles). The
  grey band spans the full $1\sigma$ range across the four SFHs
  (lowest lower bound to highest upper bound). The black line is the accretion limit on surviving mass (Section~\ref{sec:ssfr_models}), which equals the ideal \mbox{feedback-free} starburst (FFB) rate and bounds every accretion-driven model with an efficiency constant or declining in time.
  The red line is the attenuation-free model (AFM), $\propto (1+z)^{1.5}$. The yellow to purple curves, darker for higher residual efficiency $\varepsilon_\mathrm{low}$,
  show the FFB $+$ feedback composite for transition redshifts $z_\mathrm{fb} = 16$
  (solid) and $20$ (dotted), and the blue dashed curve shows the \textsc{gaea}
  ``FFB $+$ weak feedback'' model \citep[median of $10^8$--$10^9\,M_\odot$
  galaxies;][]{2025arXiv251103787C,2025arXiv251209139S}.}
  \label{fig:ffb_composite_fiducial}
\end{figure}

The high sSFRs we find (Section~\ref{sec:ssfr}) could have an alternative explanation in the models proposed for the UV-bright galaxies at $z > 10$, and we examine two of them, the AFM and the accretion-driven FFB. Figure~\ref{fig:ffb_composite_fiducial} compares both models and a semi-analytic realisation of the FFB with our Continuity-bursty stacks.

In the AFM \citep{2023MNRAS.522.3986F,2024A&A...684A.207F} the star-formation rate is tied to the gas free-fall time, a fixed fraction of the Hubble time, and not to the gas accretion onto the halo. Most of its stars form at a constant rate within the last free-fall time, about $50$~Myr at $z = 8$--$10$. The normalisation of its specific rate is determined by this timescale without free parameters and does not depend on the star-formation efficiency when that efficiency is constant over a free-fall time. Of the models considered here, the AFM lies closest to our data (Section~\ref{sec:ssfr_models}). In this model, galaxies with a specific rate above $25\,\mathrm{Gyr}^{-1}$ drive outflows that clear their dust \citep{2024A&A...684A.207F}, a level the accretion-driven models do not reach across our redshift range (Figure~\ref{fig:ffb_composite_fiducial}; see also \citealt{2026ApJ..1003..170S}). Our specific rates at $\langle z \rangle = 7.9$ are consistent with this criterion, reaching $31.1$ to $60.8\,\mathrm{Gyr}^{-1}$ under the four histories, but are more than $2\sigma$ above it only under Continuity-bursty and Constant$+$Burst. The low attenuation preferred by our fits to the whole bin stack at that redshift, $A_V \lesssim 0.3$, is also expected from early dust clearing, although the fits do not constrain $A_V$ independently of the star-formation history. Since its specific rate matches ours at $\langle z \rangle \geq 8.7$, the AFM remains a possible alternative explanation there, but our data cannot confirm the dust clearing it describes.

In the FFB \citep{2023MNRAS.523.3201D} all accreted gas is converted into stars above a density threshold, and the efficiency reaches the maximum allowed by the gas supply, making the FFB the most efficient version of the accretion-driven models. Although it forms stars in short starbursts, its overall star-formation rate follows the gas accretion onto the halo, and in this sense it is a smooth model. In such models the efficiency can be constant or decline with time, and we compare our stacks with these two cases (Sections~\ref{sec:ffb_limit} and~\ref{sec:ffb_eff}).

\subsubsection{Constant efficiency and the accretion limit}
\label{sec:ffb_limit}

No accretion-driven model with a constant efficiency can exceed the accretion limit, even at the maximal feedback-free efficiency, and the excess of our stacks at $z \lesssim 10$ (Section~\ref{sec:ssfr_models}) is consequently an excess over every such model. The spread across the four SFHs and the $1\sigma$ errors of each, the grey band of Figure~\ref{fig:ffb_composite_fiducial}, reduce that excess at $z \lesssim 10$, leaving the lower edge of the band $0.45$, $0.11$ and $0.07$~dex above the limit at $\langle z \rangle = 7.9$, $8.7$ and $9.8$, respectively. The excess in the latter two bins is then small but not removed under any of the four histories.

Since the $100$~Myr average is largely determined by the star-formation history prior (Section~\ref{sec:ssfr_models}), the excess over the accretion limit refers strictly to the recent rate and indicates that our galaxies at $z \lesssim 10$ form stars at specific rates above those supplied by the halo mass accretion at a constant efficiency. It is consistent with a scenario in which star formation is driven by bursts triggered by gas accretion or merger events \citep{McClymont2025}, in place of the steady conversion of accreted gas expected in equilibrium growth models. Averaged over the last $10$~Myr, morphologically selected mergers in the same six fields at $5 < z < 8$ form stars about $1.8$ times faster than isolated galaxies of the same mass and redshift \citep{2026A&A...714A.287C}. Mergers trigger such bursts, but they are a minority of that population and do not account for the entire excess over the accretion limit.

\subsubsection{Declining efficiency and the implied stellar mass}
\label{sec:ffb_eff}

If the efficiency instead declines with cosmic time, as in an early FFB burst that
terminates above the observed window when feedback and gas depletion take over, the redshift dependence of the predicted rate changes while its normalisation remains at or below the accretion limit. In such an FFB$+$feedback composite the efficiency is unity above
a transition redshift $z_\mathrm{fb}$ and drops smoothly, over about two units of redshift, to a residual value $\varepsilon_\mathrm{low}$ below it. We evaluate this
composite for $z_\mathrm{fb} = 16$ and $20$ and $\varepsilon_\mathrm{low} = 0.1$,
$0.25$, $0.5$ and $0.8$ on the same halo track. Such a composite can reproduce the flat redshift dependence of the observed specific rates across
$\langle z \rangle = 7.9$--$13.9$ (Figure~\ref{fig:ffb_composite_fiducial}). Across its full parameter space, however, the highest curve ($z_\mathrm{fb} = 20$, $\varepsilon_\mathrm{low} = 0.8$) only reaches the accretion limit, while the others are lower. The composite is similar to the ``FFB $+$ weak feedback'' variant of the \textsc{gaea} semi-analytic model \citep{2025arXiv251103787C,2025arXiv251209139S}. In that variant the gas is converted into stars early and in bursts, with feedback-free star formation active above $z = 10$, leaving only milder activity below that redshift. The \textsc{gaea} track (the median of $10^8$--$10^9\,M_\odot$ model galaxies) likewise does not exceed the accretion limit. With our stellar masses, therefore, none of the accretion-driven models considered here reproduces the observed specific rates at $z \lesssim 10$.

In accretion-driven models star formation follows halo growth smoothly, tying the star-formation rate and the assembled mass to the same growth. Since their specific rates lie below ours at $z \lesssim 10$, a model matched to our star-formation rate has a higher stellar mass than we measure. The efficiency cancels in the specific rate but not in the star-formation rate, $\varepsilon = \mathrm{SFR}/(f_b \dot{M}_h)$. Once the halo mass is known, the SFR constrains $\varepsilon$, and we apply this test first at $\langle z \rangle = 9.8$, the highest redshift bin with a line constraint.

We obtain the halo mass at $\langle z \rangle = 9.8$ by abundance matching,
equating the cumulative comoving number density of galaxies brighter than the median
$M_\mathrm{UV}$ of that bin, $-19.81$, to that of haloes above a given mass. We
evaluate the galaxy density at $z = 9.83$ from nine published UV luminosity functions
\citep{2021AJ....162...47B,2024ApJ...965..169A,2024MNRAS.533.3222D,2024ApJ...969L...2F,2025ApJ...980..138H,2025ApJ...992...63W,Chemerynska2026,Kreilgaard2026,SunYan2026},
each interpolated in redshift where needed and converted to our cosmology, and
adopt their median, $\log n = -4.40\,\mathrm{Mpc}^{-3}$. Matching this density to the \citet{2013ApJ...770...57B} halo mass function, a high-redshift recalibration of \citet{2008ApJ...688..709T}, yields $\log M_h/M_\odot = 10.60$,
with the individual luminosity functions spanning $10.48$ to $10.77$.

The halo mass alone cannot show whether these galaxies reach the feedback-free regime, because the matched mass depends on the scatter assumed between UV luminosity and halo mass. Without that scatter it coincides with the FFB threshold of \citet{2023MNRAS.523.3201D} for star formation in shells, $\log M_h/M_\odot \sim 10.6$ at this redshift, whereas a log-normal scatter of $1.0$~mag places it $0.2$~dex below this threshold. We use the halo mass here only to infer the efficiency of these galaxies.

At $\langle z \rangle = 9.8$, the halo track fixes $\dot{M}_h$, and matching
the star-formation rate of the FFB$+$feedback composite (whose efficiency has
already dropped to $\varepsilon_\mathrm{low}$ for $z_\mathrm{fb} = 16$) to our
observed $\mathrm{SFR} = 4.84\,M_\odot\,\mathrm{yr}^{-1}$ (Table~\ref{tab:params_z})
requires $\varepsilon_\mathrm{low} \sim 0.1$. This value is far below an efficiency
near unity for a feedback-free starburst. At this halo mass, the star-formation
rate of our $\langle z \rangle = 9.8$ stack does not correspond to an ongoing
ideal FFB phase, although an FFB phase that ended before this redshift, as in the composite, remains possible.

The accretion-driven models can match the star-formation rate or the stellar mass of this stack, but not both. With $\varepsilon_\mathrm{low} \sim 0.1$ the composite matches our SFR but overpredicts the stellar mass, resulting in $\log M_*/M_\odot \sim 8.8$ for the surviving stars, while our SED fits measure $8.12$ (Table~\ref{tab:params_z}),
an offset of $\sim 0.7$~dex. Most of that offset is the excess in the specific rate (Section~\ref{sec:ssfr_models}) expressed in stellar mass, because any model at or below the accretion limit can match our SFR only with a stellar mass higher than ours by at least the ratio of our specific rate to that limit. The remainder is the mass formed by the composite in its early FFB phase. The full mass offset is more than twice the spread across the four SFHs that remains once the predicted lines are included ($0.28$~dex at $M_\mathrm{UV} = -20$; Section~\ref{sec:sfh_systematic}). The choice among our four histories therefore cannot explain it, whereas an older population outshone by the young stars could (Section~\ref{sec:ffb_mass}).

The same test is inconclusive in the highest redshift bin ($\langle z \rangle = 13.9$, $z = 12.55$--$15.55$, five galaxies), because its fits use photometry alone with a single MIRI detection (F770W) and its $M_\mathrm{UV}$-based star-formation rate has wide errors ($\mathrm{SFR} = 4.20^{+6.26}_{-1.70}\,M_\odot\,\mathrm{yr}^{-1}$; Table~\ref{tab:params_z}). Only three of the nine luminosity functions have published parameters both below and above this redshift, and those at $z \geq 14$ are extrapolated or only weakly constrained by data \citep{2025ApJ...980..138H,2024MNRAS.533.3222D,2024ApJ...969L...2F}. Matching the composite to this SFR on the corresponding halo track requires $\varepsilon_\mathrm{low} \sim 0.23$, with $0.13$--$0.59$ across the $16$--$84$ percentile range of the SFR, a value consistent within $2\sigma$ with $\varepsilon_\mathrm{low} \sim 0.1$ at $\langle z \rangle = 9.8$ and also with the ideal FFB efficiency of $\varepsilon = 1$. At this redshift, unlike at $\langle z \rangle = 9.8$, an ongoing FFB phase can therefore be neither established nor excluded. Since the observed specific rate of this bin is already at the accretion limit (Section~\ref{sec:ssfr_models}), the specific rate excess that accounts for most of the mass offset at $\langle z \rangle = 9.8$ is absent, and the implied stellar mass agrees with the measured mass within the SFH spread of this bin ($0.48$~dex; Section~\ref{sec:sfh_systematic}). With its wide errors, however, the $\langle z \rangle = 13.9$ bin cannot test whether the accretion-driven models overpredict the stellar mass.

\subsection{Systematic uncertainties of the stellar masses}
\label{sec:mass_constraints}

\subsubsection{Outshining and burstiness}
\label{sec:ffb_mass}

The mass overprediction of the accretion-driven models (Section~\ref{sec:ffb_eff}) could result from outshining or from star formation burstier than the smooth assembly those models assume. Bright young stars can outshine an underlying older population at rest-UV to optical wavelengths, even if it contains most of the stellar mass \citep{2001ApJ...559..620P}. If the models are correct and our masses are biased low by outshining, the older population is several times as massive as our inferred stellar mass, the true specific rate is lower, and these galaxies assembled most of their mass before the current burst. If instead our masses are correct, these
galaxies are genuinely young and low in mass, and the high specific rate results from ongoing burstiness stronger than accretion-driven scenarios permit. The two scenarios differ primarily in stellar mass, and the current data cannot separate them. The photometry does not exclude an older population even with our MIRI rest-optical coverage (Appendix~\ref{app:degen_subbins}), nor do the line fluxes, which constrain mainly the young stars (Appendix~\ref{app:tests_mocks}).

This ambiguity makes stellar masses sensitive to the assumed SFH in other samples as well. Refit under a range of SFHs, the sSFR of a single $z \gtrsim 10$ sample spans $\sim 0.7$~dex
\citep[Appendix~A of][]{2025arXiv251209139S} and the EPOCHS $z \sim 10.5$ stellar mass density shifts by $\sim 0.75$~dex \citep{2025ApJ...978...89H}. In our sample, the sSFR averaged over $10$~Myr at $\langle z \rangle = 8.7$ is higher than the photometric main sequence of JADES galaxies (\citealt{2025MNRAS.544.4551S}; Section~\ref{sec:ssfr_obs}), and the choice of prior accounts for about half of this difference.

\subsubsection{Narrowing the star-formation history spread with measured line fluxes}
\label{sec:sfh_systematic}

Distinguishing a genuinely young, bursty population from a population with a
substantial older component depends on the rest-frame optical. The bright lines constrain a recent burst, and the continuum redward of the Balmer break an underlying evolved population. By $z \sim 11$ these features pass out of the NIRCam range, leaving mainly the rest-frame UV. For the young, bursty galaxies
that are likely typical at these redshifts, the same rest-UV photometry can then
be reproduced by a young burst or by an older, higher mass population, illustrating the sensitivity of the stellar mass to the assumed star-formation history. The specific star-formation rate inherits that sensitivity, leaving
a flat, non-evolving sSFR only as secure as the underlying masses.

In fits to the photometry alone, the four SFH priors disagree on the stellar
mass at fixed $M_\mathrm{UV}$ (Section~\ref{sec:mass_luv}). We measure this disagreement as the spread between the highest and the lowest of the four fitted relations at $M_\mathrm{UV} = -20$, as in Section~\ref{sec:sfhdep}. This spread is $0.38$~dex at $\langle z \rangle = 7.9$ and $0.55$~dex at $\langle z \rangle = 8.7$, and could have a simple origin in outshining (Section~\ref{sec:ffb_mass}).

Adding the measured H$\beta$ and [\ion{O}{3}] fluxes
to the likelihood, with the same photometry and a free ionisation parameter,
narrows the spread to $0.29$~dex at $\langle z \rangle = 7.9$ and $0.31$~dex at $\langle z \rangle = 8.7$ (Figure~\ref{fig:ml_fiducial_before_after}). The narrowing is driven by the line fluxes, not by freeing the ionisation parameter, which alone does not reduce the spread. The line fluxes lower the Continuity-smooth relation, since the same photometry can no longer be reproduced with weaker lines and a larger old population, and raise the Constant$+$Burst relation (Table~\ref{tab:masses_sfh}). Their main effect is on the spread, with the fiducial relation shifting by at most $0.06$~dex at $M_\mathrm{UV} = -20$. The residual spread of $\sim 0.3$~dex is larger than the normalisation error of any single SFH and should be considered in any comparison of stellar masses across studies. In mock stacks of known mass, the median masses recovered under the two continuity priors differ by $0.27$~dex for bursty input histories (Appendix~\ref{app:tests_mocks}). Combined with our rest-frame optical photometry, the measured line fluxes reduce the prior dependence, but they do not remove it and do not close the offset to the published JWST relations of Section~\ref{sec:mass_luv}.

How well the spread due to the SFHs can be reduced depends on where the lines fall.
In our $\langle z \rangle = 9.8$ bin, where they are not measured, we use a predicted
line constraint with the photometry (Section~\ref{sec:stackproc}). It reduces the spread from $0.36$~dex to $0.28$~dex, mainly by raising the Constant$+$Burst relation. MIRI spectroscopy could replace this prediction with a measurement
(Appendix~\ref{app:miri_spec_z10}). In the $\langle z \rangle = 13.9$ bin, which has no sub-bins, we apply no line constraint, and the four masses of its stack, shifted to $M_\mathrm{UV} = -20$ (Section~\ref{sec:norm_evol}), have a spread of $0.48$~dex.

\subsubsection{The MIRI depth required to replace the line fluxes}
\label{sec:depth_required}

The uncertainty on the stellar mass limits the comparison of our specific rates with the models (Section~\ref{sec:ffb_mass}), and this uncertainty should be larger without rest-optical coverage. In CEERS2-588, two deep MIRI continuum detections tighten a $1.4$~dex rest-UV only range of stellar mass to $\pm 0.1$~dex (Section~\ref{sec:intro}; \citealt{Harikane2026}). Since not every galaxy has a usable line fraction from archival spectroscopy (Section~\ref{sec:lines}), we test whether, and at what depth, deeper MIRI imaging can replace the measured line fluxes as a constraint on the stellar mass. We also determine the depth at which this imaging measures the line fraction as precisely as NIRSpec. Both tests use the continuum bin at $z = 8.40$--$9.03$, where all three MIRI bands are free of strong lines (Section~\ref{sec:zbins}).

\begin{figure}
  \centering
  \includegraphics[width=0.765\columnwidth]{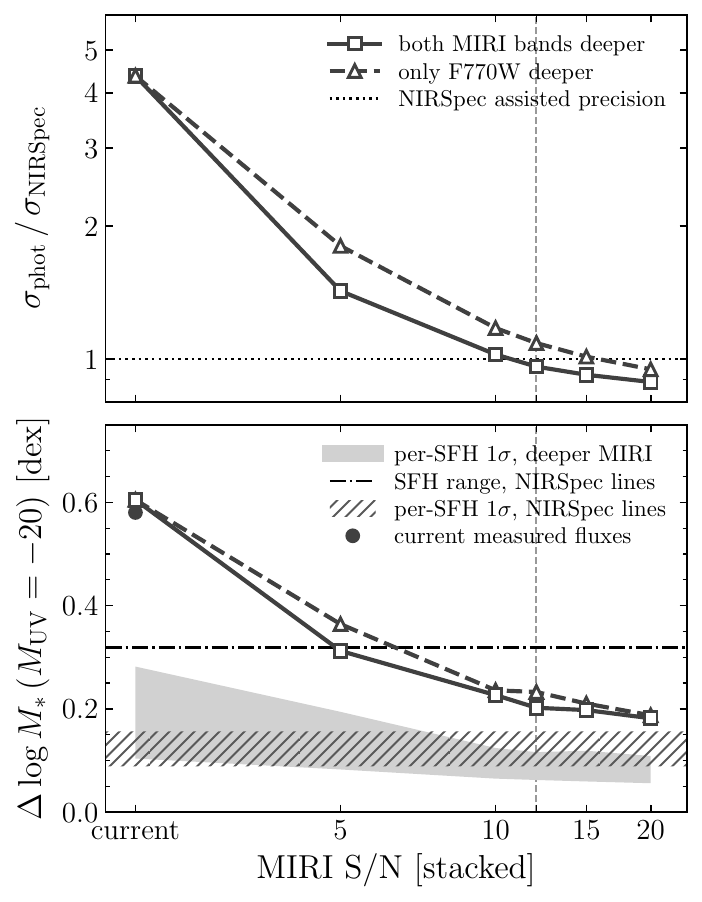}
  \caption{MIRI depth required to replace the NIRSpec line fluxes in the
  $z = 8.40$--$9.03$ continuum bin. Solid lines with open squares show deeper
  F560W and F770W together, and dashed lines with open triangles show deeper
  F770W alone. The top panel shows the median ratio of the photometric to the
  NIRSpec error on the F444W line fraction across the five stacks (the whole bin and its four sub-bins), with the dotted line marking equal precision. The bottom panel shows the SFH range ($\max - \min$, the spread of Section~\ref{sec:sfh_systematic}) in $\log M_*$ at $M_\mathrm{UV} = -20$ for the common continuum
  test (Section~\ref{sec:depth_required}), with the grey shaded band spanning
  the smallest to largest single SFH $1\sigma$ normalisation uncertainty. The
  black dash-dotted line and hatched band show the SFH range and single SFH $1\sigma$
  span with the measured H$\beta$ and [\ion{O}{3}] fluxes, and the filled dark grey
  circle marks the fits to the current MIRI fluxes. In both panels, the thin vertical line marks an $\mathrm{S/N}$ of $12$ and the tick labelled current marks the actual stack errors.}
  \label{fig:snr_requirement}
\end{figure}

Since a deeper exposure would not only reduce the errors but also bring the fluxes closer to their true values, we replace the F560W and F770W fluxes of each stack by one common predicted continuum. We take the median of the continua predicted by the four line constrained fits, as a proxy for the intrinsic continuum, and we scale the flux errors to a stacked $\mathrm{S/N}$ of $5$ to $20$. In a second sequence, we lower only the F770W error over that $\mathrm{S/N}$ range, leaving F560W at its present error. The four histories are fitted to this common continuum without the line fluxes and with no added noise, and the results thus represent the average outcome of an exposure of that depth (Figure~\ref{fig:snr_requirement}). A single exposure would depart from that average by about the uncertainties reported by the fits.

At $M_\mathrm{UV} = -20$, the four histories fitted to the common predicted continuum at the present errors span $0.61$~dex in normalisation, consistent with the fits to the measured photometry (filled circle in Figure~\ref{fig:snr_requirement}). Increasing the depth of both MIRI bands reduces this spread to $0.31$~dex by an $\mathrm{S/N}$ of $5$, similar to the spread with the measured line fluxes (dash-dotted line in Figure~\ref{fig:snr_requirement}). At higher $\mathrm{S/N}$ the spread decreases more gradually, to $0.18$~dex at $20$, although this further reduction is smaller than the largest normalisation error of the line constrained fits. Deeper imaging in F770W, with F560W at its present depth, achieves nearly the same reduction from an $\mathrm{S/N}$ of $10$ onward. At every depth, the spread across the four histories is larger than the normalisation error of any single SFH.

With deeper imaging in both bands, each history also recovers its own line constrained normalisation from an $\mathrm{S/N}$ of $5$, within $0.16$~dex and the combined $1\sigma$ uncertainty of the two fits. Over the $20$ individual stack fits (five stacks under four histories), the median absolute offset of the stellar mass from its line constrained value is $0.08$--$0.10$~dex across $\mathrm{S/N} = 5$--$20$, compared with $0.19$~dex for the current MIRI fluxes.

The MIRI bands can also estimate the line fraction without spectra, from the excess of F444W above the continuum measured in F560W and F770W (hereafter the colour fraction). At the present depth, the colour fraction is $4$ to $12$ times less precise than the NIRSpec estimate in the sub-bins. At a stacked $\mathrm{S/N}$ of $12$, the median error on the colour fraction is similar to the NIRSpec error, with deeper imaging in both bands or in F770W alone. The colour fraction is, however, not as accurate unless the continuum shape is modelled, as in the SED fit. With deeper photometry in both bands, the colour fraction is $50$\% over the whole bin if the continuum is assumed flat, compared with the measured $37$\%, since the continuum at $4.4\,\mu$m is higher than the $5.6$--$7.7\,\mu$m mean.

To estimate the exposure required for these depths, we evaluate the present F770W $\mathrm{S/N}$ as the predicted continuum divided by its fitting error without the $5$\% floor (the `fits' rows of Tables~\ref{tab:phot_z} and~\ref{tab:phot_muv}), which is $3.1$ over the whole bin. If the $\mathrm{S/N}$ grows as the square root of the exposure time, reaching $\mathrm{S/N} = 5$ and $12$ in F770W requires $2.7$ and $15.4$ times the present exposure over the whole bin, respectively, and a further factor of $2.6$ to $12.2$ in the sub-bins. These factors are lower limits, since part of the bootstrap fitting error is due to differences among the member galaxies and does not shrink (as $t^{-1/2}$) with deeper imaging.

Where spectra are unavailable, deeper MIRI imaging can therefore in principle substitute for the line constraint on the mass normalisation of an adopted history from a stacked $\mathrm{S/N}$ of $5$, whereas matching the NIRSpec precision on the line fraction requires an $\mathrm{S/N}$ of about $12$. As with the measured line fluxes, however, the dependence on the adopted history is reduced and not removed. The measured lines also constrain the recent star-formation rate and the ionisation state, which the continuum alone does not. Beyond $z \sim 10$, where the lines leave the NIRSpec range, that constraint requires MIRI spectroscopy (Appendix~\ref{app:miri_spec_z10}).

\subsection{Selection effects}
\label{sec:young}

The properties we measure are those of the UV selected population at these redshifts, because our sample is selected on spectroscopic redshift and detection in the rest-frame UV (Section~\ref{sec:sources}), not on emission-line strength. The selection is not complete, since it may miss quiescent sources, but it is representative of the UV-bright, weakly attenuated population
that includes the ``blue monsters'' at $z > 10$ \citep{2023MNRAS.520.2445Z},
whose unexpected abundance challenges standard models of galaxy assembly at
early epochs. Spectroscopic confirmation nevertheless introduces its own selection,
since a secure redshift requires detectable emission lines or a sharp continuum
break \citep{2026arXiv261012322D}, potentially biasing the sample toward line
visible systems. If star formation is bursty, the same requirement favours
galaxies in the bright phase of their duty cycle, underrepresenting the temporarily
quiescent lulls. Zoom-in simulations at $z = 8.5$ predict that bias at stellar
masses of $10^4$--$10^8\,M_\odot$ (a range reaching the low mass end of our
sample), where quiescent galaxies remain below unlensed NIRCam depths while
only star-forming galaxies at the upper end of that mass range remain detectable
\citep{2026arXiv260937188A}. This selection bias is only partial, however, because our spectroscopically confirmed sources overlap the bulk of the wider JWST population in $M_\mathrm{UV}$ at the same redshifts, including the sources in our six fields with photometric redshifts only, and are not confined to its bright end (Figure~\ref{fig:muv_z_joint}). The sample also includes a galaxy in such a lull, CEERS2-588 ($z = 11.04$, Table~\ref{tab:z10sample}), confirmed through its Lyman break and [\ion{O}{2}] emission. It is UV luminous yet shows no H$\alpha$ or [\ion{O}{3}] in deep MIRI medium-resolution spectroscopy, and has a prominent Balmer break. Its ratio of
H$\alpha$ to UV SFRs, $< 0.54$ ($3\sigma$), suggests recent quenching, which the SED
fit places within the last $\sim 10$~Myr \citep{Harikane2026}.

Our population level quantities therefore describe the UV selected, spectroscopically
confirmable population. The elevated sSFRs of Section~\ref{sec:ssfr} may be partly due to this selection, and we cannot separate its contribution from a population
wide burstiness. The same selection could also bias the $M_*$--$L_\mathrm{UV}$ relation
toward the low mass, high sSFR phase at fixed luminosity, a shift in the same
direction as the Continuity-bursty prior, which lies at the low end of the mass range
across the four histories in the line constrained fits of Table~\ref{tab:masses_sfh}
(Section~\ref{sec:sfhdep}). The spread across the four histories estimates how much the prior can contribute to the offset of our masses below the published JWST relations that reach $M_\mathrm{UV} = -20$ (Section~\ref{sec:litcomp}), whereas the contribution of the selection cannot be quantified with the present data.

\section{Conclusions}
\label{sec:conclusions}

We construct full-depth JWST/MIRI mosaics at $5.6$, $7.7$, and $10\,\mu$m across
six legacy fields and combine them with archival NIRCam imaging to characterise
the rest-frame optical properties of $185$ spectroscopically confirmed galaxies at $z \sim 7.5$--$14.5$. We median
stack the photometry in bins of redshift and UV luminosity and model the stacks
under four star-formation histories (SFHs), including archival NIRSpec H$\beta$
and [\ion{O}{3}] fluxes where measured ($z \lesssim 9$) and predicted where unavailable
($\langle z \rangle = 9.8$). Our main conclusions are the following:

\setlength{\leftmargini}{1.6em}
\begin{enumerate}
\setlength{\itemsep}{0pt}
  \item Under the fiducial Continuity-bursty prior, the normalisation of the stellar mass--UV luminosity relation is consistent with no evolution over $z \sim 7.5$--$11.4$, as it is under the other three SFHs, and the uncertain $\langle z \rangle = 13.9$ bin is within $1\sigma$ of the mean of the three lower redshift bins. At $z \lesssim 9$ the slope of the relation is consistent with a mass that increases in proportion to the UV luminosity, with no detectable change in the mass to light ratio. Our masses at $M_\mathrm{UV} = -20$ are $0.18$ to $1.04$~dex lower than those of the published JWST relations that reach this luminosity. The lack of evolution suggests that recently formed stars contribute most of the UV light and of the measured mass, since a steady build-up of older stars would increase the normalisation toward lower redshift.
  \item The UV-based specific star-formation rate of these galaxies is high, with $\log_{10}(\mathrm{sSFR}/\mathrm{Gyr}^{-1}) \sim 1.5$, and shows no significant change from $\langle z \rangle = 7.9$ to $13.9$ under any of the four SFHs. At $z \lesssim 10$, it is higher than the specific halo mass accretion rate, suggesting that gas accretion at a constant efficiency is not sufficient to explain the observed star formation. The stellar populations are young, with fiducial mass-weighted ages of $18$--$36$~Myr at $z \lesssim 10$, similar to the mass doubling time implied by the specific rate, and rest-frame $1500$~\AA\ luminosity-weighted ages of $6$--$10$~Myr. At $\langle z \rangle = 7.9$, the fitted histories also indicate an increase in the star-formation rate within the last $100$~Myr under all four SFHs. The high specific rates, the young ages and this recent increase are consistent with bursty star formation.
  \item Our specific rates are closest to those of the attenuation-free model, which matches three of the four bins within $1\sigma$. The accretion-driven models considered here, including the feedback-free composite, underpredict the specific rates at $z \lesssim 10$. At $\langle z \rangle = 9.8$, matching this composite to our star-formation rate requires an efficiency of about $0.1$, well below that of a feedback-free starburst, and results in a stellar mass about $0.7$~dex above ours. This discrepancy could be due to outshining of an older population, in which case our stellar masses are underestimated, or to star formation burstier than these models assume. The current data cannot distinguish the two scenarios, since neither the photometry nor the line fluxes exclude an older component.
  \item The assumed SFH is among the largest systematics on the stellar mass, and consequently on the specific rate. At $M_\mathrm{UV} = -20$ and $z \lesssim 9$, the masses inferred under the four histories span $0.38$ to $0.55$~dex, reduced to $\sim 0.3$~dex with the line fluxes included. This residual range is larger than the statistical uncertainties and should be taken into account when comparing stellar masses or mass functions between studies. In mock recovery tests, each continuity prior biases the stellar mass toward the histories it assumes, and older stellar mass can be missed even when the line fluxes are included.
  \item For a given SFH, MIRI imaging in F560W and F770W with a stacked $\mathrm{S/N}$ of $5$ can replace the measured lines as a constraint on the mass normalisation, but not on the recent star-formation rate or the ionisation state. This is relevant for galaxies without spectroscopic line measurements, although the dependence on the assumed SFH remains even at higher $\mathrm{S/N}$.
\end{enumerate}

Overall, our observations point toward early galaxies dominated by young, bursty star formation, in which the stellar mass at fixed UV luminosity is already established by $z \sim 10$, and by $z \sim 14$ within the larger uncertainties. The UV-bright galaxies responsible for the excess at $z > 10$ would then not be anomalously massive for their luminosity, and short timescale bursts may account for only part of that excess. Since MIRI provides the only practical access to the continuum redward of the Balmer break above $z \sim 12$, deeper MIRI imaging and rest-frame optical spectroscopy will be required to convert the upper limits of the highest redshift bin into detections and to distinguish outshining from stronger burstiness.

\section{Data Availability}
\label{sec:dataavail}
The JWST NIRCam and MIRI imaging analysed in this work is publicly available from the
Mikulski Archive for Space Telescopes (MAST)\footnote{\url{https://mast.stsci.edu}},
with the F444W and MIRI programme numbers listed in the Acknowledgements. The spectroscopic source list used here is drawn from the publicly available compilations on the DAWN JWST Archive\footref{fn:dja} (DJA) and from \citet{2026ApJ..1001...38T}. Several of the NIRCam mosaics we use are likewise available on the DJA.
The data products we processed ourselves can be shared on reasonable request to
the corresponding author.

\begin{figure*}
  \centering
  \includegraphics[width=0.9\textwidth]{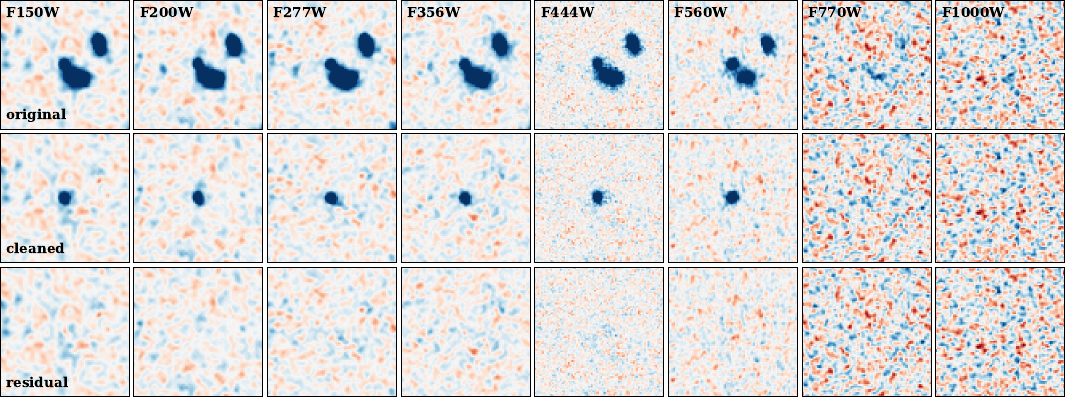}
  \caption{Neighbour subtraction for GDS8 at $z = 9.70$, shown in eight bands from
  F150W to F1000W. The top row shows the original stamp. The middle row shows the
  stamp after subtracting the background and neighbour models. The bottom row shows
  the residual. The cutouts are $3.24\arcsec$ across and centred on the source.}
  \label{fig:deblend_gds8}
\end{figure*}

\vspace{-0.5\baselineskip}
\begin{acknowledgments}
This work is based on observations made with the NASA/ESA/CSA James Webb Space
Telescope, obtained from the Mikulski Archive for Space Telescopes at the Space Telescope Science Institute, which is operated by the
Association of Universities for Research in Astronomy, Inc., under NASA contract NAS
5-03127. The F444W and MIRI mosaics are based on observations associated with programmes GTO 1176 (PEARLS; R. Windhorst), 1180 and 1181 (JADES; D. Eisenstein), 1207 (G. Rieke), 1210 and 1286 (N. Luetzgendorf), 1264 and 4530 (L. Colina Robledo), 1283 and 4533 (G. \"{O}stlin), 1287 (K. Isaak), and 4540 (D. Eisenstein); ERS 1324 (GLASS; T. Treu) and 1345 (CEERS; S. Finkelstein); GO 1727 (COSMOS-Web; J. Kartaltepe, C. Casey), 1810 (S. Belli), 1837 (PRIMER; J. Dunlop), 1840 (J. Alvarez-Marquez), 1895 (FRESCO; P. Oesch), 2079 (NGDEEP; S. Finkelstein, C. Papovich, N. Pirzkal), 2198 (L. Barrufet), 2279 and 7404 (R. Naidu), 2514 (PANORAMIC; C. Williams, P. Oesch), 2516 (J. Hodge), 2561 (UNCOVER; I. Labb\'e, R. Bezanson), 2926 (L. Colina Robledo), 3073 (M. Castellano), 3224 (J. McKinney), 3703 (J. Zavala), 3794 (MEGA; A. Kirkpatrick), 3954 (F. Lelli), 3990 (T. Morishita), 4192 (S. Alberts), 4287 (C. Mason), 4586 (Y. Harikane), 4762 (S. Fujimoto), 5324 (J. Pierel), 5398 (POPPIES; J. Kartaltepe, M. Rafelski), 5407 (MEOW; G. C. K. Leung), 5893 (K. Kakiichi), 5997 (OASIS; T. Looser), 6123 (E. Gallo), 6368 (M. Dickinson), 6434 (SAPPHIRES; E. Egami), 6480 (S. Schouws), 6511 (G. \"{O}stlin), 6761 (J. Greene), 8060 (E. Egami), 8358 (G. Barro), and 8544 (J. Helton); DDT 2750 (P. Arrabal Haro), 2756 (W. Chen), 6541 (E. Egami), 6585 (D. Coulter), and 9372 (E. Padilla Gonzalez); and CAL 4498 (K. D. Gordon). We thank the teams who designed these programmes and made the data public.
Some of the data products presented herein were retrieved from the DAWN JWST Archive (DJA), an initiative of the Cosmic
Dawn Center, which is funded by the Danish National Research Foundation under grant DNRF140.
This research has made use of the NASA/IPAC Extragalactic Database (NED), which is funded by the National Aeronautics and Space Administration and operated by the California Institute of Technology, and of the SIMBAD database \citep{2000A&AS..143....9W}, operated at CDS, Strasbourg, France.

MSH and MST acknowledge support from the European Research Council Consolidator Grant 101088789 (SFEER). MST also acknowledges support from the CIDEGENT/2021/059 grant by Generalitat Valenciana and from project PID2023-149420NB-I00 funded by MICIU/AEI/10.13039/501100011033 and by ERDF/EU.

Generative AI tools (Claude Opus 5.6) were used to proofread and edit parts of the manuscript text for language.
The authors take full responsibility for the final manuscript.
\end{acknowledgments}

\vspace{-0.5\baselineskip}
\facilities{JWST (NIRCam, NIRSpec and MIRI)}

\software{astropy \citep{2013A&A...558A..33A,2018AJ....156..123A,2022ApJ...935..167A},
          \textsc{bagpipes} \citep{2018MNRAS.480.4379C},
          \textsc{cloudy} \citep{2017RMxAA..53..385F,Gunasekera2025},
          \textsc{dense\_basis} \citep{2019ApJ...879..116I},
          \textsc{grizli} \citep{Grizli},
          \textsc{hmf} \citep{2013A&C.....3...23M},
          \textsc{matplotlib} \citep{2007CSE.....9...90H},
          \textsc{mophongo} \citep{2006ApJ...649L..67L,2010ApJ...708L..26L,2010ApJ...716L.103L,2013ApJ...777L..19L,2015ApJS..221...23L}, \textsc{multinest} \citep{2009MNRAS.398.1601F},
          \textsc{numpy} \citep{2020Natur.585..357H},
          \textsc{photutils} \citep{photutils},
          \textsc{pymultinest} \citep{2014A&A...564A.125B},
          \textsc{pypher} \citep{2016A&A...596A..63B},
          \textsc{scipy} \citep{2020NatMe..17..261V},
          \textsc{sep} \citep{2016JOSS....1...58B}, \textsc{sextractor} \citep{1996A&AS..117..393B}, \textsc{webbpsf} \citep{2014SPIE.9143E..3XP}
}

\renewcommand{\topfraction}{0.92}
\renewcommand{\floatpagefraction}{0.95}
\setcounter{topnumber}{1}

\newpage
\appendix

\section{The redshift audit}
\label{app:zaudit}

For the audit of Section~\ref{sec:sources} we compare our redshifts with the JADES DR4 release \citep{2026MNRAS.tmp..935C,2026MNRAS.tmp..886S}, the JWST-PRIMAL archival survey \citep{2025A&A...693A..60H}, the compilations of
\citet{Heintz2026} and \citet{2026ApJ..1001...38T}, and the discovery and follow-up papers of the individual sources
\citep{Witstok2025,Schouws2025,Wu2025,Helton2025,Carniani2024,Naidu2025,Harikane2026}. Six of the 19 updates are based on newly added emission-line detections (the ALMA
[\ion{O}{3}]\,$88\,\mu$m detections of GS-z11-0 and GS-z14-0, \ion{C}{3}] in MoM-z14
and in JADES-GS-z13-0, Ly$\alpha$ in GS-z13-1-LA [\citealt{Witstok2025Nature}], and two
emission lines in the JADES spectrum of a galaxy at $z = 8.27$).
Six further updates adopt spectroscopic or deep prism measurements, including revising CEERS2-588 \citep{ArrabalHaro2023,Harikane2024,Harikane2026} to
$z = 11.04$ and GS-z14-1 to $z = 13.86$, while the remaining seven use revised break or lower grade prism fits.

\section{Neighbour subtraction}
\label{app:deblend}

Every galaxy of the sample is measured on neighbour subtracted stamps, in the
NIRCam and MIRI bands alike. Figure~\ref{fig:deblend_gds8} illustrates this
step for GDS8, where a blank residual confirms that the models account for both the
neighbours and the galaxy.

GDS8 has a companion located $0.47\arcsec$ away whose template flux is $4.3$
times that of GDS8. In F560W, where GDS8 is detected at $\mathrm{S/N} = 12.5$,
the neighbour models contribute flux equal to $14$\% of that of the GDS8 model within $0.3\arcsec$ of GDS8, and the subtraction
removes this contamination.

\begin{table*}
\caption{The MIRI detected $z \geq 10$ sources. Redshifts are the values adopted
in our analysis (Section~\ref{sec:sources}). $M_\mathrm{UV}$ is our per source
measurement (Section~\ref{sec:indphot}). }
\label{tab:z10sample}
\centering
\begin{tabular*}{\textwidth}{@{\extracolsep{\fill}}llrrlll@{}}
\hline\hline
ID & Common name & R.A. & Decl. & $z_\mathrm{spec}$ & $M_\mathrm{UV}$ & Reference \\
 & & (deg) & (deg) & & (mag) & \\
\hline
ABELL2744\_12 & UNCOVER-26185 / UHZ1 & 3.567071 & $-30.377861$ & $10.06$ & $-19.56$ & DJA; C23, G23, Bo24, AM26 \\
GDS6 & JADES-GS-20176151 & 53.070763 & $-27.865438$ & $10.41$ & $-19.48$ & CL26; DJA \\
GDN4 & GN-z11 & 189.106054 & $+62.242049$ & $10.60$ & $-21.82$ & DJA; O16, B23, M24 \\
CEERS26 & CEERS2-588 & 214.906633 & $+52.945504$ & $11.04$ & $-20.54$ & AH23; H26 \\
GDS4 & GS-z11-0 & 53.164768 & $-27.774626$ & $11.12$ & $-19.55$ & W26; R23, CL23 \\
GDS1 & GS-z14-1 & 53.074270 & $-27.885919$ & $13.86$ & $-19.35$ & W25; C24 \\
GDS201 & GS-z14-0 & 53.082941 & $-27.855628$ & $14.18$ & $-20.82$ & S25; C24, H25, T26 \\
\hline
\end{tabular*}

\vspace{0.5ex}
\begin{minipage}{\textwidth}
\footnotesize
\textbf{Notes.}
References:
O16 $=$ \citet{Oesch2016};
R23 $=$ \citet{Robertson2023};
CL23 $=$ \citet{CurtisLake2023};
C23 $=$ \citet{Castellano2023};
G23 $=$ \citet{Goulding2023};
B23 $=$ \citet{Bunker2023};
Bo24 $=$ \citet{Bogdan2024};
M24 $=$ \citet{Maiolino2024};
C24 $=$ \citet{Carniani2024};
S25 $=$ \citet{Schouws2025};
H25 $=$ \citet{Helton2025};
W25 $=$ \citet{Wu2025};
CL26 $=$ \citet{2026MNRAS.tmp..935C};
AM26 $=$ \citet{AlvarezMarquez2026};
T26 $=$ \citet{2026ApJ..1001...38T};
AH23 $=$ \citet{ArrabalHaro2023};
H26 $=$ \citet{Harikane2026};
W26 $=$ \citet{Witstok2025}.
\end{minipage}
\end{table*}

\begin{table*}[t]
\centering
\caption{Inferred parameters from the Continuity-bursty fits to the
photometry alone ($\log U = -1.5$; Table~\ref{tab:sedconfig}) for the seven
$z \geq 10$ MIRI detected sources of Table~\ref{tab:z10sample}, ordered
by redshift and drawn in Figures~\ref{fig:sed_individuals_z10_miri_p1}
and~\ref{fig:sed_individuals_z10_miri_p2}. The second mass column lists the Continuity-smooth surviving masses. The SFR is averaged over the last $100$~Myr, and the age is mass-weighted.
Entries are posterior medians with their $16$--$84$ percentile ranges.}
\label{tab:z10params}
\begin{tabular*}{\textwidth}{@{\extracolsep{\fill}}l c c c c c c c@{}}
\hline\hline
Source & $z$ & $\log M_*$ & $\log M_*$ (smooth) & $Z$ & $A_V$ & SFR & Age \\
 & & ($\mathrm{M_\odot}$) & ($\mathrm{M_\odot}$) & ($Z_\odot$) & (mag) & ($\mathrm{M_\odot\,yr^{-1}}$) & (Myr) \\
\hline
UHZ1 & $10.06$ & $8.37^{+0.22}_{-0.36}$ & $8.50^{+0.14}_{-0.18}$ & $0.05^{+0.25}_{-0.03}$ & $0.15^{+0.15}_{-0.09}$ & $2.6^{+1.7}_{-1.5}$ & $34^{+39}_{-14}$ \\
JADES-GS-20176151 & $10.41$ & $7.74^{+0.45}_{-0.20}$ & $8.18^{+0.20}_{-0.23}$ & $0.03^{+0.04}_{-0.01}$ & $0.10^{+0.11}_{-0.06}$ & $0.6^{+1.1}_{-0.2}$ & $21^{+37}_{-15}$ \\
GN-z11 & $10.60$ & $8.73^{+0.42}_{-0.19}$ & $9.34^{+0.16}_{-0.22}$ & $0.11^{+0.14}_{-0.05}$ & $0.09^{+0.07}_{-0.05}$ & $5.5^{+7.7}_{-1.9}$ & $25^{+49}_{-18}$ \\
CEERS2-588 & $11.04$ & $8.99^{+0.36}_{-0.51}$ & $9.24^{+0.17}_{-0.22}$ & $0.18^{+0.40}_{-0.15}$ & $0.47^{+0.19}_{-0.16}$ & $9.1^{+13.3}_{-6.0}$ & $38^{+54}_{-26}$ \\
GS-z11-0 & $11.12$ & $8.63^{+0.25}_{-0.54}$ & $8.66^{+0.17}_{-0.21}$ & $0.03^{+0.25}_{-0.02}$ & $0.43^{+0.22}_{-0.18}$ & $4.5^{+3.8}_{-3.3}$ & $32^{+39}_{-13}$ \\
GS-z14-1 & $13.86$ & $8.28^{+0.51}_{-0.52}$ & $8.60^{+0.26}_{-0.31}$ & $0.05^{+0.29}_{-0.04}$ & $0.23^{+0.22}_{-0.15}$ & $1.6^{+3.6}_{-1.0}$ & $51^{+61}_{-38}$ \\
GS-z14-0 & $14.18$ & $8.78^{+0.55}_{-0.44}$ & $9.23^{+0.20}_{-0.25}$ & $0.09^{+0.33}_{-0.06}$ & $0.28^{+0.13}_{-0.12}$ & $5.5^{+14.0}_{-3.3}$ & $39^{+52}_{-30}$ \\
\hline
\end{tabular*}
\end{table*}

\section{The MIRI detected \texorpdfstring{\lowercase{$z \geq 10$}}{z>=10} sources}
\label{app:z10seds}

\begin{figure*}[t]
  \centering
  \includegraphics[width=0.9\textwidth]{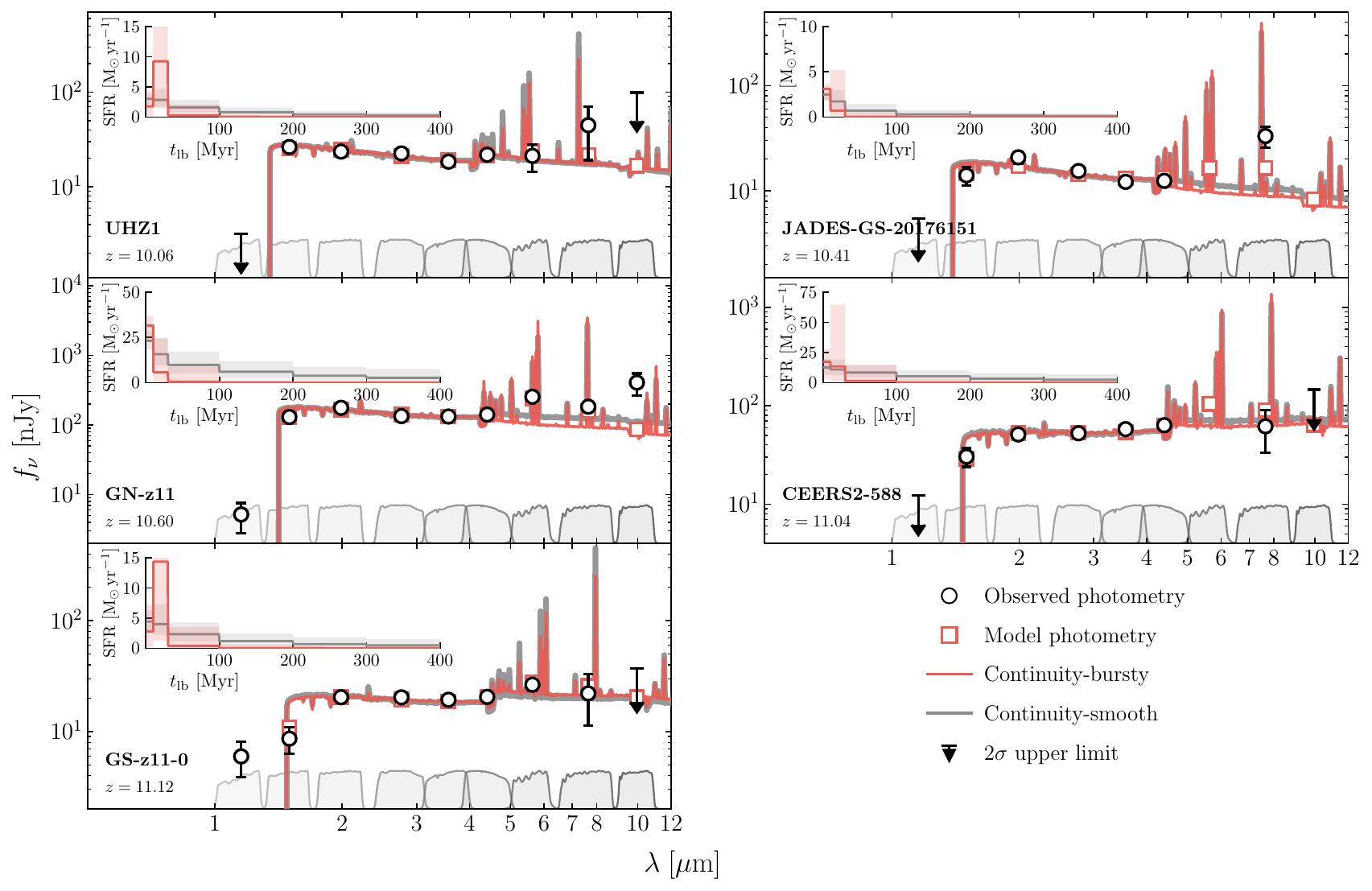}
  \caption{Individual fitted spectral energy distributions of the five MIRI
  detected sources at $z \geq 10$ in the $z = 9.14$--$11.38$ bin, sorted by redshift.
  Black open circles show the observed photometry, with $2\sigma$ upper limits
  for non-detections, and red open squares the model photometry. The red curve is the
  Continuity-bursty model spectrum and the grey curve the Continuity-smooth fit. The
  inset in each panel shows the corresponding star-formation histories.}
  \label{fig:sed_individuals_z10_miri_p1}
\end{figure*}

\subsection{SED fits}
\label{app:z10_sedfits}

\begin{figure}
  \centering
  \includegraphics[width=\columnwidth]{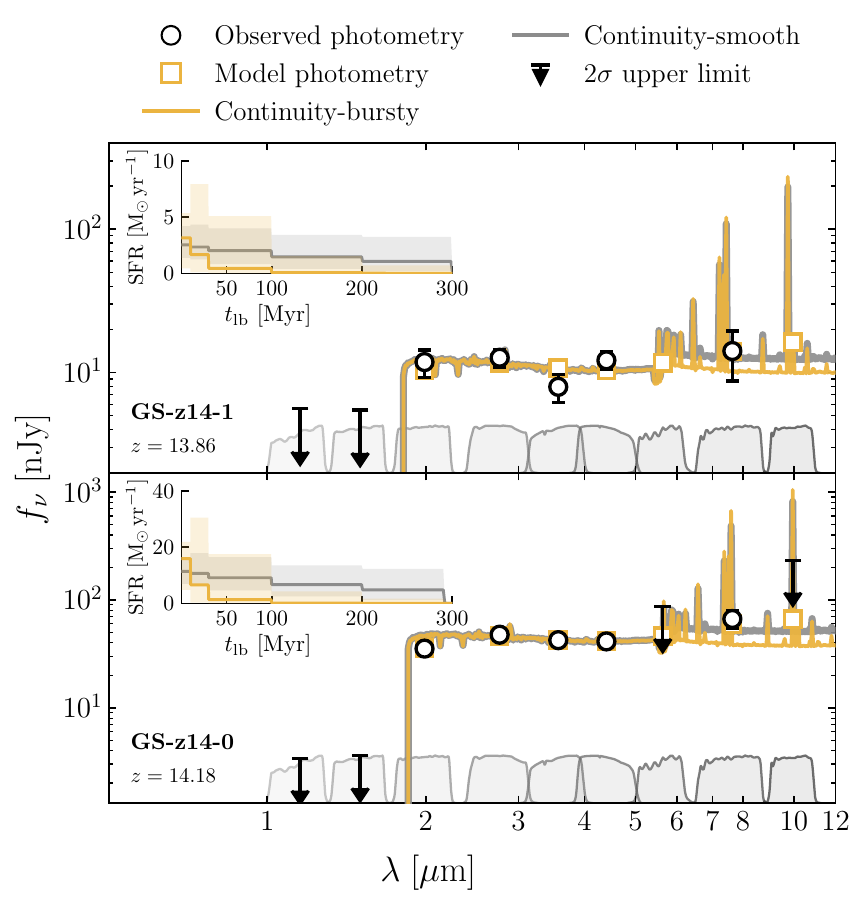}
  \caption{As Figure~\ref{fig:sed_individuals_z10_miri_p1}, for the two MIRI detected sources at
  $z = 12.55$--$15.55$, with the Continuity-bursty model spectrum and model photometry drawn in yellow.}
  \label{fig:sed_individuals_z10_miri_p2}
\end{figure}

Only 7 of the 19 sources at $z \geq 10$ with MIRI coverage are individually detected at $\geq 2\sigma$ in at least one MIRI band, partly because at $\langle z \rangle = 9.8$ the [\ion{O}{3}]$+$H$\beta$ blend falls in F560W, the MIRI band with the smallest coverage. Table~\ref{tab:z10sample} lists these seven sources, Table~\ref{tab:z10params} lists their inferred parameters, and Figures~\ref{fig:sed_individuals_z10_miri_p1}
and~\ref{fig:sed_individuals_z10_miri_p2} show the individual fitted spectral energy distributions. This MIRI detected subset contains several well
known objects, including GN-z11, two of the most distant spectroscopically
confirmed galaxies (GS-z14-0 and GS-z14-1), UNCOVER-26185 (UHZ1), and CEERS2-588
\citep{ArrabalHaro2023,Harikane2026}, which enters the sample through the redshift
audit of Section~\ref{sec:sources}.

Fitting each source with both the Continuity-bursty and Continuity-smooth priors,
we find the same sensitivity that affects the stacks. The Continuity-smooth prior
infers a higher stellar mass for all seven sources, by $0.03$ to $0.61$~dex (median $0.32$~dex). The offset is largest for GN-z11, whose Continuity-bursty solution has a mass-weighted age of $25$~Myr, and smallest for GS-z11-0. The mass offset is due to the SFH degeneracy, since both fits reproduce the observed photometry equally well, with a mean absolute difference between their model SEDs of $0.01$--$0.05$~dex across the nine bands. The additional mass is in an older population that contributes little light, and the broadband data at their present depth cannot exclude this population (Appendix~\ref{app:degen_subbins}).

Independent constraints on three of these sources are consistent with our
values. For GS-z11-0, the F560W excess is attributed to H$\beta$+[\ion{O}{3}]
\citep{2026arXiv260217329J}, and a joint fit to NIRCam, MIRI, NIRSpec and ALMA
data returns $M_* = (2.7 \pm 0.4) \times 10^8\,M_\odot$ \citep{Witstok2025},
compared with our $\log M_*/M_\odot = 8.63^{+0.25}_{-0.54}$. That fit is only partly independent of ours, because it uses the same bursty continuity prior family ($\sigma = 1$, with its mean shifted to a rising history) and includes MIRI imaging that also enters our mosaics. For UHZ1, ALMA detects neither [\ion{O}{3}]\,$88\,\mu$m
($L < 6 \times 10^7\,L_\odot$) nor dust continuum \citep{2026OJAp....965333A},
consistent with our $A_V = 0.15^{+0.15}_{-0.09}$. For GS-z14-0, the preferred \textsc{bagpipes} fits to its NIRCam and MIRI photometry yield $\log M_*/M_\odot = 8.7$ ($8.3$--$9.2$ at $1\sigma$; \citealt{Helton2025}), consistent with our $8.78^{+0.55}_{-0.44}$. A joint prism
and NIRCam fit without MIRI returns $\log M_*/M_\odot = 9.38^{+0.11}_{-0.15}$ under a
smooth continuity prior \citep{2026arXiv261015901G}, which is slightly higher than our Continuity-bursty range and consistent with our Continuity-smooth fit ($9.23^{+0.20}_{-0.25}$), as a consequence of that prior choice.

\subsection{Validation against published photometry}
\label{app:validation}

We use these seven sources to validate our photometry, because they are among the highest redshift sources in our sample, several have close companions, and at $z \gtrsim 10$ their rest-frame ultraviolet shifts into redder NIRCam bands (F200W and F277W).

Independent published measurements exist for all seven sources, and five of them can be compared band by band against an independent catalogue.
The four GOODS-S sources (JADES-GS-20176151, GS-z11-0, GS-z14-1, and GS-z14-0)
are compared with the JADES DR2 deep NIRCam catalogue (\citealt{2025ApJS..281...50E};
see also \citealt{Rieke2023,Hainline2024}), and GN-z11 with the $r = 0.35\arcsec$
photometry from \citet{Tacchella2023a}. Each of the four JADES matches agrees
in position to within $0.03\arcsec$, and over the bands redward of the Lyman
break our photometry agrees with the JADES photometry to a median absolute offset of $0.09$~mag, taking the median band offset of each source. Our fluxes are fainter in two of the four sources, and the median offset over all four is $-0.003$~mag. The largest offset, $\sim 0.3$~mag, is found for the faintest source, GS-z14-1, and no band differs by more than $2.0\sigma$. For GS-z14-0 the F770W flux is consistent within $1\sigma$ with
the forward modelling measurement of \citet{Helton2025}, $66.5 \pm 12.1$ compared with $74.4 \pm 5.6$~nJy.

Where published $M_\mathrm{UV}$ estimates exist, we include them in the comparison.
For the two $z \sim 14$ galaxies our values agree with \citet{Carniani2024} within $1\sigma$, at $-20.82 \pm 0.06$ compared with their $-20.81 \pm 0.16$ for GS-z14-0 and $-19.35 \pm 0.15$ compared with $-19.0 \pm 0.4$ for GS-z14-1. Their value for GS-z14-0 includes a correction for a magnification of $\mu = 1.17$ by two foreground galaxies, which we do not apply, and without that correction the two values differ by $0.16$~mag.
CEERS2-588 has $M_\mathrm{UV} = -20.4$ \citep{Harikane2024,Harikane2026}. Propagating
the F200W photometry from their catalogue ($43.2 \pm 3.7$~nJy in a $0.3\arcsec$
diameter aperture, the same band our estimator selects at this redshift) returns $-20.36 \pm 0.09$, within $1.3\sigma$ of our $-20.54 \pm 0.11$.

\begin{table*}
\centering
\caption{Stellar masses of the $M_\mathrm{UV}$ sub-bin stacks under every
configuration drawn in Figure~\ref{fig:ml_fiducial_before_after}, i.e. the fits under the four star-formation histories to the photometry alone (phot) and with the measured
H$\beta$ and [\ion{O}{3}] fluxes included (lines). Entries are $\log M_*/M_\odot$
with their $16$--$84$ percentile ranges. Rows are the sub-bin stacks of each redshift
bin, labelled by median $M_\mathrm{UV}$, with edges as in Table~\ref{tab:phot_muv}
for the continuum bin and in Appendix~\ref{app:stamp_subbins} for the
$z = 7.50$--$8.40$ bin. Each block ends with the slope of the $M_*$--$L_\mathrm{UV}$
relation from the Monte Carlo of Section~\ref{sec:mass_luv}.}
\label{tab:masses_sfh}
\begin{tabular*}{\textwidth}{@{\extracolsep{\fill}}l cc cc cc cc@{}}
\hline\hline
 & \multicolumn{2}{c}{Continuity-bursty} & \multicolumn{2}{c}{Continuity-smooth} & \multicolumn{2}{c}{Constant$+$Burst} & \multicolumn{2}{c}{Gaussian Process} \\
$\langle M_\mathrm{UV} \rangle$ & phot & lines & phot & lines & phot & lines & phot & lines \\
\hline
\multicolumn{9}{@{}l}{\underline{$z = 7.50$--$8.40$}} \\[2pt]
$-21.2$ & $8.51^{+0.25}_{-0.14}$ & $8.49^{+0.23}_{-0.14}$ & $9.01^{+0.21}_{-0.24}$ & $8.91^{+0.20}_{-0.21}$ & $8.38^{+0.55}_{-0.10}$ & $8.91^{+0.21}_{-0.21}$ & $8.48^{+0.39}_{-0.13}$ & $8.45^{+0.39}_{-0.13}$ \\
$-20.6$ & $8.58^{+0.36}_{-0.26}$ & $8.74^{+0.18}_{-0.21}$ & $9.05^{+0.20}_{-0.20}$ & $8.97^{+0.15}_{-0.16}$ & $8.97^{+0.26}_{-0.71}$ & $8.90^{+0.18}_{-0.18}$ & $8.66^{+0.41}_{-0.38}$ & $8.88^{+0.18}_{-0.26}$ \\
$-20.1$ & $7.99^{+0.11}_{-0.07}$ & $7.97^{+0.10}_{-0.06}$ & $8.08^{+0.25}_{-0.13}$ & $8.12^{+0.23}_{-0.17}$ & $7.93^{+0.08}_{-0.07}$ & $8.13^{+0.31}_{-0.33}$ & $7.95^{+0.11}_{-0.06}$ & $7.93^{+0.10}_{-0.06}$ \\
$-19.7$ & $8.05^{+0.32}_{-0.21}$ & $8.11^{+0.21}_{-0.25}$ & $8.51^{+0.19}_{-0.20}$ & $8.42^{+0.16}_{-0.17}$ & $8.41^{+0.25}_{-0.63}$ & $8.36^{+0.18}_{-0.19}$ & $8.03^{+0.46}_{-0.24}$ & $8.18^{+0.28}_{-0.39}$ \\
$-19.3$ & $7.73^{+0.22}_{-0.13}$ & $7.70^{+0.23}_{-0.13}$ & $8.17^{+0.21}_{-0.24}$ & $8.07^{+0.18}_{-0.20}$ & $7.63^{+0.13}_{-0.09}$ & $8.01^{+0.24}_{-0.19}$ & $7.69^{+0.33}_{-0.14}$ & $7.70^{+0.35}_{-0.17}$ \\
$-18.5$ & $7.58^{+0.27}_{-0.12}$ & $7.55^{+0.19}_{-0.10}$ & $8.18^{+0.21}_{-0.27}$ & $7.96^{+0.21}_{-0.25}$ & $7.37^{+0.28}_{-0.12}$ & $7.83^{+0.38}_{-0.62}$ & $7.55^{+0.40}_{-0.11}$ & $7.52^{+0.25}_{-0.09}$ \\
slope & $0.96 \pm 0.24$ & $1.03 \pm 0.20$ & $0.89 \pm 0.26$ & $0.99 \pm 0.24$ & $1.17 \pm 0.34$ & $1.12 \pm 0.42$ & $0.98 \pm 0.32$ & $1.07 \pm 0.25$ \\
\multicolumn{9}{@{}l}{\underline{$z = 8.40$--$9.03$}} \\[2pt]
$-20.9$ & $8.63^{+0.52}_{-0.27}$ & $8.70^{+0.23}_{-0.30}$ & $9.19^{+0.18}_{-0.23}$ & $9.01^{+0.16}_{-0.17}$ & $8.33^{+0.94}_{-0.14}$ & $8.99^{+0.20}_{-0.21}$ & $8.68^{+0.53}_{-0.35}$ & $8.83^{+0.25}_{-0.47}$ \\
$-20.0$ & $8.43^{+0.35}_{-0.51}$ & $8.28^{+0.12}_{-0.10}$ & $8.70^{+0.13}_{-0.18}$ & $8.47^{+0.16}_{-0.16}$ & $8.46^{+0.32}_{-0.73}$ & $8.39^{+0.19}_{-0.17}$ & $8.29^{+0.41}_{-0.44}$ & $8.44^{+0.17}_{-0.20}$ \\
$-19.4$ & $8.01^{+0.45}_{-0.21}$ & $8.08^{+0.27}_{-0.27}$ & $8.63^{+0.20}_{-0.23}$ & $8.48^{+0.17}_{-0.18}$ & $7.80^{+0.85}_{-0.15}$ & $8.50^{+0.19}_{-0.21}$ & $8.05^{+0.54}_{-0.31}$ & $8.18^{+0.31}_{-0.43}$ \\
$-18.6$ & $7.59^{+0.54}_{-0.24}$ & $7.47^{+0.30}_{-0.17}$ & $8.22^{+0.24}_{-0.29}$ & $7.96^{+0.22}_{-0.24}$ & $7.35^{+0.76}_{-0.15}$ & $7.97^{+0.25}_{-0.30}$ & $7.59^{+0.60}_{-0.29}$ & $7.44^{+0.46}_{-0.18}$ \\
slope & $1.13 \pm 0.56$ & $1.28 \pm 0.37$ & $1.02 \pm 0.36$ & $1.09 \pm 0.31$ & $1.15 \pm 0.69$ & $1.04 \pm 0.38$ & $1.08 \pm 0.62$ & $1.37 \pm 0.49$ \\
\hline
\end{tabular*}
\end{table*}

For two sources, GN-z11 and UHZ1, our $M_\mathrm{UV}$ differs from the published
value. For GN-z11, our $M_\mathrm{UV}$ estimate is $0.24$~mag brighter than
that of \citet{Tacchella2023a}, mainly because our F200W flux (the single band used by our estimator) is $0.21$~mag brighter even though our F150W--F444W fluxes agree with their photometry to $10$\% in the median. Their $M_\mathrm{UV}$ is derived
from a spectral energy distribution fitted to nine band NIRCam photometry, whereas we
use a single observed band, which at $z = 10.6$ samples rest-frame $1714$~\AA. Their own two aperture choices differ by $\sim 0.1$~mag, illustrating how sensitive the quantity is to convention. For UHZ1 our value is brighter by $0.73$~mag than that
of \citet{AlvarezMarquez2026}, whose photometry is taken from the UNCOVER catalogue
\citep{2024ApJS..270....7W,2024ApJ...976..101S}. When we replace our Kron correction (Section~\ref{sec:indphot}) with the point source correction, i.e. the inverse encircled energy of the PSF within the aperture, our value moves to within $0.1$~mag of theirs, and to within $0.02$~mag once we adopt their magnification as well. The UHZ1 difference is mainly due to the aperture to total convention and not the measured aperture flux.

Our photometry is therefore broadly consistent with independent measurements across
$z \sim 10$--$14$, while the differences in $M_\mathrm{UV}$ result from aperture to total conventions, $M_\mathrm{UV}$ definitions, or the flux in a single band.

\section{Sources with AGN claims in the literature}
\label{app:agn}

Our sample includes $24$ AGN or little red dot candidates ($10$ at
$z = 7.50$--$8.40$, $9$ at $8.40$--$9.03$, and $5$ at $9.14$--$11.38$), $23$
of them with a claim in the literature and one from our own screening. These
claims are based mainly on X-ray imaging \citep{Goulding2023,Bogdan2024},
broad or high-ionisation emission lines in individual spectra
\citep{2023ApJ...953L..29L,2024ApJ...977..250F,Maiolino2024,2025A&A...700A..12M,2025A&A...697A.175S},
a broad H$\beta$ component that is significant only in a stack of four spectra
\citep{2026MNRAS.546ag086J}, or the photometric selection of little red dots
\citep{2024ApJ...968...38K,2024ApJ...968....4P,2025ApJ...986..126K,2025ApJ...992...71R,2025arXiv251215853B}.
None of these claims is confirmed, and since we remove a source only when it is confirmed as an AGN or little red dot (Section~\ref{sec:sources}), these candidates remain in our final sample. The stellar masses and SFRs of these candidates may be contaminated by AGN emission, which our fits do not model, and we test how our results change when we exclude them.

Several of these claims have been disputed by subsequent studies. UHZ1 was identified
as an X-ray AGN \citep{Goulding2023,Bogdan2024}, but the full Chandra data reduce
its hard X-ray excess to $2.0$--$2.9\sigma$ \citep{2026ApJ..1010..164Z}, and MIRI
spectroscopy indicates a metal-poor star-forming galaxy \citep{AlvarezMarquez2026}.
For GN-z11, an AGN was proposed from its [\ion{Ne}{4}] and \ion{C}{2}$^*$
emission and nebular densities above $10^9$~cm$^{-3}$ \citep{Maiolino2024}.
Deep ultraviolet spectra do not detect these two lines at $\mathrm{S/N} > 3$
and attribute its continuum to massive stars \citep{2026arXiv260812466N},
and MIRI spectroscopy detects no dominant broad H$\alpha$ component
\citep{2025A&A...695A.250A}. In CEERS-1019 the broad H$\beta$ component is
marginal, at $2.2$--$2.5\sigma$ \citep{2023ApJ...953L..29L,2024A&A...681A..30M},
and integral field spectroscopy attributes its broad emission to an outflow
driven by star formation \citep{2025arXiv251209022Z}. JADES-GS-z9-0, a narrow-line
AGN candidate \citep{2025A&A...697A.175S}, has ultraviolet line ratios consistent
with massive metal-poor stars, and the presence of an AGN remains unconfirmed
\citep{2025A&A...697A..89C,2026MNRAS.551g1206K}. The remaining claims rely on
photometric selection or on tentative spectral features.

We refit the stacks with the adopted $M_\mathrm{UV}$ sub-bin edges after excluding candidates in groups, several of them singly, and all $24$ at once. In all exclusion tests, every slope remains within $1.4\sigma$ of its adopted value and every normalisation at $M_\mathrm{UV} = -20$ within $1.5\sigma$, with the fiducial line constrained Continuity-bursty slopes and normalisations within $0.7\sigma$ and $0.8\sigma$, respectively, indicating that the $M_*$--$M_\mathrm{UV}$ relation and our conclusions do not depend on the AGN or little red dot candidates.

\section{The measured line fluxes and the stellar mass degeneracy} \label{app:sfh_degen}

\subsection{The degeneracy in two sub-bins of the continuum bin}
\label{app:degen_subbins}

Rest-optical coverage is required to break the stellar mass degeneracy across star-formation histories, yet the current depth is insufficient (Section~\ref{sec:depth_required}). We illustrate this degeneracy using two
adjacent $M_\mathrm{UV}$ sub-bins of the continuum bin (Section~\ref{sec:mass_luv})
that each contain $12$ galaxies, at median $M_\mathrm{UV}$ values of $-20.04$ and $-19.45$, respectively. Each sub-bin is fitted under all four star-formation histories with and without the measured line fluxes (Table~\ref{tab:masses_sfh}). In the photometry only fits, the inferred masses span $0.42$ and $0.83$~dex across the four histories. Adding the measured line fluxes narrows this spread in each sub-bin, to $0.19$ and $0.42$~dex.

At its present depth, F770W does not distinguish among the four histories, with or without the line fluxes. F770W samples the continuum redward of the Balmer break and is measured at $36.1 \pm 23.1$ and $29.0 \pm 11.5$~nJy in the brighter and fainter sub-bins,
respectively (with the $5$\% error floor of the fits added in quadrature to the uncertainties of Table~\ref{tab:phot_muv}). When each posterior median spectrum is integrated
through the F770W bandpass, the predicted F770W magnitudes of the four line constrained fits span $0.09$ and $0.60$ times the measurement uncertainty in the brighter and fainter sub-bins, respectively, and those of the fits to the photometry alone span $0.4$ and $1.3$ times. In each sub-bin, all eight model
predictions (four histories, with and without the line fluxes) are consistent with the observed F770W flux within $1.2\sigma$, and their residuals are not independent because they share that
single measurement. Consequently, even though the line constraint leaves a $0.42$~dex spread in stellar mass in the fainter sub-bin, the corresponding difference in F770W remains within the measurement uncertainty.

\begin{figure}
  \centering
  \includegraphics[width=0.9\columnwidth]{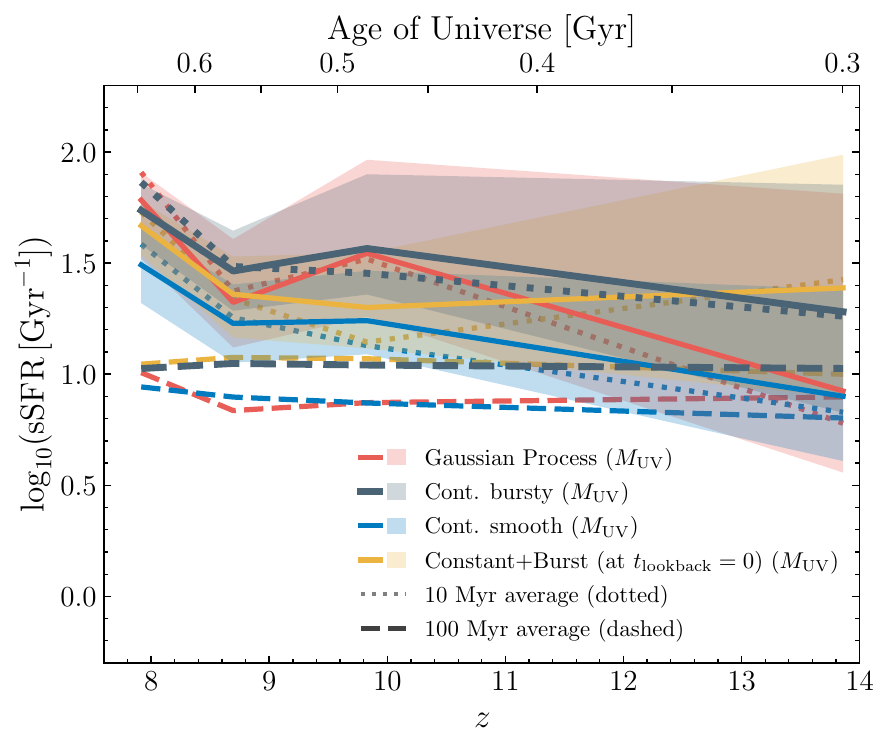}
  \caption{Specific star-formation rate as a function of redshift for the four
  SFH models, colour coded as Gaussian Process (red), Continuity-bursty (dark
  grey), Continuity-smooth (blue), and Constant$+$Burst (yellow). Solid lines show
  the binned $M_\mathrm{UV}$-based results, dotted lines show the $10$~Myr average
  of each history, and dashed lines show the $100$~Myr average. Shaded bands indicate
  the $1\sigma$ uncertainties on the binned results, with no uncertainty bands shown
  for the window averages.}
  \label{fig:ssfr_z_all_sfhs_fiducial}
\end{figure}

\subsection{MIRI spectroscopy beyond \texorpdfstring{$z \sim 10$}{z~10}}
\label{app:miri_spec_z10}

At the redshifts of the continuum bin, where H$\beta$ and [\ion{O}{3}] fall
inside F444W, the measured fluxes obtained from archival NIRSpec spectra reduce
the prior dependence to the residual spread of Section~\ref{sec:sfh_systematic}.
However, [\ion{O}{3}] and H$\beta$ shift redward of the nominal $5.3\,\mu$m NIRSpec cutoff above $z \sim 9.6$ and $9.9$, respectively. The prism extractions
reach $\sim 5.5\,\mu$m and extend these limits to $z \sim 10$ and $10.3$. Beyond
those redshifts, these lines fall outside NIRSpec coverage and are accessible
only with MIRI.

\begin{figure}[t]
  \centering
  \includegraphics[width=0.9\columnwidth]{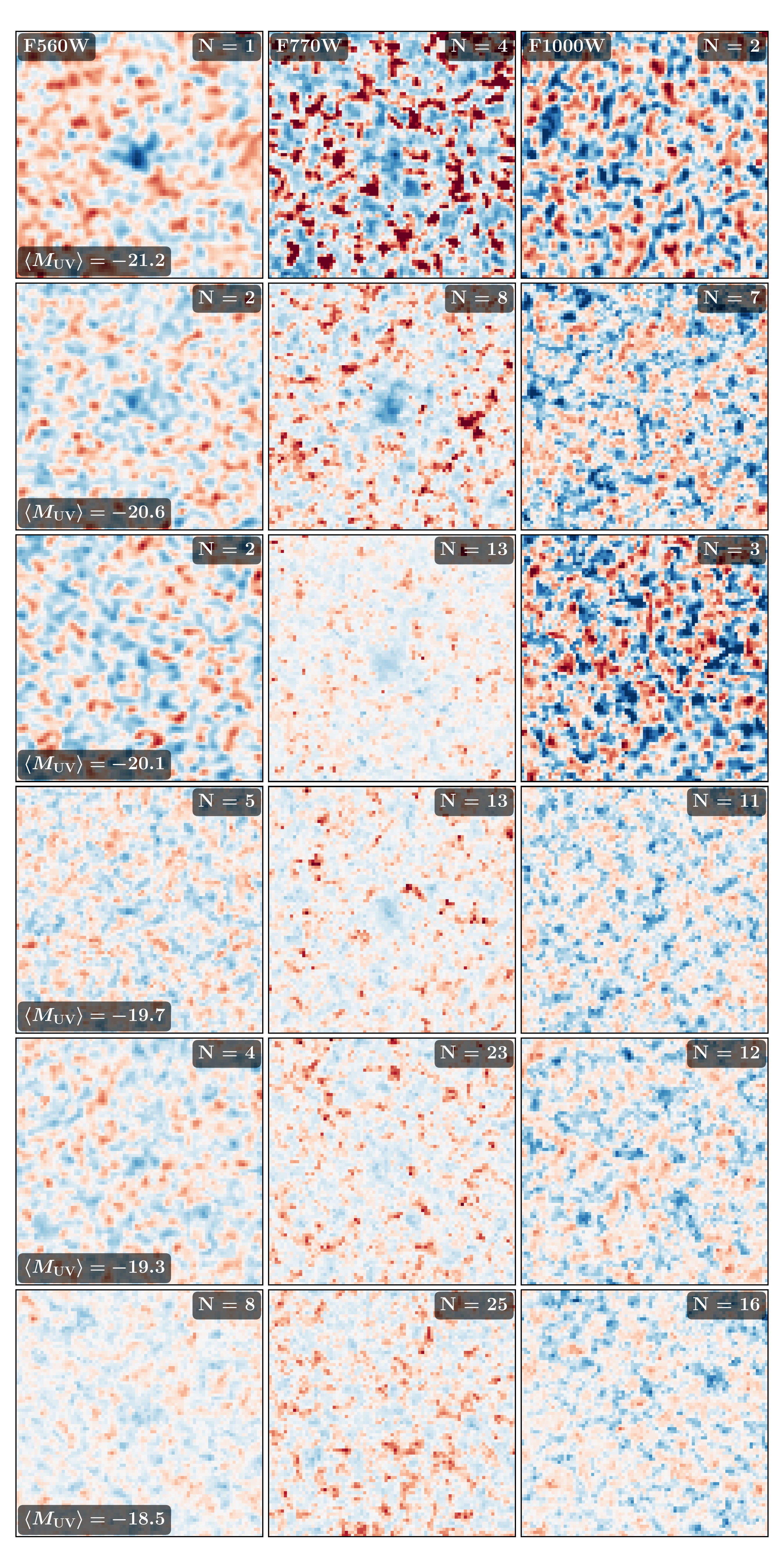}
  \caption{Median stacked MIRI images for the $z = 7.50$--$8.40$ bin, subdivided into six $M_\mathrm{UV}$ sub-bins in the layout of Figure~\ref{fig:stacks_muv_fiducial}.}
  \label{fig:stacks_muv_z2_fiducial}
\end{figure}

\begin{figure}[t]
  \centering
  \includegraphics[width=0.9\columnwidth]{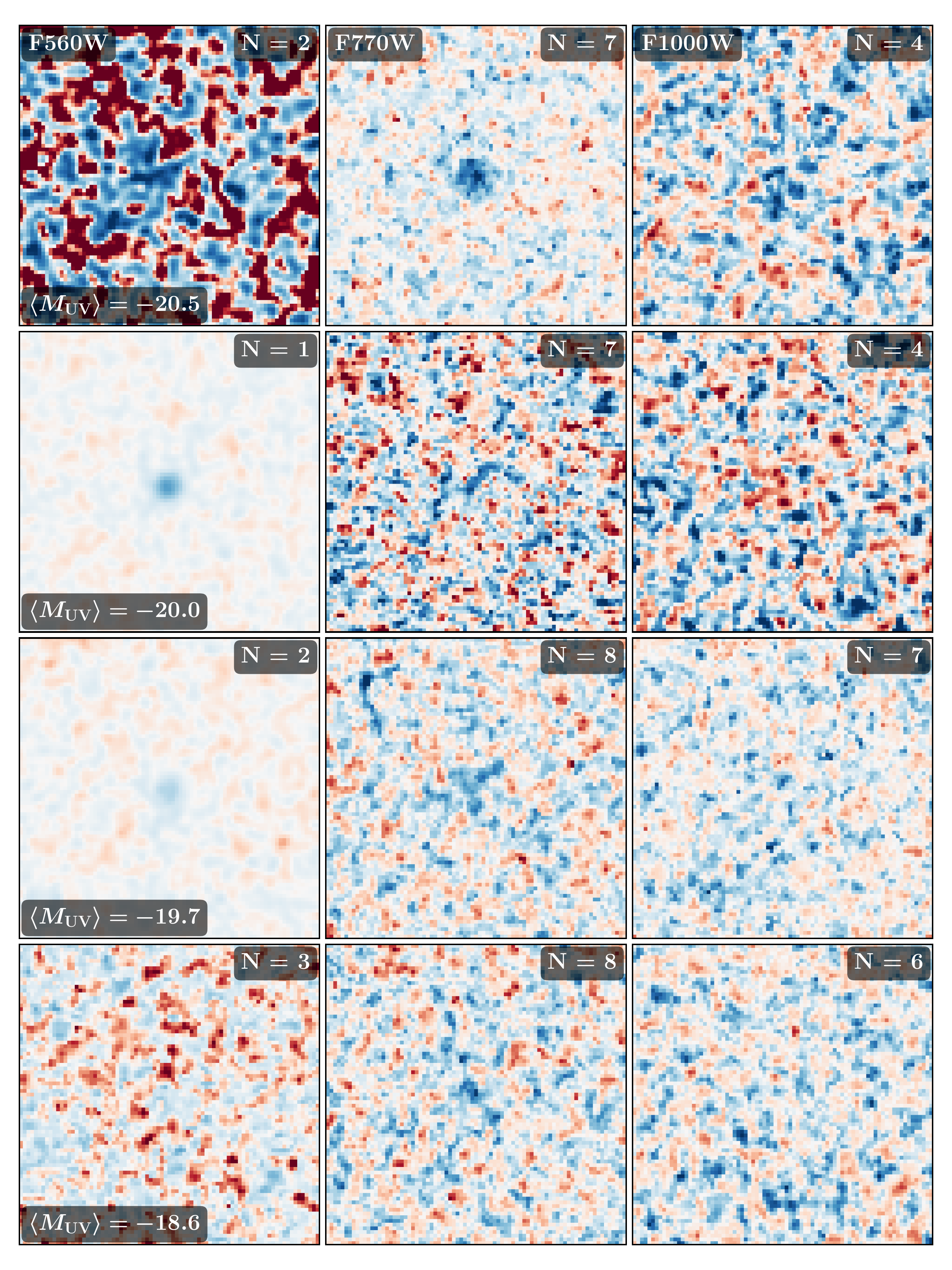}
  \caption{As Figure~\ref{fig:stacks_muv_fiducial}, for the $z = 9.14$--$11.38$ bin and
  its four $M_\mathrm{UV}$ sub-bins.}
  \label{fig:stacks_muv_z3_fiducial}
\end{figure}

The MIRI low-resolution spectrometer (LRS) covers H$\beta$, [\ion{O}{3}], and
H$\alpha$ at these redshifts. At $z \sim 10$, the LRS blends the [\ion{O}{3}]
doublet with H$\beta$ and measures their combined flux, the quantity required for the
line constraint. An existing LRS spectrum of the lensed galaxy UHZ1 at $z \sim 10$ detects the [\ion{O}{3}]$+$H$\beta$ complex and H$\alpha$ at $10\sigma$ and $8\sigma$, respectively, in $13.9$~h of integration \citep{AlvarezMarquez2026}.
With the predicted F560W line fraction, our $\langle z \rangle = 9.8$ stack implies a combined H$\beta$ and [\ion{O}{3}]
flux of $(1.5 \pm 0.7) \times 10^{-18}$~erg~s$^{-1}$~cm$^{-2}$ for a galaxy at the
median luminosity of the bin. Since the LRS observes a single source per pointing,
targeted observations of the brighter galaxies together with a representative
subsample would calibrate the $z > 10$ equivalent width relation and its scatter,
on which the predicted line constraint relies (Sections~\ref{sec:stackproc}
and~\ref{sec:sfh_systematic}).

\section{The specific star-formation rate under the four histories}
\label{app:ssfr_sfh}

The specific star-formation rate shows no significant evolution with redshift under any of the four SFHs (Figure~\ref{fig:ssfr_z_all_sfhs_fiducial}). Across the four models it spans $0.29$~dex at $\langle z \rangle = 7.9$, between $31.1$ and $60.8\,\mathrm{Gyr}^{-1}$. The spread between the models is largest at $\langle z \rangle = 13.9$, at $0.49$~dex compared with $0.24$--$0.32$~dex in the three lower bins, inherited from the underlying spread in the stellar mass of the whole bin stacks across the four priors. For each
model, the changes between adjacent bins reach at most $1.5\sigma$. The redshift slopes of the four
models are all negative and lie $1.0\sigma$ to $1.4\sigma$ from zero.

Between $\langle z \rangle = 9.8$ and $13.9$, the sSFR across the four SFH models
shifts by $-0.62$ to $0.09$~dex (Figure~\ref{fig:ssfr_z_all_sfhs_fiducial}). The declines in three of the four models may be partly due to the limited $\mathrm{S/N}$ of the stacked photometry
at the highest redshifts. In Table~\ref{tab:phot_z}, F770W is the only MIRI
detection at $\langle z \rangle = 13.9$, while F560W and F1000W are upper limits
(the other two upper limits for this stack lie blueward of the Lyman break).
Even if physical, these variations remain compatible with models in which the
star-formation rates of early galaxies fluctuate strongly on short timescales
\citep{2018MNRAS.473.3717F,2023ApJ...955L..35S}.

In every model, the $M_\mathrm{UV}$-based estimate is closer to the $10$~Myr average of the same history (dotted lines in
Figure~\ref{fig:ssfr_z_all_sfhs_fiducial}) than to the $100$~Myr average
(dashed lines), except under the Gaussian Process at $\langle z \rangle = 13.9$,
where it is within $0.03$~dex of the $100$~Myr average and $0.15$~dex from
the $10$~Myr average. The other three models match the $10$~Myr average within $0.16$~dex in every bin and lie $0.10$ to $0.71$~dex above the $100$~Myr average. Under the fiducial history, the $100$~Myr average spans
$\log(\mathrm{sSFR}/\mathrm{Gyr}^{-1}) = 1.03$--$1.05$ across all four bins
(Figure~\ref{fig:ssfr_z_fiducial}). However, this flatness is largely determined by the prior (Appendix~\ref{app:tests_mocks}). The $100$~Myr average of the fiducial history is lower than the $10$~Myr average in every bin because the fitted histories rise toward the time of observation.

In fifteen of the sixteen combinations of model and bin, the $10$~Myr average
exceeds the $100$~Myr average by $0.64$ to $0.90$~dex at $\langle z \rangle = 7.9$, $0.26$ to $0.54$~dex at $\langle z \rangle = 8.7$, and $0.07$ to $0.65$~dex at $\langle z \rangle = 9.8$. At $\langle z \rangle = 13.9$, the contrast spans $-0.12$ to $0.43$~dex and is negative only under the Gaussian Process. In the three lower redshift bins the contrast is positive under all four priors, and Appendix~\ref{app:tests_mocks} compares it with that of flat history mocks.

The close agreement between the $M_\mathrm{UV}$-based sSFR and the $10$~Myr average results from the short effective timescale of ultraviolet emission under rising or
bursty star formation. In the far-ultraviolet calibration adopted here, the emitting
population has a mean age of $10$~Myr, while $90$\% of the emission originates from stars younger than $100$~Myr \citep{2012ARA&A..50..531K}. More broadly,
the timescale traced by ultraviolet emission spans $10$ to $200$~Myr, and shorter wavelengths probe shorter timescales \citep{2012ARA&A..50..531K}. In simulated
bursty histories, the best fitting far-ultraviolet timescale fluctuates between
$\sim 10$~Myr and more than $100$~Myr, the longest values following particularly
extreme bursts \citep{2021MNRAS.501.4812F}. Where the recent star-formation rate is
rising, the ultraviolet estimate tracks that increase and exceeds the $100$~Myr average.
If star formation is bursty on timescales shorter than the averaging window, the time
averaged rate underestimates the current rate during a burst and overestimates it
during a quiescent interval between bursts \citep{McClymont2025}.

\section{Testing the stacked photometry and the SED fits}
\label{app:tests}

\begin{table*}
\centering
\caption{Stacked photometry in $M_\mathrm{UV}$ sub-bins for the
$z = 7.50$--$8.40$ and $z = 9.14$--$11.38$ bins (the continuum bin sub-bins
are in Table~\ref{tab:phot_muv}). Rows are paired as in Table~\ref{tab:phot_z},
and non-detections are shown as $2\sigma$ upper limits on the criterion of
Table~\ref{tab:phot_z}.}
\label{tab:phot_muv_z2z3}
\begin{tabular*}{\textwidth}{@{\extracolsep{\fill}}l c c c c c c c c c@{}}
\hline\hline
$\langle M_\mathrm{UV} \rangle$ & $\mathrm{F115W}$ & $\mathrm{F150W}$ & $\mathrm{F200W}$ & $\mathrm{F277W}$ & $\mathrm{F356W}$ & $\mathrm{F444W}$ & $\mathrm{F560W}$ & $\mathrm{F770W}$ & $\mathrm{F1000W}$ \\
(mag) & (nJy) & (nJy) & (nJy) & (nJy) & (nJy) & (nJy) & (nJy) & (nJy) & (nJy) \\
\hline
\multicolumn{10}{@{}l}{\underline{$z = 7.50$--$8.40$}} \\[2pt]
$-21.2$ & $132 \pm 24$ & $168 \pm 18$ & $151 \pm 11$ & $134 \pm 6$ & $153 \pm 10$ & $248 \pm 29$ & $245 \pm 24^{\dagger}$ & $99.4 \pm 22.0$ & $<141$ \\
fits &  &  &  &  &  &  & $245 \pm 89^{\dagger}$ & $99.4 \pm 44.2$ & $<238$ \\
$-20.6$ & $58.2 \pm 15.1$ & $101 \pm 12$ & $86.3 \pm 4.8$ & $81.0 \pm 6.7$ & $99.3 \pm 8.4$ & $157 \pm 14$ & $137 \pm 38$ & $107 \pm 12$ & $<94.4$ \\
fits &  &  &  &  &  &  & $137 \pm 69$ & $107 \pm 25$ & $<187$ \\
$-20.1$ & $33.1 \pm 3.4$ & $53.1 \pm 4.0$ & $48.8 \pm 1.5$ & $45.6 \pm 2.1$ & $50.8 \pm 2.6$ & $93.5 \pm 3.1$ & $80.1 \pm 40.4$ & $27.8 \pm 3.9$ & $<117$ \\
fits &  &  &  &  &  &  & $80.1 \pm 44.1$ & $27.8 \pm 7.2$ & $<117$ \\
$-19.7$ & $20.6 \pm 1.8$ & $34.9 \pm 2.8$ & $31.0 \pm 1.4$ & $28.8 \pm 2.8$ & $33.7 \pm 2.9$ & $53.3 \pm 3.7$ & $28.6 \pm 14.3$ & $30.6 \pm 4.7$ & $<53.9$ \\
fits &  &  &  &  &  &  & $28.6 \pm 17.1$ & $30.6 \pm 6.9$ & $<54.3$ \\
$-19.3$ & $18.4 \pm 2.9$ & $25.9 \pm 2.1$ & $23.5 \pm 0.9$ & $21.4 \pm 2.5$ & $25.9 \pm 1.3$ & $38.7 \pm 1.6$ & $35.7 \pm 10.6$ & $10.4 \pm 4.8$ & $<40.0$ \\
fits &  &  &  &  &  &  & $35.7 \pm 24.2$ & $10.4 \pm 6.3$ & $<46.6$ \\
$-18.5$ & $7.1 \pm 1.3$ & $10.9 \pm 0.9$ & $10.3 \pm 1.2$ & $10.4 \pm 0.5$ & $13.5 \pm 0.7$ & $25.8 \pm 2.2$ & $26.5 \pm 7.1$ & $11.1 \pm 4.9$ & $<36.9$ \\
fits &  &  &  &  &  &  & $26.5 \pm 12.4$ & $<15.9$ & $<41.0$ \\
\hline
\multicolumn{10}{@{}l}{\underline{$z = 9.14$--$11.38$}} \\[2pt]
$-20.5$ & $2.0 \pm 0.2$ & $62.5 \pm 2.6$ & $62.5 \pm 6.3$ & $52.6 \pm 1.9$ & $51.5 \pm 5.4$ & $50.7 \pm 2.2$ & $155 \pm 48$ & $72.3 \pm 8.9$ & $85.4 \pm 33.9$ \\
fits &  &  &  &  &  &  & $155 \pm 97$ & $72.3 \pm 27.4$ & $<246$ \\
$-20.0$ & $<1.5$ & $35.1 \pm 2.9$ & $35.7 \pm 1.4$ & $28.9 \pm 0.6$ & $28.7 \pm 1.4$ & $32.1 \pm 1.6$ & $62.2 \pm 3.4^{\dagger}$ & $26.9 \pm 13.0$ & $<156$ \\
fits &  &  &  &  &  &  & $62.2 \pm 4.8^{\dagger}$ & $26.9 \pm 17.5$ & $<291$ \\
$-19.7$ & $2.7 \pm 1.0$ & $26.6 \pm 4.0$ & $27.3 \pm 1.0$ & $21.0 \pm 0.7$ & $18.7 \pm 0.4$ & $21.3 \pm 1.1$ & $24.9 \pm 2.1$ & $30.3 \pm 10.9$ & $<57.3$ \\
fits &  &  &  &  &  &  & $24.9 \pm 3.9$ & $30.3 \pm 13.7$ & $<81.0$ \\
$-18.6$ & $<0.7$ & $10.9 \pm 1.4$ & $8.9 \pm 1.1$ & $9.8 \pm 0.2$ & $9.5 \pm 1.5$ & $10.8 \pm 1.1$ & $7.1 \pm 4.6$ & $34.7 \pm 10.0$ & $<48.9$ \\
fits &  &  &  &  &  &  & $<41.2$ & $34.7 \pm 14.6$ & $<48.9$ \\
\hline
\end{tabular*}
\vspace{0.5ex}
\begin{minipage}{\textwidth}
\footnotesize
\textbf{Notes.} $^{\dagger}$ Flux of a band stacked from a single stamp. Bands stacked from one or two stamps take their error from the member catalogue (Section~\ref{sec:stackproc}).
\end{minipage}
\end{table*}

\subsection{Injected sources}
\label{app:tests_injection}

\paragraph{Photometry and colour recovery}
We evaluate the combined accuracy of the photometry and stacking steps using
synthetic point sources of known flux, flat in $f_\nu$. We inject them at source-free
positions within the cleaned stamps of the members with NIRCam coverage and pass
them through the same stacked photometry pipeline as the observed galaxies. Each bin
is simulated $200$ times, with one synthetic source per member. The mock stacks match
the final bin memberships, with $100$ sources in the $z = 7.50$--$8.40$ bin, $44$
at $z = 8.40$--$9.03$, $36$ at $z = 9.14$--$11.38$, and $5$ at $z = 12.55$--$15.55$.
Neighbour subtraction is not tested here, because the synthetic sources enter stamps
that have already been cleaned (Appendix~\ref{app:deblend}).

The NIRCam bands recover $0.998$, $0.999$, and $1.003$ of the input flux at
F277W, F356W, and F444W, respectively, and $0.995$ to $1.004$ above an $\mathrm{S/N}$ of $10$. The MIRI bands recover $1.04$ at F560W, $1.02$ to $1.05$ at F770W over an $\mathrm{S/N}$ of $3$ to $20$, and $1.05$ at F1000W. The NIRCam uncertainties are consistent with the scatter of the recovered fluxes once the $5$\% floor of the fits is included, whereas the MIRI uncertainties are consistent without that floor. Correcting the MIRI fluxes for a $5$\% offset shifts the slopes by at most $0.09$ (below $0.2\sigma$) and the stellar masses by a median of $0.012$~dex, and we leave the fluxes uncorrected.
Stacked colours show a similar recovery. For injections assigned the member SEDs
instead of a flat $f_\nu$ spectrum, the stacked F356W and F444W colours agree within $2.7$\% with the median input colours of the drawn sources. For the flat $f_\nu$ injections in the three lower redshift bins, the ratio of stacked to input MIRI colour is $1.01$--$1.02$ at F560W, $1.03$ at F770W, and $1.02$--$1.06$ at F1000W.

\paragraph{Residual background check}
To bound any background contribution, we rebuild each stack $200$ times from the same
members with every galaxy stamp replaced by empty sky. The residual flux remains below $40$\% of the quoted uncertainty in any whole bin at $z \lesssim 10$, and we apply no correction. We adopt the scatter across these $200$ realisations as the increased uncertainties of three stacked MIRI fluxes (Section~\ref{sec:stackproc}).

\begin{table}[t]
\centering
\caption{Inferred parameters for the $M_\mathrm{UV}$ sub-bins of
Table~\ref{tab:phot_muv_z2z3} under the Continuity-bursty model, using measured line
fluxes at $z = 7.50$--$8.40$ and predicted fluxes at $z = 9.14$--$11.38$.}
\label{tab:params_muv_z2z3}
\begin{tabular*}{\columnwidth}{@{\extracolsep{\fill}}l c c c c@{}}
\hline\hline
$\langle M_\mathrm{UV} \rangle$ & $\log M_*$ & $Z$ & $A_V$ & $\mathrm{SFR_{UV}}^{\ddagger}$ \\
(mag) & ($\mathrm{M_\odot}$) & ($Z_\odot$) & (mag) & ($\mathrm{M_\odot\,yr^{-1}}$) \\
\hline
\multicolumn{5}{@{}l}{\underline{$z = 7.50$--$8.40$}} \\[2pt]
$-21.2$ & $8.49^{+0.23}_{-0.14}$ & $0.29^{+0.22}_{-0.15}$ & $0.12^{+0.09}_{-0.07}$ & $16.23^{+3.93}_{-2.40}$ \\
$-20.6$ & $8.74^{+0.18}_{-0.21}$ & $0.33^{+0.21}_{-0.13}$ & $0.24^{+0.11}_{-0.11}$ & $12.00^{+4.11}_{-2.86}$ \\
$-20.1$ & $7.97^{+0.10}_{-0.06}$ & $0.23^{+0.12}_{-0.07}$ & $0.18^{+0.07}_{-0.06}$ & $6.45^{+1.18}_{-1.13}$ \\
$-19.7$ & $8.11^{+0.21}_{-0.25}$ & $0.38^{+0.23}_{-0.19}$ & $0.24^{+0.08}_{-0.08}$ & $5.11^{+1.02}_{-0.86}$ \\
$-19.3$ & $7.70^{+0.23}_{-0.13}$ & $0.25^{+0.22}_{-0.10}$ & $0.11^{+0.08}_{-0.06}$ & $2.65^{+0.55}_{-0.37}$ \\
$-18.5$ & $7.55^{+0.19}_{-0.10}$ & $0.24^{+0.16}_{-0.08}$ & $0.42^{+0.10}_{-0.09}$ & $2.53^{+0.72}_{-0.60}$ \\
\multicolumn{5}{@{}l}{\underline{$z = 9.14$--$11.38$}} \\[2pt]
$-20.5$ & $8.26^{+0.19}_{-0.08}$ & $0.03^{+0.06}_{-0.01}$ & $0.31^{+0.06}_{-0.08}$ & $11.80^{+2.01}_{-2.02}$ \\
$-20.0$ & $7.90^{+0.19}_{-0.08}$ & $0.25^{+0.14}_{-0.09}$ & $0.11^{+0.07}_{-0.06}$ & $4.97^{+0.94}_{-0.75}$ \\
$-19.7$ & $8.19^{+0.19}_{-0.16}$ & $0.09^{+0.13}_{-0.05}$ & $0.07^{+0.09}_{-0.05}$ & $3.49^{+0.80}_{-0.44}$ \\
$-18.6$ & $7.94^{+0.36}_{-0.36}$ & $0.06^{+0.39}_{-0.04}$ & $0.35^{+0.18}_{-0.16}$ & $2.95^{+1.84}_{-1.05}$ \\
\hline
\end{tabular*}
\vspace{0.5ex}
\begin{minipage}{\columnwidth}
\footnotesize
\textbf{Notes.} $^{\ddagger}$ As in Table~\ref{tab:params_z}.
\end{minipage}
\end{table}

\subsection{Recovery on mock stacks}
\label{app:tests_mocks}

\paragraph{Stellar mass recovery}
We isolate the effect of the star-formation history prior on recovered stellar
masses by building two mock stacks for each whole bin from the posterior median
parameters of its Continuity-bursty and Continuity-smooth fits. We refer to these two configurations as the bursty and smooth input histories.
For an additional pair of mock stacks per bin, we add to each input history an old stellar population that doubles the surviving mass ($0.30$~dex), formed at a constant rate $200$ to $400$~Myr before observation. In the $z = 12.55$--$15.55$ bin, the
upper limit of this age window is capped at $294$~Myr ($0.98$ times the age of the
Universe at that redshift). We perturb the mock photometry using the observed stack
uncertainties combined with the $5$\% error floor, and the mock line fluxes using
the line uncertainties alone. We fit each mock with the configuration of the main fits under all four priors, in the photometry only and line constrained fits
(photometry only at $z = 12.55$--$15.55$), for a total of $112$ fits ($56$ each for
the bursty and smooth input histories).

The input stellar mass is recovered within the $16$--$84$ percentile posterior interval in $71$\% of the fits to the bursty input histories and $62$\% of the fits to the smooth input histories. For the bursty and smooth inputs, respectively, the median recovered
minus input mass is $-0.08$ and $-0.22$~dex under Continuity-bursty, $0.19$ and $-0.04$~dex under Continuity-smooth, $0.09$ and $0.01$~dex under Constant$+$Burst,
and $-0.07$ and $-0.19$~dex under the Gaussian Process. Each continuity prior is biased toward the class of histories it assumes, and the maximum offset between the two priors, $0.27$~dex on the bursty input histories, is larger than the median posterior uncertainty of a fit ($0.21$~dex). We retain all four priors throughout this work.

The emission-line fluxes constrain the young stellar component, but can still miss the older mass. For the mocks with the added old population, the line constrained masses lie a median of $0.09$ and $0.21$~dex below the input mass under Continuity-bursty for the bursty and smooth input histories, respectively, and within $0.19$~dex of it under the other three priors. For the bursty input history without an added old population, the photometry
only fit to the $z = 8.40$--$9.03$ mock differs from the input mass by $0.24$ to $0.32$~dex under every prior except Continuity-smooth. With the line fluxes included, these three priors recover the input mass within $0.15$~dex. Recovery of the older stellar mass
depends on the input history. In the line constrained fit to the $z = 8.40$--$9.03$
smooth input history without an added old population, the recovered mass lies $0.54$~dex below the input under Continuity-bursty and $0.58$~dex below it under the Gaussian Process.

\paragraph{Specific star-formation rate sensitivity}
We test how tightly the fits constrain the $100$~Myr averaged sSFR using eight
noise-free input star-formation histories ranging from a rising exponential
with a $31$~Myr e-folding time, the history that grows at the mean measured sSFR
(Section~\ref{sec:ssfr}), to composite histories in which $39$\%, $70$\%, and $90$\% of the mass formed is older than $183$~Myr. We place five of these histories at $\langle z \rangle = 7.9$ (using the input H$\beta$ and [\ion{O}{3}] fluxes with the line uncertainties of the whole bin stack) and three at $\langle z \rangle = 9.8$ (from the photometry alone), and we fit each under all four priors with the configuration of the main stack fits. Across seven of the eight histories, spanning $0.45$ to
$1.06$ in $100$~Myr $\log(\mathrm{sSFR}/\mathrm{Gyr}^{-1})$ (a range of $0.61$~dex),
the recovered value varies by $0.01$~dex under Continuity-bursty, $0.12$~dex
under Continuity-smooth, $0.29$~dex under Constant$+$Burst, and $0.18$~dex under the Gaussian Process. Only the eighth and oldest history (with $90$\% of its mass older
than $183$~Myr and an input value of $0.17$) lowers the recovered values under
all four priors to $0.86$, $0.57$, $0.67$, and $0.64$, respectively ($0.40$ to
$0.69$~dex above the input value). The $100$~Myr sSFR returned by the fits is largely
determined by the prior.

\paragraph{Constant star-formation histories}
At $\langle z \rangle = 7.9$, we evaluate three noise-free histories with constant
star formation over the past $30$, $100$, and $300$~Myr and six noisy realisations of
the $100$~Myr history (nine mocks per prior). In each of the remaining three redshift
bins, we construct only the six noisy realisations of the $100$~Myr history. For
each redshift bin and prior, we compare the $10$ minus $100$~Myr $\log\mathrm{sSFR}$
contrast of the observed stack with the maximum value returned by the corresponding
flat history mocks. The observed stacks exceed this maximum under all four priors
at $\langle z \rangle = 7.9$ by $0.22$ to $0.42$~dex. At $\langle z \rangle = 9.8$,
the observed stack exceeds this bound under Continuity-smooth and Constant$+$Burst,
by $0.07$ and $0.05$~dex, whereas it lies $0.13$ and $0.35$~dex below the bound under the Gaussian Process and Continuity-bursty, respectively. At $\langle z \rangle = 8.7$ and $13.9$, the
observed stacks remain within the range spanned by the flat history mocks under all
four priors. The excess at $\langle z \rangle = 7.9$, and at $\langle z \rangle = 9.8$ under two of the four priors, indicates that star formation varies on
timescales shorter than $100$~Myr.

\section{The remaining \texorpdfstring{$M_\mathrm{UV}$}{M UV} sub-bins: stacks, photometry and parameters}
\label{app:stamp_subbins}

Figure~\ref{fig:stacks_muv_fiducial} shows the stamp stacks of the continuum
bin's four $M_\mathrm{UV}$ sub-bins, and Tables~\ref{tab:phot_muv} and~\ref{tab:params_muv} list their photometry and fitted parameters. For the other two sub-binned bins, Figures~\ref{fig:stacks_muv_z2_fiducial} and~\ref{fig:stacks_muv_z3_fiducial} show the stacks, and Tables~\ref{tab:phot_muv_z2z3} and~\ref{tab:params_muv_z2z3} list the photometry and parameters. At $z = 7.50$--$8.40$ the six sub-bins contain $5$, $12$, $14$, $15$, $27$ and $27$ galaxies, with edges at $M_\mathrm{UV} = -21.00$,
$-20.30$, $-19.80$, $-19.60$ and $-18.90$. At $z = 9.14$--$11.38$ the four sub-bins
contain $9$, $9$, $9$ and $9$ galaxies, with edges at $M_\mathrm{UV} = -20.20$, $-19.80$ and $-19.45$. The edges lie on a $0.05$~mag grid and are chosen so
that every sub-bin has at least one MIRI band at $\geq 1.5\sigma$ and the number
of galaxies does not decrease toward fainter sub-bins, with at least five galaxies
per sub-bin at $z < 9.03$.

\bibliography{sample701}{}

\bibliographystyle{aasjournal}

\end{document}